\documentclass[11p,reqno]{amsart}
\usepackage[T1]{fontenc}
\usepackage{graphicx}
\usepackage{epstopdf}
\usepackage{subfigure}
\usepackage{float}
\usepackage{ulem}
\usepackage{color}
\usepackage{amssymb,amsthm,amsmath,mathrsfs,bm,braket,marginnote}
\usepackage{enumerate}
\usepackage{appendix}
\usepackage[colorlinks=true, pdfstartview=FitV, linkcolor=blue, citecolor=blue, urlcolor=blue]{hyperref}
\usepackage{multirow}

\usepackage{pgf}
\usepackage{pgfplots}
\usepackage{tikz}
\usetikzlibrary{arrows,calc}
\usepackage{verbatim}
\usetikzlibrary{decorations.pathreplacing,decorations.pathmorphing}
\usepackage[numbers,sort&compress]{natbib}
\usepackage{dsfont}

\numberwithin{equation}{section}
\newtheorem{theorem}{Theorem}[section]
\newtheorem{lemma}[theorem]{Lemma}

\newtheorem{remark}[theorem]{Remark}

\newtheorem{proposition}[theorem]{Proposition}

\reversemarginpar

\begin{document}
	
	\title[]{On the two-component Camassa-Holm equation: KP reductions and integrable discretizations}

		\author{Han-Han Sheng}
	{\address{Department of Mathematics, City University of Hong Kong, Tat Chee Avenue, Kowloon, Hong Kong, P. R. China.}
	\email{hsheng@cityu.edu.hk}}
	
	\author{Bao-Feng Feng}
	\address{School of Mathematical and Statistical Sciences,
		The University of Texas Rio Grande Valley, Edinburg, Texas 78541, USA}
	\email{baofeng.feng@utrgv.edu}
	
	\author{Guo-Fu Yu}
	\address{School of Mathematical Sciences, CMA-Shanghai, Shanghai Jiao Tong University, People's Republic of China.}
	\email{gfyu@sjtu.edu.cn}	
	
	\date{}
	
	\dedicatory{}
	\keywords{two-component Camassa-Holm equation, Camassa-Holm equation, two-component Hunter-Saxton equation, discrete KP equation, integrable discretization, Lax pair}
	
	\begin{abstract}
In this paper, we construct integrable semi-discrete and fully discrete analogues of the two-component Camassa-Holm (2CH) equation through reductions of the discrete Kadomtsev-Petviashvili (dKP) hierarchy combined with discrete reciprocal transformations. The fully discrete analogue is obtained first; taking its temporal continuum limit yields the semi-discrete 2CH equation, and a further spatial continuum limit recovers the continuous 2CH equation. We derive Lax pairs for the semi-discrete and fully discrete 2CH equations from the linear spectral problem of the dKP hierarchy and construct general $N$-soliton solutions in terms of Gram determinants for the continuous, semi-discrete, and fully discrete equations. The dynamics of the one- and two-soliton solutions of the discrete systems are analyzed and illustrated. We further show that, under suitable parameter limits, the continuous, semi-discrete, and fully discrete 2CH equations, together with their soliton solutions and Lax pairs, reduce to those of the Camassa-Holm and two-component Hunter-Saxton equations.
	\end{abstract}

	\maketitle	
	\section{Introduction}
    In this paper, we consider the following two-component Camassa-Holm (2CH) equation
\begin{equation}\label{2ch-std}
\begin{aligned}
    &m_t + u m_x + 2 m u_x - \rho \rho_x = 0, \\
    &\rho_t + (u \rho)_x = 0, \\
    &m = u - u_{xx} + \kappa,
\end{aligned}
\end{equation}
where $u = u(x,t)$ is the velocity, $\rho = \rho(x,t)$ is the transported density, and $\kappa \in \mathbb{R}$ is a constant linear dispersion parameter. The 2CH equation with a positive $\rho\rho_x$ term first appeared in \cite{OlverRosenau1996} via the tri-Hamiltonian duality of the Ito system \cite{Ito1982}, whereas the negative-coupling system \eqref{2ch-std} was subsequently investigated in \cite{Falqui2006,LiuZhang2005}. In \cite{ChenLiuZhang2006}, Chen, Liu, and Zhang established a reciprocal correspondence between \eqref{2ch-std} and the first negative flow of the Ablowitz-Kaup-Newell-Segur (AKNS) hierarchy, while Aratyn, Gomes, and Zimerman \cite{AratynGomesZimerman2006} studied the associated negative flows and bi-Hamiltonian deformations.

Extensive research has been devoted to the 2CH equations with both positive and negative $\rho\rho_x$ coupling terms. For the positive case, Constantin and Ivanov \cite{ConstantinIvanov2008} derived the system in the context of shallow-water theory. Multi-soliton solutions were obtained via the Riemann-Hilbert problem (RHP) \cite{HolmIvanov2011}, Hirota's bilinear method \cite{Matsuno2017}, and the Darboux transformation \cite{WangLiLiu2020}. Global conservative solutions were constructed in \cite{GrunertHoldenRaynaud2012}, Chang, Eckhardt, and Kostenko \cite{ChangEckhardtKostenko} further studied infinite-peakon solutions of the conservative Camassa-Holm (CH) flow via the classical moment problem, whose formulation in terms of the velocity and an energy measure also encompasses the 2CH equation with positive coupling. More recently, Wu et al. \cite{WuEtAl2025} established the orbital stability of exact smooth multi-solitons under small perturbations in suitable Sobolev spaces, and the soliton resolution conjecture for the Cauchy problem was confirmed via the RHP and the $\bar{\partial}$-nonlinear steepest descent method \cite{LiXuYang2026}. For the 2CH equation with a negative $\rho\rho_x$ term, Chen et al.~\cite{ChenLiuZhang2006} constructed peakon and multi-kink solutions. Its analytical properties, including local well-posedness, blow-up criteria, and finite-time blow-up of strong solutions, were studied in \cite{EscherLechtenfeldYin2007}, while general soliton solutions were derived through B{\"a}cklund and Darboux transformations \cite{Wang2023,Wang2024}.

In recent decades, the study of discrete integrable systems has attracted considerable attention due to their deep connections with a variety of disciplines, including quantum field theory \cite{KricheverLipanWiegmannZabrodin1997,KunibaNakanishiSuzuki2011,HietarintaJoshiNijhoff2016}, numerical algorithms \cite{NagaiTokihiroSatsuma1998,NagaiTakahashiTokihiro1999}, random matrices, and orthogonal and biorthogonal polynomials \cite{VinetZhedanov1998,Deift1999,TsujimotoKondo2000,HeHuSunWeniger2011}. Although fewer models and analytical tools are available for discrete integrable systems than for their continuous counterparts, discrete integrable systems are widely regarded as more fundamental and universal. Meanwhile, Hirota's bilinear method and reductions of the discrete Kadomtsev-Petviashvili (dKP) hierarchy \cite{hirota1981,miwa1982,ohta1993,nimmo1997,FuNijhoff2017} have proven particularly effective for constructing integrable discretizations of soliton equations. Notable examples include the Camassa-Holm (CH) equation and its short-wave model \cite{ohta2008,FengMarunoOhta2010}, the Degasperis-Procesi equation and the short-wave limit of the Novikov equation \cite{FengMarunoOhta2017DP,MaZhangXiongFeng2021}, the modified CH equation \cite{SYF2022,FengHuShengYinYu2024}, the short pulse and multi-component/complex short pulse equations \cite{FengMarunoOhta2010SP,FengMarunoOhta2015,InamUlHassan2025,HoriEtAl2026SP}, the generalized sine-Gordon equation \cite{FengShengYu2023,ShengFengYu2024}, and the massive Thirring model \cite{ChenFeng2025MT}. Furthermore, bilinear B{\"a}cklund transformations provide a systematic approach to constructing integrable discretizations and their associated Lax pairs \cite{ZhangChangHuHuTam2015}.

For CH-type equations, various numerical and integrable discretization methods have been developed, including discrete-time peakon lattices, orthogonal polynomial and matrix LR transformations, and self-adaptive moving mesh methods \cite{RagniscoSuris1996,CamassaHuangLee2005,FengMarunoOhta2010Mesh,WatanabeIwasakiTsujimoto2025}. In particular, an integrable semi-discretization of the CH equation and its determinant soliton solutions were obtained in \cite{ohta2008}. For the two-component Hunter-Saxton (2HS) equation, the $\tau$-function formulation and multi-soliton solutions were established in \cite{LFY2016}, and an integrable semi-discretization with an associated Lax pair was subsequently constructed in \cite{hori2026}. These two equations are related through the 2CH equation, which reduces to the CH and 2HS equations under suitable parameter limits \cite{Matsuno2017,Wang2023}. Although several multi-symplectic, variational, and invariant-preserving numerical schemes have been developed for the 2CH equation \cite{CohenMatsuoRaynaud2014,LiuPendleton2016,GaltungRaynaud2021,LuoEtAl2025}, to the best of our knowledge, a unified construction of its integrable semi-discrete and fully discrete analogues that preserves both reductions is still lacking. The primary motivation of the present work is therefore to fill this gap by constructing integrable discretizations of the 2CH equation and establishing their reductions to the corresponding discrete CH and 2HS systems, together with the associated soliton solutions and Lax representations.

However, there are several substantial challenges in constructing the integrable semi-discrete and fully discrete analogues of the 2CH equation. Firstly, unlike scalar CH-type equations, the 2CH equation \eqref{2ch-std} features a nontrivial coupling between the velocity $u$ and the transported density $\rho$ governed by a reciprocal transformation. In order to discretize such a coupled system and preserve integrability, we need to select compatible discrete bilinear equations from the dKP hierarchy, impose appropriate reduction and reality conditions on the $\tau$-functions, and formulate discrete reciprocal transformations so that the temporal and spatial continuum limits successively recover the semi-discrete and continuous 2CH equations. Secondly, obtaining the corresponding Lax pair when applying Hirota's bilinear method to construct integrable discrete systems has remained a major challenge. Although Hori et al. \cite{hori2026} obtained the Lax pair for the semi-discrete 2HS equation, a systematic derivation directly from the dKP linear problem has been lacking. Thirdly, a particularly delicate issue lies in preserving the parameter reductions from the 2CH equation to both the classical CH equation and the 2HS equation across all discrete levels. As observed in other reciprocally linked systems \cite{ShengFengYu2024}, discrete parameter limits differ substantially from their continuous counterparts because scaling transformations must be coordinated across the physical variables, the discrete reciprocal transformations, the lattice steps, and the parameters inside the $\tau$-functions.

To facilitate the KP hierarchy reduction, the construction of integrable discretizations, and the subsequent reductions to the CH and 2HS equations, we introduce nonzero real parameters $\mu, \nu$ (with $2\nu - \mu \neq 0$) and rescale the density according to
\[
    \tilde{\rho} = \nu \rho, \qquad \kappa = \frac{2}{\mu} - \frac{1}{\nu}.
\]
After we drop the tilde, system \eqref{2ch-std} takes the form
\begin{align}
    &m_t + u m_x + 2 m u_x - \frac{1}{\nu^2} \rho \rho_x = 0, \label{2ch-1}\\
    &\rho_t + (u \rho)_x = 0, \label{2ch-2}\\
    &m = u - u_{xx} + \frac{2}{\mu} - \frac{1}{\nu}. \label{2ch-3}
\end{align}
If we take $\nu\rightarrow\infty$ and $\mu=2c$ in the 2CH equation \eqref{2ch-1}-\eqref{2ch-3}, we arrive at the CH equation \cite{CamassaHolm1993}
    \begin{align}
        m_t+2mu_x+um_x=0,\quad m=u-u_{xx}+\frac{1}{c}.\label{ch-1}
    \end{align}
In this paper, starting from four bilinear equations derived from the dKP hierarchy through an appropriate Miwa transformation, followed by two dimension reductions and one index reduction, we obtain the Gram-type determinant solution to the 2CH equation \eqref{2ch-1}--\eqref{2ch-3}. Notably, these three reductions can be achieved through a common parameter constraint on the $\tau$-function. Keeping the
spatial step finite gives a semi-discrete system, and keeping both steps finite gives its fully discrete counterpart. By further introducing discrete reciprocal and dependent variable transformations, we construct integrable semi-discrete and fully discrete analogues of the 2CH equation, as well as their $N$-soliton solutions. Moreover,  we derive the associated $2 \times 2$ Lax pairs from the linear spectral problem of the dKP hierarchy and take their continuum limits. We also establish the reductions of both the equations and Lax pairs to those of the CH and 2HS equations. Thus, we construct an integrable fully discrete analogue of the CH equation, a result not reported in the previous literature.

The remainder of this paper is organized as follows. Sec. \ref{results} presents the main results, including the Gram determinant solutions, integrable discretizations, Lax pairs, and reductions to the CH and 2HS equations. Sec. \ref{sol-dynamic} examines the one- and two-soliton solutions of the continuous, semi-discrete, and fully discrete systems, illustrating smooth, loop, and kink profiles as well as soliton interactions. Sec. \ref{c-2ch} derives the bilinear formulation and determinant solutions of the continuous 2CH equation through the KP hierarchy reduction. Secs. \ref{sd-ch} and \ref{fd-2ch} construct the semi-discrete and fully discrete 2CH equations, respectively. Sec. \ref{lemma-proof} proves the underlying bilinear and determinant identities starting from the dKP equation. Sec. \ref{Lax} derives the discrete Lax representations from the linear problem of the dKP hierarchy and establishes their temporal and spatial continuum limits. Sec. \ref{conclusion} is devoted to a brief summary.

\section{Statement of results}\label{results}
In this section, we first state the $\tau$-functions in terms of Gram-type determinants for the 2CH equation \eqref{2ch-1}-\eqref{2ch-3}. Then we present the integrable semi-discrete and fully discrete analogues, together with their $\tau$-functions and corresponding Lax pairs. Finally, we discuss the reductions to the CH and 2HS equations.

\subsection{Gram determinant solutions of the 2CH equation}
\begin{theorem}\label{2ch-soliton}
    The 2CH equation \eqref{2ch-1}-\eqref{2ch-3} admits an $N$-soliton solution
     \begin{align}
            u=\left(\ln\frac{g}{h}\right)_T,\quad \rho=\frac{gh}{sf},\label{dep-tran}
        \end{align}
        \begin{align}
            x=\frac{2\mu\nu}{2\nu-\mu}X+\ln\frac{g}{h},\quad t=T,\label{hodo}
        \end{align}
        where $f,\ s,\ g,\ h$ are determinants given by
        \begin{align}
    f =\tau_{0,0,0},\ s = \tau_{0,0,1}=\tau_{1,1,0},\ g=\tau_{0,1,0},\ h = \tau_{1,0,0},
\end{align}
and $\tau_{n,k,l}$ can be written as
        \begin{align}
         \tau_{n,k, l} &= \left|\delta_{ij} + \frac{1}{p_{i}+q_{j}} \left(-\frac{p_{i}}{q_{j}}\right)^{-n} \left(-\frac{p_{i}-\mu}{q_{j}+\mu}\right)^{-k} \left(-\frac{p_{i}-\nu}{q_{j}+\nu}\right)^{-l} e^{\xi_{i}+\eta_{j}}\right|_{1\leqslant i,j\leqslant N}, 
\end{align}
with
\begin{align}
\xi_{i} &=-\frac{2 \nu p_i}{2\nu-\mu} X - \frac{1}{p_{i}} T+\xi_{i0},\\
\eta_{j} &=-\frac{2 \nu q_j}{2\nu-\mu} X - \frac{1}{q_{j}} T +\eta_{j0},
\end{align}
and
\begin{align}
    \left(p_{i}-\nu\right)\left(q_{i}+\nu\right)=\nu(\mu-\nu).\label{red-c-sol}
\end{align}
\end{theorem}

    \begin{remark}
The $N$-soliton solutions in Theorem \ref{2ch-soliton} are equivalent,
up to a reparametrization, to those of the 2CH equation with negative coupling discussed
in Remark 2.3 of Matsuno \cite{Matsuno2017}.
Indeed, by setting
\[
\rho_{\mathrm M}=\frac{\rho}{\nu},\qquad
\rho_0=\frac1\nu,\qquad
\kappa_M^2=\frac2\mu-\frac1\nu,\qquad
y=\frac{2\mu}{2\nu-\mu}X,\qquad \tau=T,
\]
and identifying Matsuno's $\tau$-functions with
\[
(f_{\mathrm M},\widetilde f_{\mathrm M},
g_{\mathrm M},\widetilde g_{\mathrm M})
=(h,g,s,f),
\]
we obtain
\[
u=\left(\ln\frac{\widetilde f_{\mathrm M}}
{f_{\mathrm M}}\right)_\tau,\qquad
\rho_{\mathrm M}
=\rho_0-\left(\ln\frac{\widetilde g_{\mathrm M}}
{g_{\mathrm M}}\right)_\tau,\qquad
x=\frac{y}{\rho_0}
+\ln\frac{\widetilde f_{\mathrm M}}{f_{\mathrm M}},
\]
where the expression for $\rho_{\mathrm M}$ follows
from Eq. \eqref{bl2}.

Furthermore, the spectral parameters are related by
\[
k_i=-\frac{\nu(p_i+q_i)}{\mu},
\qquad
c_i=-\frac{\mu}{\nu p_iq_i}.
\]
Under the constraint \eqref{red-c-sol}, they satisfy 
\[
(1-\rho_0^2k_i^2)c_i^2
-2\rho_0\kappa^2c_i+\rho_0^4=0,
\]
which is the dispersion relation in \cite{Matsuno2017}.
\end{remark}
A detailed proof will be given in Sec. \ref{c-2ch} using  Hirota's bilinear method and KP-Toda hierarchy reduction. The  properties of one- and two-soliton solutions will be presented and analyzed in  Sec. \ref{sol-dynamic}.

\subsection{Integrable semi-discrete 2CH equation}

\begin{theorem}\label{thm:sd-2ch}
    An integrable semi-discrete analogue of the 2CH equation \eqref{2ch-1}-\eqref{2ch-3} is of the form
    \begin{align}
        \delta_{d+1,T}&=\left(1-\frac{\delta_{d+1}^2}{4}\right)(u_{d+1}-u_d),\label{dis-delta}\\
    \frac {1}{\delta_{d+1}}\left(\log\frac{\rho_{d+1}}{\rho_d}\right)_T
    &=-\frac{u_{d+1}+u_{d}}2-\frac{\rho_{d+1}+\rho_{d}}{\nu\delta_{d+1}}+\frac{2-\mu\lambda}{2(1-\mu\lambda)}
       \left(\lambda-\frac{2\nu-\mu}{\mu\nu}\right)-\frac{2\mu\lambda(1-\nu\lambda)}
          {\nu(1-\mu\lambda)\delta_{d+1}^2},\label{dis-u-eqn}\\
  \frac{u_{d+1}-u_{d}}{\delta_{d+1}}
& =-\frac12 (\log\rho_{d}\rho_{d+1})_T
   -\frac{\rho_{d+1}-\rho_{d}}{2\nu},\label{dis-rho-eqn}
    \end{align}
    where $d\in\mathbb{Z}$ is the spatial lattice index, and
\begin{align}
    \delta_{d+1}=x_{d+1}-x_{d},\ t=T.
\end{align}
    Furthermore, the semi-discrete 2CH equation  has an $N$-soliton solution in which $u_d, \rho_d$ and $\delta_d$ are defined by    
    \begin{equation}
 \rho_d=\frac{g_dh_d}{s_df_d},\qquad
 u_d=\left(\log\frac{g_d}{h_d}\right)_T,\label{dis-urho}
\end{equation}
\begin{align}
    \delta_{d+1}=-2\,
 \frac{g_{d}h_{d+1}-(1-\mu\lambda)g_{d+1}h_{d}}
      {g_{d}h_{d+1}+(1-\mu\lambda)g_{d+1}h_{d}}.\label{dis-dependent}
\end{align}
The $\tau$-functions $s_d,f_d,g_d,h_d$ are
\begin{align}
       f_d =\tau_{0,0,0}(d),\ s_d = \tau_{0,0,1}(d),\ g_d=\tau_{0,1,0}(d),\ h_d = \tau_{1,0,0}(d),
\end{align}
where
\begin{align}
    \tau_{n, k, l}(d)=\left|m_{ij}^{nkl}(d)\right|_{N\times N},
\end{align}
\begin{align*}
    m_{ij}=\delta_{ij}+\frac{1}{p_i+q_j}\left(-\frac{p_{i}}{q_{j}}\right)^{-n} \left(-\frac{p_{i}-\mu}{q_{j}+\mu}\right)^{-k} \left(-\frac{p_{i}-\nu}{q_{j}+\nu}\right)^{-l} \left(\frac{1-\lambda p_i}{1+\lambda q_j}\right)^{-d}e^{-(\frac{1}{p_i}+\frac{1}{q_j})T+\xi_{i0}+\eta_{j0}},
\end{align*}
with the constraint \eqref{red-c-sol}.
\end{theorem}
The detailed proof is given in Sec. \ref{sd-ch}. We now briefly show that the semi-discrete 2CH equation \eqref{dis-delta}-\eqref{dis-rho-eqn} converges to the 2CH equation \eqref{2ch-1}-\eqref{2ch-3} in the continuum limit $\lambda\rightarrow0$.

Recall that
  \begin{align}
            u=\left(\ln\frac{g}{h}\right)_T,\quad \rho=\frac{gh}{sf},\quad
            x=\frac{2\mu\nu}{2\nu-\mu}X+\ln\frac{g}{h},\quad t=T.
        \end{align}
Set $X=-\frac{2\nu-\mu}{2\nu}\lambda d$. It is obvious that as $\lambda\rightarrow0$, $f_d,s_d,g_d,h_d\rightarrow f,s,g,h$. We have
\begin{align}
    u_d\rightarrow u,\quad \rho_d\rightarrow \rho,
\end{align}
and for $x_{0,T}=u_0$,
\begin{align}
    x_{d,T}&=x_{0,T}+\sum_{k=0}^{d}\left(1-\frac{\delta_{k+1}^2}{4}\right)(u_{k+1}-u_k)\notag\\
    &=u_{d}-\sum_{k=0}^{d}\frac{\delta_{k+1}^2}{4}(u_{k+1}-u_k)\rightarrow u.
\end{align}
Thus we  obtain $\partial_T=\partial_t+u\partial_x$. On the other hand, by setting
\begin{align}
    X_{d+1}-X_d=-\frac{2\nu-\mu}{2\nu}\lambda,
\end{align}
we derive
\begin{align}
    x_X&=\lim_{\lambda\rightarrow0}\frac{x_{d+1}-x_d}{X_{d+1}-X_d}=\frac{4\nu}{2\nu-\mu}\lim_{\lambda\rightarrow0}\frac{g_{d}h_{d+1}-(1-\mu\lambda)g_{d+1}h_{d}}{\lambda({g_{d}h_{d+1}+(1-\mu\lambda)g_{d+1}h_{d}})}\notag\\
    &=\frac{4\nu}{2\nu-\mu}\lim_{\lambda\rightarrow0}\frac{g_{d}(h_{d}-\frac{2\nu-\mu}{2\nu}\lambda h_{d,X})-(1-\mu\lambda)(g_{d}-\frac{2\nu-\mu}{2\nu}\lambda g_{d,X})h_{d}+O(\lambda^2)}{\lambda({g_{d}(h_{d}-\frac{2\nu-\mu}{2\nu}\lambda h_{d,X})+(1-\mu\lambda)(g_{d}-\frac{2\nu-\mu}{2\nu}\lambda g_{d,X})h_{d}})+O(\lambda^2)}\notag\\
    &=\frac{2\mu\nu}{2\nu-\mu}+(\ln\frac{g}{h})_X.
\end{align}
Meanwhile, we have
\begin{align}
    \frac{u_{d+1}-u_d}{\delta_{d+1}}\rightarrow u_x,\   \frac{\rho_{d+1}-\rho_d}{\delta_{d+1}}\rightarrow \rho_x.
\end{align}
Thus Eq. \eqref{dis-rho-eqn} gives
\begin{align}
    u_x=-(\partial_t+x_{T}\partial_x)\log\rho=-(\partial_t+u\partial_x)\log\rho,
\end{align}
which is equivalent to Eq. \eqref{2ch-2}. Next, from Eq. \eqref{dis-u-eqn}, we  define
\begin{align}
m_{d+1}&=\frac1{\delta_{d+1}}\partial_T\log\frac{\rho_{d+1}}{\rho_{d}}
       +\frac{u_{d+1}+u_{d}}2+\frac{2\nu-\mu}{\mu\nu}\notag\\
       &=\frac{\mu\lambda(\nu\lambda-1)}{2\nu(1-\mu\lambda)}
       \left(\frac4{\delta_{d+1}^2}-1\right)
       -\frac{\rho_{d+1}+\rho_{d}}{\nu\delta_{d+1}}.\label{dis-m}
\end{align}
When $\lambda\rightarrow0$, we have
\begin{align}
    m_{d+1}\rightarrow \partial_x(\partial_t+u\partial_x)\log\rho+u+\frac{2\nu-\mu}{\mu\nu}=-u_{xx}+u+\frac{2\nu-\mu}{\mu\nu},
\end{align}
which is Eq. \eqref{2ch-3}. Note that
\begin{align}
 (\rho_{d+1}+\rho_{d})_T
& =\frac{\rho_{d+1}+\rho_{d}}2
       \left(\log(\rho_{d+1}\rho_{d})\right)_T
 +\frac{\rho_{d+1}-\rho_{d}}2
       \left(\log\frac{\rho_{d+1}}{\rho_{d}}\right)_T\notag\\
       &=-\frac{(\rho_{d+1}+\rho_{d})(u_{d+1}-u_{d})}{\delta_{d+1}}
   -\frac{(\rho_{d+1}+\rho_{d})(\rho_{d+1}-\rho_{d})}{2\nu}\notag\\
 &\quad+\frac{\delta_{d+1}(\rho_{d+1}-\rho_{d})}{2}
     \left(m_{d+1}-\frac{u_{d+1}+u_{d}}2
                 -\frac{2\nu-\mu}{\mu\nu}\right). \label{eq:rho-sum-time}
\end{align}
Combining  Eq. \eqref{dis-delta} and Eq. \eqref{eq:rho-sum-time}, we obtain
\begin{equation}
\begin{aligned}
 m_{d+1,T}
 &=-2m_{d+1}\frac{u_{d+1}-u_{d}}{\delta_{d+1}}
   +\frac{\rho_{d+1}+\rho_{d}}{2\nu^2}
      \frac{\rho_{d+1}-\rho_{d}}{\delta_{d+1}}\\
 &\quad-\frac{\rho_{d+1}-\rho_{d}}{2\nu}
     \left(m_{d+1}-\frac{u_{d+1}+u_{d}}2
                 -\frac{2\nu-\mu}{\mu\nu}\right)\\
 &\quad-\frac{(\rho_{d+1}+\rho_{d})(u_{d+1}-u_{d})}{4\nu}.
\end{aligned}
 \label{eq:momentum-balance}
\end{equation}
Thus the continuum limit for $m_{d+1,T}$ as $\lambda\rightarrow0$ is
\begin{align}
    m_{T}=-2mu_x+\frac{1}{\nu^2}\rho\rho_x,
\end{align}
which yields
\begin{align}
    m_t+um_x+2mu_x-\frac{1}{\nu^2}\rho\rho_x=0.
\end{align}
Additionally, we  obtain the Lax pair for the semi-discrete 2CH equation.
\begin{proposition}
    \label{sd-2ch-lax}
The semi-discrete 2CH equation \eqref{dis-delta}-\eqref{dis-rho-eqn} admits the following Lax pair
\begin{equation}
 \Psi_{d+1}=L_{d+1}(z)\Psi_d,\qquad
 \Psi_{d,T}=V_d(z)\Psi_d,
 \label{sr:sd-linear}
\end{equation}
where 
\begin{equation}
 L_{d+1}(z)=
 \begin{pmatrix}
 z&\displaystyle-\frac{2z\delta_{d+1}}{\mu(2-\delta_{d+1})}\\[3mm]
 \displaystyle\rho_{d+1}+
 \frac{\mu\lambda(1-\nu\lambda)}{1-\mu\lambda}
 \frac{2+\delta_{d+1}}{2\delta_{d+1}}
 &\displaystyle\frac{\mu z(2+\delta_{d+1})
 -2\rho_{d+1}\delta_{d+1}}{\mu(2-\delta_{d+1})}
 \end{pmatrix},
 \label{sd-lax-L}
\end{equation}
\begin{equation}
 \setlength{\arraycolsep}{4pt}
 V_d(z)=
 \begin{pmatrix}
 \displaystyle\frac{u_d-(\log\rho_d)_T}{2}
 +\frac{\rho_d+1}{2\nu}-\frac{\mu z}{\nu}
 &\displaystyle-\frac z\nu\\[3mm]
 \displaystyle-1+\frac\mu2
 \left[(\log\rho_d)_T-u_d-\frac{\rho_d-1}{\nu}\right]
 &\displaystyle\frac{u_d+(\log\rho_d)_T}{2}
 +\frac{1-\rho_d}{2\nu}
 \end{pmatrix}.
 \label{sd-lax-V}
\end{equation}
\end{proposition}
The derivation of the Lax pair \eqref{sd-lax-L} and \eqref{sd-lax-V} and its continuum limit yielding the Lax pair for the 2CH equation \eqref{2ch-1}-\eqref{2ch-3} are presented in Sec. \ref{Lax}. Here we show that the compatibility condition 
\begin{equation}
 L_{d+1,T}=V_{d+1}L_{d+1}-L_{d+1}V_d,
 \label{sr:sd-zero}
\end{equation} 
yields Eqs. \eqref{dis-delta}-\eqref{dis-rho-eqn}. Note that
\begin{equation}
 \det L_{d+1} (z)
 =\frac{2+\delta_{d+1}}{2-\delta_{d+1}}
 z\left(z+\frac{\lambda(1-\nu\lambda)}{1-\mu\lambda}\right),
 \label{eq:fwd-detL}
\end{equation}
and
\begin{equation}
    \operatorname{tr}V_d=u_d+\frac{1-\mu z}{\nu}.
\end{equation}
The compatibility condition \eqref{sr:sd-zero} gives
\begin{align}
    (\log\det L_{d+1})_T=\operatorname{tr}(L_{d+1}^{-1}L_{d+1,T})=\operatorname{tr}V_{d+1}-\operatorname{tr}V_d,
\end{align}
which implies
\begin{equation}
    \left(\log\frac{2+\delta_{d+1}}{2-\delta_{d+1}}\right)_T=u_{d+1}-u_d.
\end{equation}
Thus we obtain Eq. \eqref{dis-delta}. On the other hand, the $(1,2)$ entry of Eq. \eqref{sr:sd-zero} yields
\begin{align*}
&\bigl[V_{d+1}L_{d+1}-L_{d+1}V_d-L_{d+1,T}\bigr]_{12}\\
={}&\frac{2z\delta_{d+1}}{\mu(2-\delta_{d+1})}
\left[\frac{2\delta_{d+1,T}}
 {\delta_{d+1}(2-\delta_{d+1})}
 -\frac{u_{d+1}-u_d}{2}
 +\frac12(\log\rho_d\rho_{d+1})_T
 +\frac{\rho_{d+1}-\rho_d}{2\nu}\right]\\
 ={}&\frac{2z\delta_{d+1}}{\mu(2-\delta_{d+1})}\left(\frac{2}{\delta_{d+1}(2-\delta_{d+1})}\times {\eqref{dis-delta}}+{\eqref{dis-rho-eqn}}\right).
\end{align*}

The $(1,1)$ entry of
\eqref{sr:sd-zero}, after division by $z$, reads
\begin{align*}
&\frac1z \bigl[V_{d+1}L_{d+1}-L_{d+1}V_d-L_{d+1,T}\bigr]_{11}\\
={}&\frac{u_{d+1}-u_d}{2}
 -\frac12\left(\log\frac{\rho_{d+1}}{\rho_d}\right)_T
 -\frac{\rho_{d+1}+\rho_d}{2\nu}-\frac{\mu\lambda(1-\nu\lambda)}
 {2\nu(1-\mu\lambda)}
 \frac{2+\delta_{d+1}}{\delta_{d+1}}
 -\frac{2\delta_{d+1}}{\mu(2-\delta_{d+1})}\\
&+\frac{\delta_{d+1}}{2-\delta_{d+1}}
 \left[(\log\rho_d)_T-u_d
 -\frac{\rho_d-1}{\nu}\right]\\
 =&\frac{\delta_{d+1}}{2-\delta_{d+1}}\times
\bigl(\eqref{dis-rho-eqn}-\eqref{dis-u-eqn}\bigl).
\end{align*}
Thus, we  derive the semi-discrete 2CH equation \eqref{dis-delta}-\eqref{dis-rho-eqn} from the compatibility condition \eqref{sr:sd-zero}. It can be verified that the remaining two entries of Eq. \eqref{sr:sd-zero}  decompose as
\begin{align*}
&[V_{d+1}L_{d+1}-L_{d+1}V_d-L_{d+1,T}]_{21}\\
=&\frac{\mu\lambda(1-\nu\lambda)}
{(1-\mu\lambda)\delta_{d+1}^2}
\left[
\eqref{dis-delta}
+\frac{\delta_{d+1}(2+\delta_{d+1})}{2}\times
\eqref{dis-rho-eqn}
\right]+\frac{\delta_{d+1}(\mu z-\rho_{d+1})}
{2-\delta_{d+1}}\times
\left(\eqref{dis-u-eqn}-\eqref{dis-rho-eqn}\right),
\end{align*}
\begin{align*}
&[V_{d+1}L_{d+1}-L_{d+1}V_d-L_{d+1,T}]_{22}\\
=&-\frac{4(\mu z-\rho_{d+1})}
{\mu(2-\delta_{d+1})^2}\times\eqref{dis-delta}+\frac{z\delta_{d+1}}{2-\delta_{d+1}}\times
\left(\eqref{dis-u-eqn}-\eqref{dis-rho-eqn}\right)
+\frac{2\delta_{d+1}\rho_{d+1}}
{\mu(2-\delta_{d+1})}\times\eqref{dis-rho-eqn}.
\end{align*}
By virtue of Eqs. \eqref{dis-delta}-\eqref{dis-rho-eqn}, these identities hold automatically.

\subsection{Integrable fully discrete 2CH equation}
 \begin{theorem}\label{thm:fd-2ch}
An integrable fully discrete analogue of the 2CH equation
\eqref{2ch-1}-\eqref{2ch-3} is given by

\begin{align}
(\delta_{d+1}^{r+1}-\delta_{d+1}^r)
 (4-\sigma^2u_{d+1}^ru_d^r)=\sigma(u_{d+1}^r-u_d^r)
 (4-\delta_{d+1}^{r+1}\delta_{d+1}^r),\label{fd-delta-eqn}
\end{align}
\begin{equation}\label{fd-u-eqn}
\begin{aligned}
(2-\delta_{d+1}^r)
 \left(\Gamma_d^r+\frac{\sigma\rho_d^r}{\nu}\right)
 &-(2+\delta_{d+1}^r)\Gamma_{d+1}^r+
 \frac{2\delta_{d+1}^r(1+\sigma/\mu)}{1+\sigma/\nu}
 \left(\Gamma_d^r+\frac{\sigma\rho_d^r}{\nu}\right)
 \Gamma_{d+1}^r\\
&\qquad=
 \frac{\sigma\mu\lambda(\nu\lambda-1)}
 {2\nu(1-\mu\lambda)}
 \left(\frac4{\delta_{d+1}^r}-\delta_{d+1}^r\right),
\end{aligned}
\end{equation}

\begin{align}
&\frac{\left(\Gamma_d^r+\sigma\rho_d^r/\nu\right)
\Gamma_{d+1}^r}{1+\sigma/\nu}=\frac1{2\delta_{d+1}^r}
 \left[
 (2+\delta_{d+1}^r)
 \frac{2+\sigma u_{d+1}^r}{2-\sigma u_{d+1}^r}
 -(2-\delta_{d+1}^r)
 \frac{2+\sigma u_d^r}{2-\sigma u_d^r}
 \right],\label{fd-rho-eqn}
\end{align}
\begin{align}
\rho_d^{r+1}
 =\frac{(1+\sigma/\nu)\rho_d^r}
 {\Gamma_d^r\left(\Gamma_d^r+\sigma\rho_d^r/\nu\right)}
 \frac{2+\sigma u_d^r}{2-\sigma u_d^r}.\label{fd_constraint}
\end{align}
These equations admit $N$-soliton solutions
through the dependent variable transformations
\begin{align}
u_d^r=\frac2\sigma
 \frac{g_d^{r+1}h_d^r-g_d^rh_d^{r+1}}
 {g_d^{r+1}h_d^r+g_d^rh_d^{r+1}},\qquad
\rho_d^r=\frac{g_d^rh_d^r}{s_d^rf_d^r},
\qquad
\Gamma_d^r=\frac{f_d^{r+1}h_d^r}{f_d^rh_d^{r+1}},\label{fd-u_rho}
\end{align}
and the discrete reciprocal transformation
\begin{equation}\label{fd-delta}
\delta_{d+1}^r=x_{d+1}^r-x_d^r
=-2\frac{g_d^rh_{d+1}^r-(1-\mu\lambda)g_{d+1}^rh_d^r}
{g_d^rh_{d+1}^r+(1-\mu\lambda)g_{d+1}^rh_d^r}.
\end{equation}
 Here the $\tau$-functions $s_d^r,f_d^r,g_d^r,h_d^r$ are defined by
 \begin{equation}
 f_d^r=\tau_{0,0,0}(d,r),\quad s_d^r=\tau_{0,0,1}(d,r),\quad
 g_d^r=\tau_{0,1,0}(d,r),\quad h_d^r=\tau_{1,0,0}(d,r),
\end{equation}
 where
  \begin{align}
        \tau_{n,k,l}(d,r)=\left|m_{ij}\right|_{1\leqslant i,j\leqslant N},\quad m_{ij}=\delta_{ij}+\frac{1}{p_i+q_j}\varphi_i\psi_j,\label{fd-gram}
    \end{align}
    \begin{align}
        &\varphi_i=p_i^{-n}(p_i-\mu)^{-k}(p_i-\nu)^{-l}(1-\lambda p_i)^{-d}(1+\sigma p_i^{-1})^{-r},\\
        &\psi_j=(-q_j)^{n}(-q_j-\mu)^{k}(-q_j-\nu)^{l}(1+\lambda q_j)^{d}(1-\sigma q_j^{-1})^{r}.\label{fd-psi}
    \end{align}
with the constraint \eqref{red-c-sol}.
\end{theorem}

A detailed proof is provided in Sec. \ref{fd-2ch}. To take  the continuum limit, set $T=r\sigma$ and let
$\sigma\to0$, with $\mu,\nu,\lambda$ fixed. We have
\begin{align}
    u_d^r\to u_d,\quad \rho_d^r\to\rho_d,\quad \Gamma_d^r\to1.
\end{align} 
Eq. \eqref{fd_constraint} gives
\begin{equation}\label{eq:alpha-time-continuum}
\Gamma_d^r
=1+\frac{\sigma}{2}
\left[u_d-(\log\rho_d)_T-\frac{\rho_d-1}{\nu}\right]
+O(\sigma^2).
\end{equation}
Substituting Eq. \eqref{eq:alpha-time-continuum}, together with
\[
\frac{2+\sigma u_d^r}{2-\sigma u_d^r}
=1+\sigma u_d+O(\sigma^2),
\qquad
\delta_{d+1}^{r+1}
=\delta_{d+1}+\sigma\delta_{d+1,T}+O(\sigma^2),
\]
into Eq. \eqref{fd-delta-eqn}, and comparing the coefficients
of $\sigma$, we obtain Eq. \eqref{dis-delta}.

Next, Eq. \eqref{eq:alpha-time-continuum} implies
\begin{align*}
\Gamma_d^r+\frac{\sigma\rho_d^r}{\nu}
={}&1+\frac{\sigma}{2}
\left[
u_d-(\log\rho_d)_T
+\frac{\rho_d+1}{\nu}
\right]+O(\sigma^2),
\\
\frac{(\Gamma_d^r+\sigma\rho_d^r/\nu)
\Gamma_{d+1}^r}{1+\sigma/\nu}
={}&1+\frac{\sigma}{2}
\left[
u_d+u_{d+1}
-(\log\rho_d\rho_{d+1})_T
+\frac{\rho_d-\rho_{d+1}}{\nu}
\right]+O(\sigma^2).
\end{align*}
On the other hand, the right-hand side of
Eq. \eqref{fd-rho-eqn} can be expanded as
\begin{align}
&\frac{1}{2\delta_{d+1}^r}
\left[
(2+\delta_{d+1}^r)
\frac{2+\sigma u_{d+1}^r}{2-\sigma u_{d+1}^r}
-(2-\delta_{d+1}^r)
\frac{2+\sigma u_d^r}{2-\sigma u_d^r}
\right]\notag\\
&\qquad
=
1+\frac{\sigma}{2\delta_{d+1}}
\left[
(2+\delta_{d+1})u_{d+1}
-(2-\delta_{d+1})u_d
\right]+O(\sigma^2).
\end{align}
Comparing the coefficients of $\sigma$ in
Eq. \eqref{fd-rho-eqn}, we obtain Eq. \eqref{dis-rho-eqn}.

Finally, using
\[
\frac{1+\sigma/\mu}{1+\sigma/\nu}
=1+\sigma\left(\frac1\mu-\frac1\nu\right)
+O(\sigma^2),
\]
we substitute the above expansions into
Eq. \eqref{fd-u-eqn}. Equating the coefficients of $\sigma$ gives
\begin{align*}
0={}&
\frac{2+\delta_{d+1}}{2}
\left[
u_d-(\log\rho_d)_T
+\frac{\rho_d+1}{\nu}
\right]
-\frac{2-\delta_{d+1}}{2}
\left[
u_{d+1}-(\log\rho_{d+1})_T
-\frac{\rho_{d+1}-1}{\nu}
\right]
\\
&+2\delta_{d+1}
\left(\frac1\mu-\frac1\nu\right)
-\frac{\mu\lambda(\nu\lambda-1)}
{2\nu(1-\mu\lambda)}
\left(\frac4{\delta_{d+1}}-\delta_{d+1}\right).
\end{align*}
Rearranging the above equation, we have
\begin{align*}
0={}&
\left(\log\frac{\rho_{d+1}}{\rho_d}\right)_T
+\frac{\delta_{d+1}}{2}(u_{d+1}+u_d)
+\frac{\rho_{d+1}+\rho_d}{\nu}
+\delta_{d+1}
\left(\frac2\mu-\frac1\nu\right)
\\
&-\frac{\mu\lambda(\nu\lambda-1)}
{2\nu(1-\mu\lambda)}
\left(\frac4{\delta_{d+1}}-\delta_{d+1}\right)-\frac{\delta_{d+1}}{2}
\left[
(\log\rho_d\rho_{d+1})_T
+\frac{2(u_{d+1}-u_d)}{\delta_{d+1}}
+\frac{\rho_{d+1}-\rho_d}{\nu}
\right].
\end{align*}
The expression in the square brackets vanishes
by Eq. \eqref{dis-rho-eqn}. Consequently,
\begin{align*}
\frac1{\delta_{d+1}}
\left(\log\frac{\rho_{d+1}}{\rho_d}\right)_T
={}&-\frac{u_{d+1}+u_d}{2}
-\frac{\rho_{d+1}+\rho_d}{\nu\delta_{d+1}}
-\frac2\mu+\frac1\nu
+\frac{\mu\lambda(\nu\lambda-1)}
{2\nu(1-\mu\lambda)}
\left(\frac4{\delta_{d+1}^2}-1\right).
\end{align*}
Since
\[
-\frac2\mu+\frac1\nu
+\frac{\mu\lambda(1-\nu\lambda)}
{2\nu(1-\mu\lambda)}
=
\frac{2-\mu\lambda}{2(1-\mu\lambda)}
\left(\lambda-\frac{2\nu-\mu}{\mu\nu}\right),
\]
 Eq. \eqref{dis-u-eqn} follows. Furthermore, the Lax representation for the fully discrete 2CH equation is stated in the following proposition.

\begin{proposition}\label{fd-2ch-lax}
    The fully discrete 2CH equation
\eqref{fd-delta-eqn}-\eqref{fd_constraint} admits the the following Lax pair
\begin{equation}
 \Psi_{d+1}^r=L_{d+1}^r(z)\Psi_d^r,\qquad
 \Psi_d^{r+1}=M_d^r(z)\Psi_d^r,
 \label{sr:fd-linear}
\end{equation}
where
\begin{equation}
 L_{d+1}^r(z)=
 \begin{pmatrix}
 z&\displaystyle-\frac{2z\delta_{d+1}^r}{\mu(2-\delta_{d+1}^r)}\\[3mm]
 \displaystyle\rho_{d+1}^r+
 \frac{\mu\lambda(1-\nu\lambda)}{1-\mu\lambda}
 \frac{2+\delta_{d+1}^r}{2\delta_{d+1}^r}
 &\displaystyle\frac{\mu z(2+\delta_{d+1}^r)
 -2\rho_{d+1}^r\delta_{d+1}^r}{\mu(2-\delta_{d+1}^r)}
 \end{pmatrix},
 \label{sr:L}
\end{equation}
\begin{equation}
 \setlength{\arraycolsep}{4pt}
 M_d^r(z)=
 \begin{pmatrix}
 \displaystyle\Gamma_d^r+\frac\sigma\nu(\rho_d^r-\mu z)
 &\displaystyle-\frac{\sigma z}{\nu}\\[3mm]
 \displaystyle\left[
 \frac{\mu(\nu+\sigma)}{\nu\Gamma_d^r+\sigma\rho_d^r}
 -(\mu+\sigma)\right]
 \frac{2+\sigma u_d^r}{2-\sigma u_d^r}
 &\displaystyle\frac{\nu+\sigma}{\nu\Gamma_d^r+\sigma\rho_d^r}
 \frac{2+\sigma u_d^r}{2-\sigma u_d^r}
 \end{pmatrix}.
 \label{sr:M}
\end{equation}
\end{proposition}
The derivation of the Lax pair is provided in Sec. \ref{Lax}. We now show how to derive the equation from the compatibility condition
\begin{equation}
 L_{d+1}^{r+1}(z)M_d^r(z)
 =M_{d+1}^r(z)L_{d+1}^r(z).
 \label{sr:fd-zero}
\end{equation}
Note that
\begin{align}
    \det M_d^r= \frac{2+\sigma u_d^r}{\nu(2-\sigma u_d^r)}(\nu+\sigma-\sigma(\mu+\sigma)z).
\end{align}
Taking determinants of both sides of Eq. \eqref{sr:fd-zero} and using \eqref{eq:fwd-detL}, one arrives at
\[
 \frac{2+\delta_{d+1}^{r+1}}{2-\delta_{d+1}^{r+1}}
 \frac{2+\sigma u_d^r}{2-\sigma u_d^r}
 =\frac{2+\delta_{d+1}^r}{2-\delta_{d+1}^r}
 \frac{2+\sigma u_{d+1}^r}{2-\sigma u_{d+1}^r},
\]
which yields Eq. \eqref{fd-delta-eqn} upon cross-multiplication.
The $(1,2)$ entry of Eq. \eqref{sr:fd-zero} gives
\begin{align*}
    &\bigl[ L_{d+1}^{r+1}M_d^r
 -M_{d+1}^rL_{d+1}^r\bigl]_{12}\\
 =&\frac{z(\nu+\sigma)}{\mu(\nu\Gamma_d^r+\sigma\rho_d^r)}\left[\frac{2\delta_{d+1}^r}{2-\delta_{d+1}^r}\times {\eqref{fd-rho-eqn}}-\frac{4}{(2-\delta_{d+1}^{r+1})(2-\delta_{d+1}^r)(2-\sigma u_d^r)(2-\sigma u_{d+1}^r)}\times \eqref{fd-delta-eqn}\right].
\end{align*}
Next, the $(1,1)$ entry is
\begin{align*}
      &\bigl[ L_{d+1}^{r+1}M_d^r
 -M_{d+1}^rL_{d+1}^r\bigl]_{11}\\
 =&\frac{z}{2-\delta_{d+1}^r}\times \eqref{fd-u-eqn}+\left[\mu-\frac{(\mu+\sigma)(\nu\Gamma_d^r+\sigma\rho_d^r)}{\nu+\sigma}\right]\bigl[ L_{d+1}^{r+1}M_d^r
 -M_{d+1}^rL_{d+1}^r\bigl]_{12}.
\end{align*}
Now for the $(2,2)$ entry, we have
\begin{align*}
&\bigl[L_{d+1}^{r+1}M_d^r-M_{d+1}^rL_{d+1}^r\bigr]_{22}\\
=&-\frac{\delta_{d+1}^r(2+\delta_{d+1}^{r+1})}
{\delta_{d+1}^{r+1}(2+\delta_{d+1}^r)}
\left[
\bigl[L_{d+1}^{r+1}M_d^r-M_{d+1}^rL_{d+1}^r\bigr]_{11}
-\frac{\mu(\Gamma_d^r+\sigma\rho_d^r/\nu-\Gamma_{d+1}^r)
(2-\delta_{d+1}^r)}
{2\delta_{d+1}^r\Gamma_{d+1}^r}
\bigl[L_{d+1}^{r+1}M_d^r-M_{d+1}^rL_{d+1}^r\bigr]_{12}
\right]\\
&+\frac{\rho_{d+1}^{r+1}}{z}
\bigl[L_{d+1}^{r+1}M_d^r-M_{d+1}^rL_{d+1}^r\bigr]_{12}+\frac{4z\left[
\frac{1+\sigma/\nu}{\Gamma_{d+1}^r}
+\frac{2\delta_{d+1}^r(\mu+\sigma)}
{\mu(2-\delta_{d+1}^r)}
\right]}
{(2-\delta_{d+1}^{r+1})(2+\delta_{d+1}^r)
(2-\sigma u_d^r)(2-\sigma u_{d+1}^r)}
\times \eqref{fd-delta-eqn}\\
&-\left(
\frac{\sigma z}{\nu}
+\frac{2\delta_{d+1}^r\Gamma_{d+1}^r}
{\mu(2-\delta_{d+1}^r)}
\right)\times
\left.\eqref{fd_constraint}\right|_{d\mapsto d+1}.
\end{align*}
Thus the fully discrete 2CH equation \eqref{fd-delta-eqn}-\eqref{fd_constraint} can be derived from the compatibility condition \eqref{sr:fd-zero}. Finally, the remaining $(2,1)$ entry is
\begin{align*}
&\bigl[L_{d+1}^{r+1}M_d^r-M_{d+1}^rL_{d+1}^r\bigr]_{21}\\
=&\mu\bigl[L_{d+1}^{r+1}M_d^r-M_{d+1}^rL_{d+1}^r\bigr]_{22}+\frac{\rho_{d+1}^{r+1}}{z}
\left(
\bigl[L_{d+1}^{r+1}M_d^r-M_{d+1}^rL_{d+1}^r\bigr]_{11}
-\mu\bigl[L_{d+1}^{r+1}M_d^r-M_{d+1}^rL_{d+1}^r\bigr]_{12}
\right)\\
&+\frac{\mu^2\lambda(1-\nu\lambda)
(\Gamma_d^r+\sigma\rho_d^r/\nu)
(2-\delta_{d+1}^r)(2-\delta_{d+1}^{r+1})}
{4(1-\mu\lambda)\delta_{d+1}^r\delta_{d+1}^{r+1}
\Gamma_{d+1}^r z}
\bigl[L_{d+1}^{r+1}M_d^r-M_{d+1}^rL_{d+1}^r\bigr]_{12}\\
&-\frac{4(\mu+\sigma)z}
{(2-\delta_{d+1}^{r+1})(2-\delta_{d+1}^r)
(2-\sigma u_d^r)(2-\sigma u_{d+1}^r)}
\times \eqref{fd-delta-eqn}+\frac{\mu\lambda(1-\nu\lambda)(1+\sigma/\nu)}
{(1-\mu\lambda)\Gamma_{d+1}^r}
\times \eqref{fd-rho-eqn}\\
&+\left[
\frac{(2+\delta_{d+1}^r)\Gamma_{d+1}^r}
{2-\delta_{d+1}^r}
-\frac{\sigma\mu\lambda(1-\nu\lambda)
(2+\delta_{d+1}^r)}
{2\nu(1-\mu\lambda)\delta_{d+1}^r}
\right]\times 
\left.\eqref{fd_constraint}\right|_{d\mapsto d+1},
\end{align*}
which vanishes without imposing any additional constraint.

\subsection{Reductions to the CH and 2HS equations}
\subsubsection{Reduction to the CH equation}

\paragraph{\textbf{(I) Continuous case.}} Recall the reduction condition from the 2CH equation \eqref{2ch-1}-\eqref{2ch-3} to the CH equation \eqref{ch-1} is
\begin{align}
    \nu\rightarrow\infty,\qquad \mu=2c.
\end{align}
    At the level of the $\tau$-functions, we have
    \begin{align*}
\tau^{\operatorname{2CH}}_{n,k,l}&=\left|\delta_{ij} + \frac{1}{p_{i}+q_{j}} \left(-\frac{p_{i}}{q_{j}}\right)^{-n} \left(-\frac{p_{i}-\mu}{q_{j}+\mu}\right)^{-k} \left(-\frac{p_{i}-\nu}{q_{j}+\nu}\right)^{-l} e^{\xi_{i}+\eta_{j}}\right|_{1\leqslant i,j\leqslant N}\\
&\rightarrow\left|\delta_{ij} + \frac{1}{p_{i}+q_{j}} \left(-\frac{p_{i}}{q_{j}}\right)^{-n} \left(-\frac{p_{i}-2c}{q_{j}+2c}\right)^{-k}e^{\xi_{i}'+\eta_{j}'}\right|_{1\leqslant i,j\leqslant N},
    \end{align*}
    with 
    \begin{align}
\xi_{i}' &=- p_iX - \frac{1}{p_{i}} T+\xi_{i0},\\
\eta_{j}' &=- q_j X - \frac{1}{q_{j}} T +\eta_{j0},
\end{align}
and the constraint \eqref{red-c-sol} becomes
\begin{align}
    q_i=p_i-2c.
\end{align}
The dependent variable transformation \eqref{dep-tran} and the reciprocal transformation \eqref{hodo} tend to
   \begin{align}
            u=\left(\ln\frac{g}{h}\right)_T,\quad \rho=\frac{gh}{f^2},
        \end{align}
        \begin{align}
            x=2cX+\ln\frac{g}{h},\quad t=T,
        \end{align}
which are equivalent to those in \cite{ohta2008} after the parameter shifts $\tilde{p}_i=p_i-c$, $\tilde{q}_j=q_j+c$. 

\paragraph{\textbf{(II) Semi-discrete case.}} As in the continuous case, we can obtain the reduction from the semi-discrete 2CH equation to the semi-discrete CH equation. If we take $\nu\rightarrow\infty$ and $\mu=2c,\ \lambda=\frac{b}{1+bc}$, Eqs. \eqref{dis-delta}-\eqref{dis-rho-eqn} become
    \begin{align}
        \delta_{d+1,T}&=\left(1-\frac{\delta_{d+1}^2}{4}\right)(u_{d+1}-u_d),\label{eq:sd-ch-mesh}\\
    \frac {1}{\delta_{d+1}}\left(\log\frac{\rho_{d+1}}{\rho_d}\right)_T
    &=-\frac{u_{d+1}+u_{d}}2-\frac{1-\frac{4b^2c^2}{\delta_{d+1}^2}}{c(1-b^2{c^2})},\\
  \frac{u_{d+1}-u_{d}}{\delta_{d+1}}
& =-\frac12 (\log\rho_{d}\rho_{d+1})_T
   .\label{eq:sd-ch-momentum}
    \end{align}
The reduction of the $\tau$-functions is straightforward. Eliminating $\rho_{d}$, we then arrive at the semi-discrete CH equation proposed in \cite{ohta2008}. Furthermore,  we set
\[
\hat{z}=\frac{\nu}{2\mu z},\ \widehat{\Psi}_{d}=z^{-d}\Psi_d.
\]
In the limit $\nu\to\infty$, the semi-discrete
2CH Lax pair reduces to the Lax pair for the semi-discrete CH equation.
\begin{proposition}
 The Lax pair for the semi-discrete CH equation \eqref{eq:sd-ch-mesh}-\eqref{eq:sd-ch-momentum} is expressed by
\begin{equation}
\widehat{\Psi}_{d+1}
=L_{d+1}^{\mathrm{CH}}(\hat{z})
\widehat{\Psi}_d,\qquad
\widehat{\Psi}_{d,T}
=V_d^{\mathrm{CH}}(\hat{z})
\widehat{\Psi}_d,
\end{equation}
where
\begin{equation}
L_{d+1}^{\mathrm{CH}}(\hat{z})=
\begin{pmatrix}
1&
-\dfrac{\delta_{d+1}}{c(2-\delta_{d+1})}\\[3mm]
-\dfrac{4c^2b^2\hat{z}(2+\delta_{d+1})}
{(1-b^2c^2)\delta_{d+1}}&
\dfrac{2+\delta_{d+1}}{2-\delta_{d+1}}
\end{pmatrix},
\end{equation}
\begin{equation}
V_d^{\mathrm{CH}}(\hat{z})=
\begin{pmatrix}
\dfrac{u_d-(\log\rho_d)_T}{2}
-\dfrac{1}{2\hat{z}}&
-\dfrac{1}{4c\hat{z}}\\[3mm]
-1+c\left[(\log\rho_d)_T-u_d\right]&
\dfrac{u_d+(\log\rho_d)_T}{2}
\end{pmatrix}.
\end{equation}
\end{proposition}

\paragraph{\textbf{(III) Fully discrete case.}} 
We first take $\nu\to\infty$ and $\mu=2c,\ \lambda=\frac{b}{1+bc}$ in Eqs.
\eqref{fd-delta-eqn}-\eqref{fd_constraint}. Then we derive  the fully discrete CH equation. We summarize this result in the following theorem.

\begin{theorem}\label{prop:fd-ch-reduction}
The fully discrete 2CH equation \eqref{fd-delta-eqn}-\eqref{fd_constraint} reduces to
the following fully discrete CH equation
\begin{align}
 &(4-\sigma^2u_d^ru_{d+1}^r)
 (\delta_{d+1}^{r+1}-\delta_{d+1}^r)
 =\sigma(4-\delta_{d+1}^r\delta_{d+1}^{r+1})
 (u_{d+1}^r-u_d^r),
 \label{eq:fd-ch-mesh}\\
 &\Gamma_d^r\Gamma_{d+1}^r
 =\frac{1}{2\delta_{d+1}^r}
 \left[(2+\delta_{d+1}^r)
 \frac{2+\sigma u_{d+1}^r}{2-\sigma u_{d+1}^r}
 -(2-\delta_{d+1}^r)
 \frac{2+\sigma u_d^r}{2-\sigma u_d^r}\right],
 \label{eq:fd-ch-product}\\
 &(2-\delta_{d+1}^r)\Gamma_d^r
 -(2+\delta_{d+1}^r)\Gamma_{d+1}^r
 +2\delta_{d+1}^r\left(1+\frac{\sigma}{2c}\right)
 \Gamma_d^r\Gamma_{d+1}^r\notag\\
 &\hspace{16mm}=
 \frac{\sigma b^2c}{1-b^2c^2}
 \left(\frac4{\delta_{d+1}^r}-\delta_{d+1}^r\right).
 \label{eq:fd-ch-momentum}
\end{align}
\end{theorem}
\begin{proof}
Since Eq. \eqref{fd-delta-eqn} does not depend on $\nu$,
 Eq. \eqref{eq:fd-ch-mesh} follows immediately.
In the limit $\nu\to\infty$, we have
\[
\frac{\Gamma_d^r+\sigma\rho_d^r/\nu}
{1+\sigma/\nu}
\longrightarrow \Gamma_d^r,
\]
and Eq. \eqref{fd-rho-eqn} reduces to Eq. \eqref{eq:fd-ch-product}.
On the other hand, note that
\[
\frac{\sigma\mu\lambda(\nu\lambda-1)}
{2\nu(1-\mu\lambda)}
\longrightarrow
\frac{\sigma\mu\lambda^2}{2(1-\mu\lambda)}=\frac{\sigma b^2c}{1-b^2c^2}.
\]
Taking the limit in Eq. \eqref{fd-u-eqn} yields
Eq. \eqref{eq:fd-ch-momentum}.
Finally, Eq. \eqref{fd_constraint} becomes
\[
\rho_d^{r+1}
=\frac{\rho_d^r}{(\Gamma_d^r)^2}
\frac{2+\sigma u_d^r}{2-\sigma u_d^r},
\]
which determines the auxiliary density and does not 
affect Eqs. \eqref{eq:fd-ch-mesh}-\eqref{eq:fd-ch-momentum}.
This completes the proof.
\end{proof}

The general $N$-soliton solution of the fully discrete CH equation can also be obtained as a reduction of the fully discrete 2CH equation. We omit the details here. As in the semi-discrete case, the Lax pair of the fully discrete CH equation is given as follows.

\begin{proposition}
    The fully discrete CH equation \eqref{eq:fd-ch-mesh}-\eqref{eq:fd-ch-momentum} is the compatibility condition for the following Lax pair: 
\begin{equation}
\widehat\Psi_{d+1}^r
=L_{d+1}^{r,\mathrm{CH}}(\hat z)\widehat\Psi_d^r,
\qquad
\widehat\Psi_d^{r+1}
=M_d^{r,\mathrm{CH}}(\hat z)\widehat\Psi_d^r,
\end{equation}
where
\begin{equation}
L_{d+1}^{r,\mathrm{CH}}(\hat z)=
\begin{pmatrix}
1&
-\dfrac{\delta_{d+1}^r}{c(2-\delta_{d+1}^r)}
\\[3mm]
-\dfrac{4c^2b^2\hat z(2+\delta_{d+1}^r)}
{(1-b^2c^2)\delta_{d+1}^r}
&
\dfrac{2+\delta_{d+1}^r}{2-\delta_{d+1}^r}
\end{pmatrix},
\end{equation}
and
\begin{equation}
M_d^{r,\mathrm{CH}}(\hat z)=
\begin{pmatrix}
\Gamma_d^r-\dfrac{\sigma}{2\hat z}
&
-\dfrac{\sigma}{4c\hat z}
\\[3mm]
\left(\dfrac{2c}{\Gamma_d^r}-2c-\sigma\right)
\dfrac{2+\sigma u_d^r}{2-\sigma u_d^r}
&
\dfrac{1}{\Gamma_d^r}
\dfrac{2+\sigma u_d^r}{2-\sigma u_d^r}
\end{pmatrix}.
\end{equation}
\end{proposition}

\subsubsection{Reduction to the 2HS equation}

\paragraph{\textbf{(I) Continuous case.}} 
We  introduce the following scaling transformation
\begin{equation}\label{eq:sw-matsuno-variables}
 u=\varepsilon^2\widehat u,\quad
 \rho=\widehat\rho,\quad m=\widehat m,\quad
 x=\varepsilon\widehat x,\quad
 t=\frac{\widehat t}{\varepsilon},\quad
 \nu=\frac{\nu_0}{\varepsilon}.
\end{equation}
Substituting these scalings into the 2CH equation
\eqref{2ch-1}-\eqref{2ch-3} and dividing by $\varepsilon$
yield, as $\varepsilon\to0$, the 2HS equation,
\begin{align}
 &\widehat m_{\widehat t}+\widehat u\widehat m_{\widehat x}
 +2\widehat u_{\widehat x}\widehat m
 -\frac{\widehat\rho\widehat\rho_{\widehat x}}{\nu_0^2}=0, \qquad \widehat m=-\widehat u_{\widehat x\widehat x}+\frac{2}{\mu}\label{2hs-1},\\
 &\widehat\rho_{\widehat t}
 +(\widehat u\widehat\rho)_{\widehat x}=0.\label{2hs-2}
\end{align}

We next take the same limit directly in the $\tau$-functions and set
\begin{equation}\label{eq:sw-matsuno-spectral}
 X=\varepsilon Y,\qquad T=\frac{\widehat t}{\varepsilon},\qquad
 p_i=\frac{P_i}{\varepsilon},\qquad
 q_i=\frac{Q_i(\varepsilon)}{\varepsilon}.
\end{equation}
The reduction constraint $(p_i-\nu)(q_i+\nu)=\nu(\mu-\nu)$
then becomes
\begin{equation}\label{eq:sw-matsuno-constraint}
 (P_i-\nu_0)(Q_i(\varepsilon)+\nu_0)
 =\nu_0(\varepsilon\mu-\nu_0),\qquad
 Q_i(\varepsilon)=\frac{\nu_0(\varepsilon\mu-P_i)}{P_i-\nu_0},
\end{equation}
so that $Q_i(\varepsilon)\to Q_i=\nu_0P_i/(\nu_0-P_i)$.
Since $(p_i+q_j)^{-1}=\varepsilon/(P_i+Q_j(\varepsilon))$,
we normalize the phase constants with
$e^{\xi_{i0}+\eta_{j0}}=\varepsilon^{-1}e^{\theta_{i0}+\phi_{j0}}$.
With this normalization the limit becomes
\begin{equation}\label{eq:sw-matsuno-gram}
 \tau_{n,k,l}^{\mathrm{HS}}=
 \det_{1\le i,j\le N}\!\left[
 \delta_{ij}+\frac{e^{\theta_i+\phi_j}}{P_i+Q_j}
 \left(-\frac{P_i}{Q_j}\right)^{-(n+k)}
 \left(-\frac{P_i-\nu_0}{Q_j+\nu_0}\right)^{-l}
 \right],
\end{equation}
where
\begin{equation}\label{eq:sw-matsuno-phases}
 \theta_i=-P_iY-\frac{\widehat t}{P_i}+\theta_{i0},\qquad
 \phi_j=-Q_jY-\frac{\widehat t}{Q_j}+\phi_{j0}.
\end{equation}
In particular, we put
$f_0=\tau_{0,0,0}^{\mathrm{HS}}$,
$h_0=\tau_{1,0,0}^{\mathrm{HS}}=\tau_{0,1,0}^{\mathrm{HS}}$,
and $s_0=\tau_{0,0,1}^{\mathrm{HS}}$.

Note that
\[
 \frac{-(q_j+\mu)/(p_i-\mu)}{-q_j/p_i}
 =\frac{1+\varepsilon\mu/Q_j(\varepsilon)}
 {1-\varepsilon\mu/P_i}
 =1+\varepsilon\mu \left(\frac1{P_i}+\frac1{Q_j}\right)
 +O(\varepsilon^2),
\]
and $\partial_{\widehat t}e^{\theta_i+\phi_j}
=-(P_i^{-1}+Q_j^{-1})e^{\theta_i+\phi_j}$. We have
\begin{equation}\label{eq:sw-matsuno-first-order}
 g_\varepsilon-h_\varepsilon
 =-\varepsilon\mu\partial_{\widehat t}h_0
 +O(\varepsilon^2).
\end{equation}
Consequently, $u=\partial_T\log(g_\varepsilon/h_\varepsilon)$
and the reciprocal transformation
$x=2\mu\nu X/(2\nu-\mu)+\log(g_\varepsilon/h_\varepsilon)$
yield
\begin{equation}\label{eq:sw-matsuno-fields}
 \widehat u=-\mu(\log h_0)_{\widehat t\widehat t},\qquad
 \widehat\rho=\frac{h_0^2}{s_0f_0},\qquad
 \widehat x=\mu Y-\mu (\log h_0)_{\widehat t},
\end{equation}
which are consistent with those in \cite{hori2026,LFY2016}.

\paragraph{\textbf{(II) Semi-discrete case.}} We take
\begin{equation}\label{eq:swm-common-scaling}
 u^{\mathrm{2CH}}=\varepsilon^2u,\qquad
 \rho^{\mathrm{2CH}}=\rho,\qquad
 \nu=\frac{\nu_0}{\varepsilon},\qquad
 \lambda=\varepsilon\lambda_0,\qquad
 \delta_{d+1}^{\mathrm{2CH}}=\varepsilon\delta_{d+1},
 \qquad T=\frac t\varepsilon.
\end{equation}
Taking $\varepsilon\to0$, we obtain the following proposition.
\begin{proposition}\label{prop:swm-sd}
Under \eqref{eq:swm-common-scaling}, as $\varepsilon\to0$, the
semi-discrete 2CH equation \eqref{dis-delta}-\eqref{dis-rho-eqn}
reduces to the semi-discrete 2HS equation
\begin{align}
 \delta_{d+1,t}&=u_{d+1}-u_d,\label{eq:swm-sd-mesh}\\
 \left(\log\frac{\rho_{d+1}}{\rho_d}\right)_t
 &=-\frac{\rho_{d+1}+\rho_d}{\nu_0}
   -\frac{2\delta_{d+1}}{\mu}
   -\frac{2\mu\lambda_0(1-\nu_0\lambda_0)}
    {\nu_0\delta_{d+1}},\label{eq:swm-sd-ratio}\\
 \frac{u_{d+1}-u_d}{\delta_{d+1}}
 &=-\frac12(\log\rho_d\rho_{d+1})_t
   -\frac{\rho_{d+1}-\rho_d}{2\nu_0}.
 \label{eq:swm-sd-product}
\end{align}
\end{proposition}
\begin{proof}
Since $\partial_T=\varepsilon\partial_t$, Eqs. \eqref{dis-delta} and \eqref{dis-rho-eqn} yield \eqref{eq:swm-sd-mesh} and
\eqref{eq:swm-sd-product}, respectively. Moreover,
\[
 \frac{2-\mu\lambda}{2(1-\mu\lambda)}
 \left(\lambda-\frac{2\nu-\mu}{\mu\nu}\right)
 \longrightarrow-\frac2\mu,
 \qquad
 \frac{2\mu\lambda(1-\nu\lambda)}
 {\nu(1-\mu\lambda)(\delta_{d+1}^{\mathrm{2CH}})^2}
 \longrightarrow
 \frac{2\mu\lambda_0(1-\nu_0\lambda_0)}
 {\nu_0\delta_{d+1}^2}.
\]
Eq. \eqref{dis-u-eqn} thus gives \eqref{eq:swm-sd-ratio}.
\end{proof}

To derive the corresponding solutions directly from the 2CH Gram
determinant, we  take
\begin{equation}\label{eq:swm-spectral-scaling}
 p_i=\frac{P_i}{\varepsilon},\qquad
 q_i=\frac{Q_i(\varepsilon)}{\varepsilon}.
\end{equation}

Furthermore, put
\begin{equation}
\widetilde z=\frac{\varepsilon\nu_0}{2\mu z},
\qquad
\widetilde\Psi_d
=\lim_{\varepsilon\to0}
\left[
(1-\mu\lambda)^d\frac{g_d}{h_d}
\right]^{\frac1{2\varepsilon}}
\begin{pmatrix}1&0\\0&\varepsilon\end{pmatrix}
z^{-d}\Psi_d.
\end{equation}
In the limit $\varepsilon\to0$, the
semi-discrete 2CH Lax pair reduces
to the following Lax pair for the semi-discrete 2HS equation.

\begin{proposition}
The Lax pair for the semi-discrete 2HS equation
\eqref{eq:swm-sd-mesh}--\eqref{eq:swm-sd-product}
is expressed by
\begin{equation}
\widetilde\Psi_{d+1}
=L_{d+1}^{\mathrm{2HS}}(\widetilde z)
\widetilde\Psi_d,
\qquad
\widetilde\Psi_{d,t}
=V_d^{\mathrm{2HS}}(\widetilde z)
\widetilde\Psi_d,
\end{equation}
where
\begin{equation}
L_{d+1}^{\mathrm{2HS}}(\widetilde z)
=e^{\delta_{d+1}/2}
\begin{pmatrix}
1&-\dfrac{\delta_{d+1}}{\mu}\\[2mm]
\dfrac{2\mu\widetilde z}{\nu_0}
\left(\rho_{d+1}
+\dfrac{\mu\lambda_0(1-\nu_0\lambda_0)}
{\delta_{d+1}}\right)
&
1-\dfrac{2\widetilde z\rho_{d+1}\delta_{d+1}}
{\nu_0}
\end{pmatrix},
\end{equation}
and
\begin{equation}
V_d^{\mathrm{2HS}}(\widetilde z)
=
\begin{pmatrix}
\dfrac{u_d-(\log\rho_d)_t}{2}
+\dfrac{\rho_d+1}{2\nu_0}
&
-\dfrac{1}{2\mu\widetilde z}\\[2mm]
-1&
\dfrac{u_d+(\log\rho_d)_t}{2}
+\dfrac{1-\rho_d}{2\nu_0}
\end{pmatrix}.
\end{equation}
\end{proposition}

\begin{remark}
  The forms of the semi-discrete 2HS equation and the Lax pair presented here differ somewhat from those of Hori et al.~\cite{hori2026}. The difference originates from a different choice of the discrete reciprocal transformation; the two formulations are related by a gauge transformation combined with a coordinate transformation.
\end{remark}

\paragraph{\textbf{(III) Fully discrete case.}} As in the continuous and semi-discrete cases, we can obtain an integrable fully discrete 2HS equation.
\begin{proposition}\label{prop:swm-fd}
Keep $\mu,\nu_0,\lambda_0,\sigma_0$ fixed and impose
\eqref{eq:swm-common-scaling} but replace $T=t/\varepsilon$ by
$\sigma=\sigma_0/\varepsilon$. Then, as $\varepsilon\to 0$, the fully discrete 2CH
equation \eqref{fd-delta-eqn}-\eqref{fd_constraint} reduces to
\begin{align}
 \delta_{d+1}^{r+1}-\delta_{d+1}^r
 &=\sigma_0(u_{d+1}^r-u_d^r),\label{eq:swm-fd-mesh}\\
 \frac{\rho_d^{r+1}}{\rho_d^r}\Gamma_d^r\delta_{d+1}^{r+1}
 &=\Gamma_{d+1}^r\delta_{d+1}^r,\label{eq:swm-fd-product}\\
 \Gamma_{d+1}^r-\Gamma_d^r
 &=\frac{\sigma_0\rho_d^r}{\nu_0}
 +\frac{\sigma_0\delta_{d+1}^{r+1}}\mu
 +\frac{\sigma_0\mu\lambda_0(1-\nu_0\lambda_0)}
 {\nu_0\delta_{d+1}^r},\label{eq:swm-fd-momentum}\\
 \rho_d^{r+1}&=\frac{(1+\sigma_0/\nu_0)\rho_d^r}
 {\Gamma_d^r(\Gamma_d^r+\sigma_0\rho_d^r/\nu_0)}.
 \label{eq:swm-fd-density}
\end{align}
\end{proposition}
\begin{proof}
We have
\[
 \frac{2+\sigma u_d^{r,\mathrm{2CH}}}
 {2-\sigma u_d^{r,\mathrm{2CH}}}
 =1+\varepsilon\sigma_0u_d^r+O(\varepsilon^2).
\]
The mesh equation gives \eqref{eq:swm-fd-mesh}, while the
local density update leads to \eqref{eq:swm-fd-density}.
The limit of \eqref{fd-rho-eqn} is
\begin{equation}\label{eq:swm-fd-intermediate}
 \frac{(\Gamma_d^r+\sigma_0\rho_d^r/\nu_0)
 \Gamma_{d+1}^r}{1+\sigma_0/\nu_0}
 =1+\frac{\sigma_0(u_{d+1}^r-u_d^r)}{\delta_{d+1}^r}
 =\frac{\delta_{d+1}^{r+1}}{\delta_{d+1}^r}.
\end{equation}
Combining this with \eqref{eq:swm-fd-density} yields
\eqref{eq:swm-fd-product}.  The limit of \eqref{fd-u-eqn},
after division by two, reads
\[
 \Gamma_d^r+\frac{\sigma_0\rho_d^r}{\nu_0}
 -\Gamma_{d+1}^r
 +\frac{\sigma_0\delta_{d+1}^r}{\mu}
 \frac{(\Gamma_d^r+\sigma_0\rho_d^r/\nu_0)
 \Gamma_{d+1}^r}{1+\sigma_0/\nu_0}
 =\frac{\sigma_0\mu\lambda_0(\nu_0\lambda_0-1)}
 {\nu_0\delta_{d+1}^r}.
\]
Applying \eqref{eq:swm-fd-intermediate} gives
\eqref{eq:swm-fd-momentum}.
\end{proof}
Following the same normalization as in Eq.~\eqref{eq:swm-spectral-scaling}, we obtain the general determinant-form \(\tau\)-functions for the fully discrete 2HS equation. The Lax pair for this equation is given in the following proposition.
\begin{proposition}
The Lax pair for the fully discrete 2HS equation
\eqref{eq:swm-fd-mesh}--\eqref{eq:swm-fd-density}
reads
\begin{equation}
\widetilde\Psi_{d+1}^r
=L_{d+1}^{r,\mathrm{2HS}}(\widetilde z)
\widetilde\Psi_d^r,
\qquad
\widetilde\Psi_d^{r+1}
=M_d^{r,\mathrm{2HS}}(\widetilde z)
\widetilde\Psi_d^r,
\end{equation}
where
\begin{equation}
L_{d+1}^{r,\mathrm{2HS}}(\widetilde z)
=e^{\delta_{d+1}^r/2}
\begin{pmatrix}
1&-\dfrac{\delta_{d+1}^r}{\mu}\\[2mm]
\dfrac{2\mu\widetilde z}{\nu_0}
\left(\rho_{d+1}^r
+\dfrac{\mu\lambda_0(1-\nu_0\lambda_0)}
{\delta_{d+1}^r}\right)
&
1-\dfrac{2\widetilde z\rho_{d+1}^r
\delta_{d+1}^r}{\nu_0}
\end{pmatrix},
\end{equation}
and
\begin{equation}
M_d^{r,\mathrm{2HS}}(\widetilde z)
=e^{\sigma_0u_d^r/2}
\begin{pmatrix}
\Gamma_d^r+\dfrac{\sigma_0\rho_d^r}{\nu_0}
&
-\dfrac{\sigma_0}{2\mu\widetilde z}\\[2mm]
-\sigma_0&
\dfrac{\nu_0+\sigma_0}
{\nu_0\Gamma_d^r+\sigma_0\rho_d^r}
\end{pmatrix}.
\end{equation}
\end{proposition}

\section{Properties of soliton solutions}\label{sol-dynamic}
In this section, we aim to investigate the properties of soliton solutions for the continuous, semi-discrete, and fully discrete 2CH equations presented in Theorems \ref{2ch-soliton}, \ref{thm:sd-2ch}, and \ref{thm:fd-2ch}. Under the spectral
constraint \eqref{red-c-sol}, let
\begin{equation}
 q_i=\frac{\nu(\mu-p_i)}{p_i-\nu},\qquad
 \alpha_i=-\frac{q_i+\mu}{p_i-\mu},\qquad
 \beta_i=-\frac{q_i}{p_i},\qquad
 \gamma_i=-\frac{q_i+\nu}{p_i-\nu}=\alpha_i\beta_i.
 \label{eq:soliton-parameters}
\end{equation}

\subsection{One-soliton solutions}
\begin{figure}[H]
	\centering
	\subfigure[Loop soliton $u$]
    {\label{1loop-2ch-c-u}
	    \includegraphics[width=1.5in]{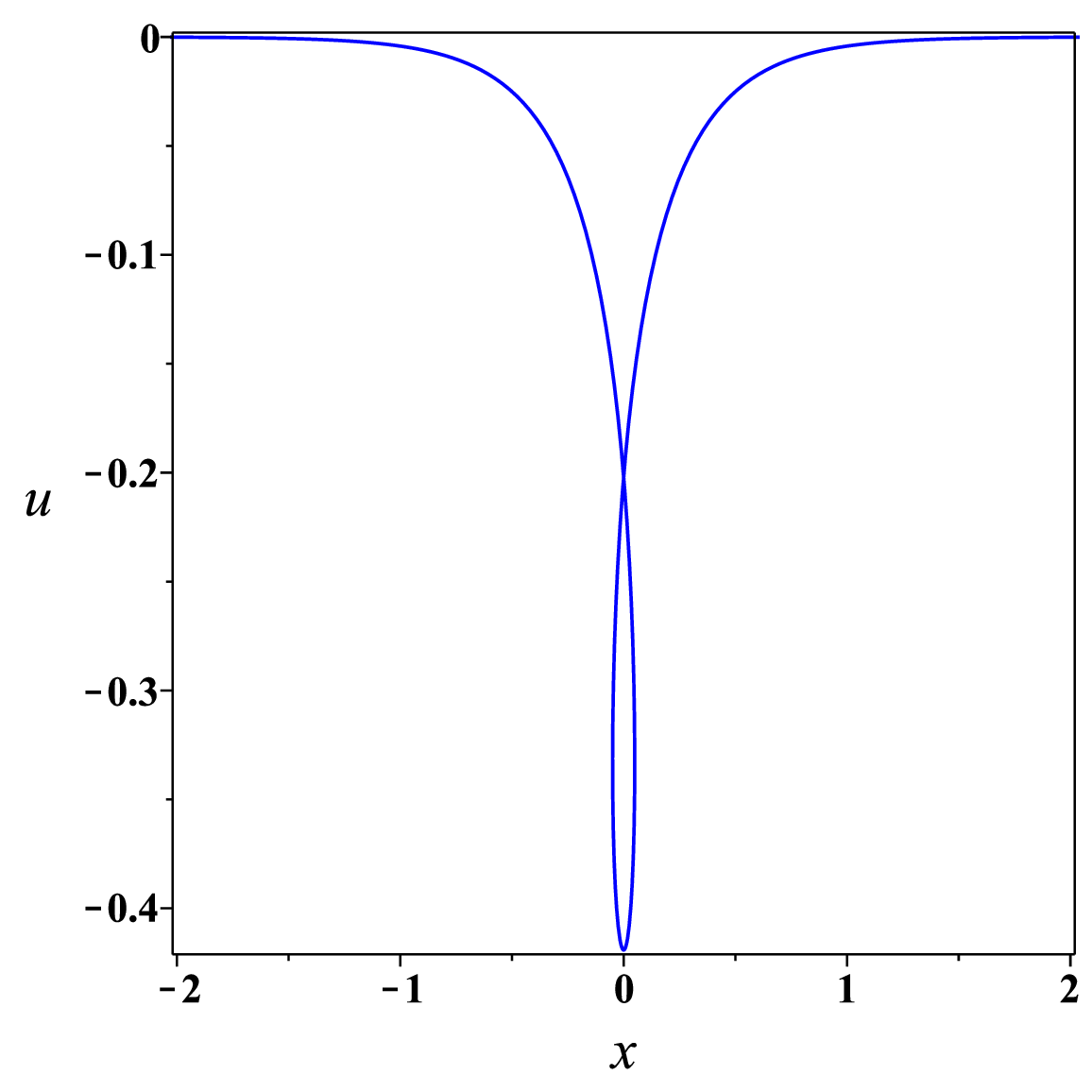}
    }
	\hspace*{3em}
    	\subfigure[Smooth soliton $u$]
	{\label{1sm-2ch-c-u}
		\includegraphics[width=1.5in]{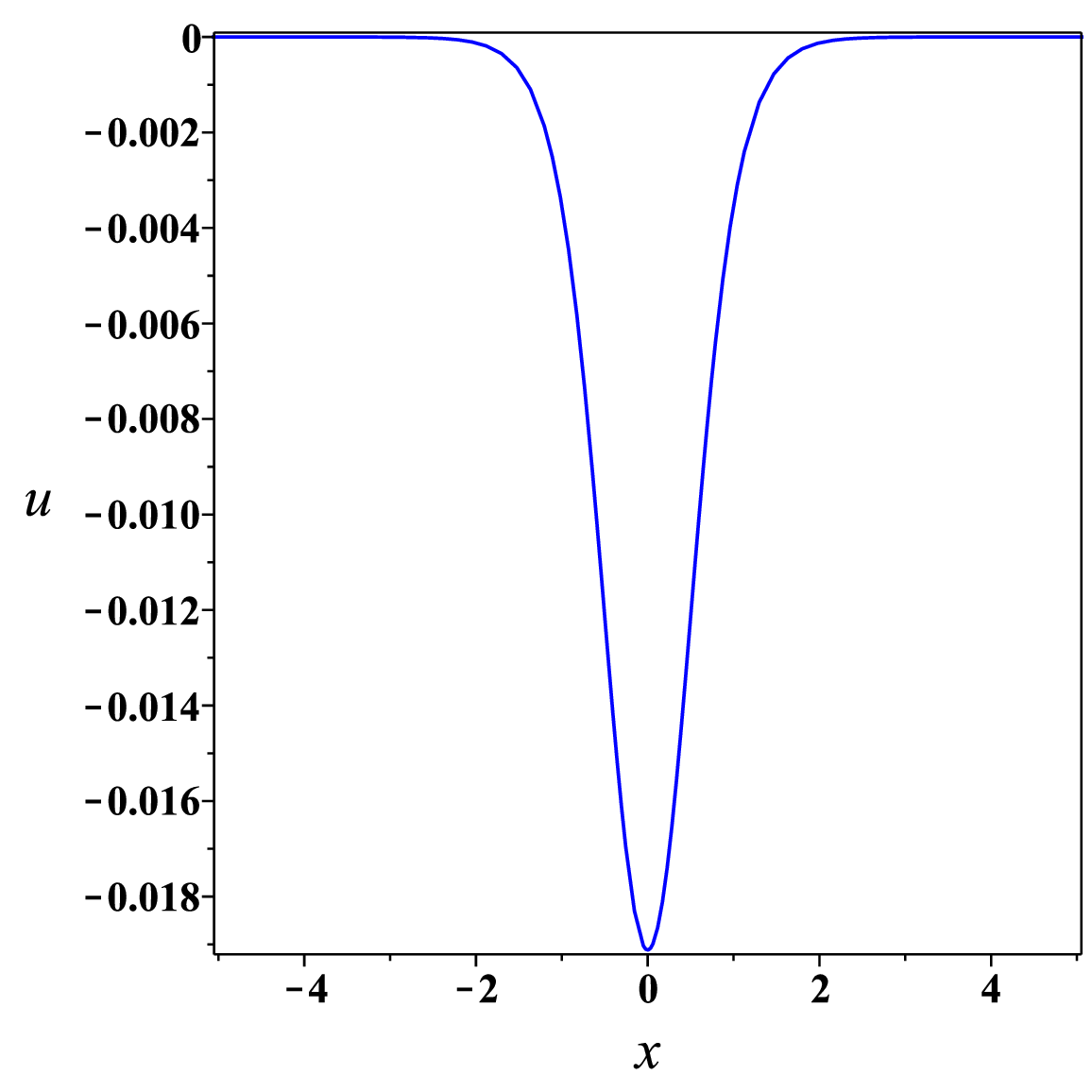}
	}
    \hspace*{3em}
    	\subfigure[Kink soliton $u$]
	{\label{1kink-2ch-c-u}
		\includegraphics[width=1.5in]{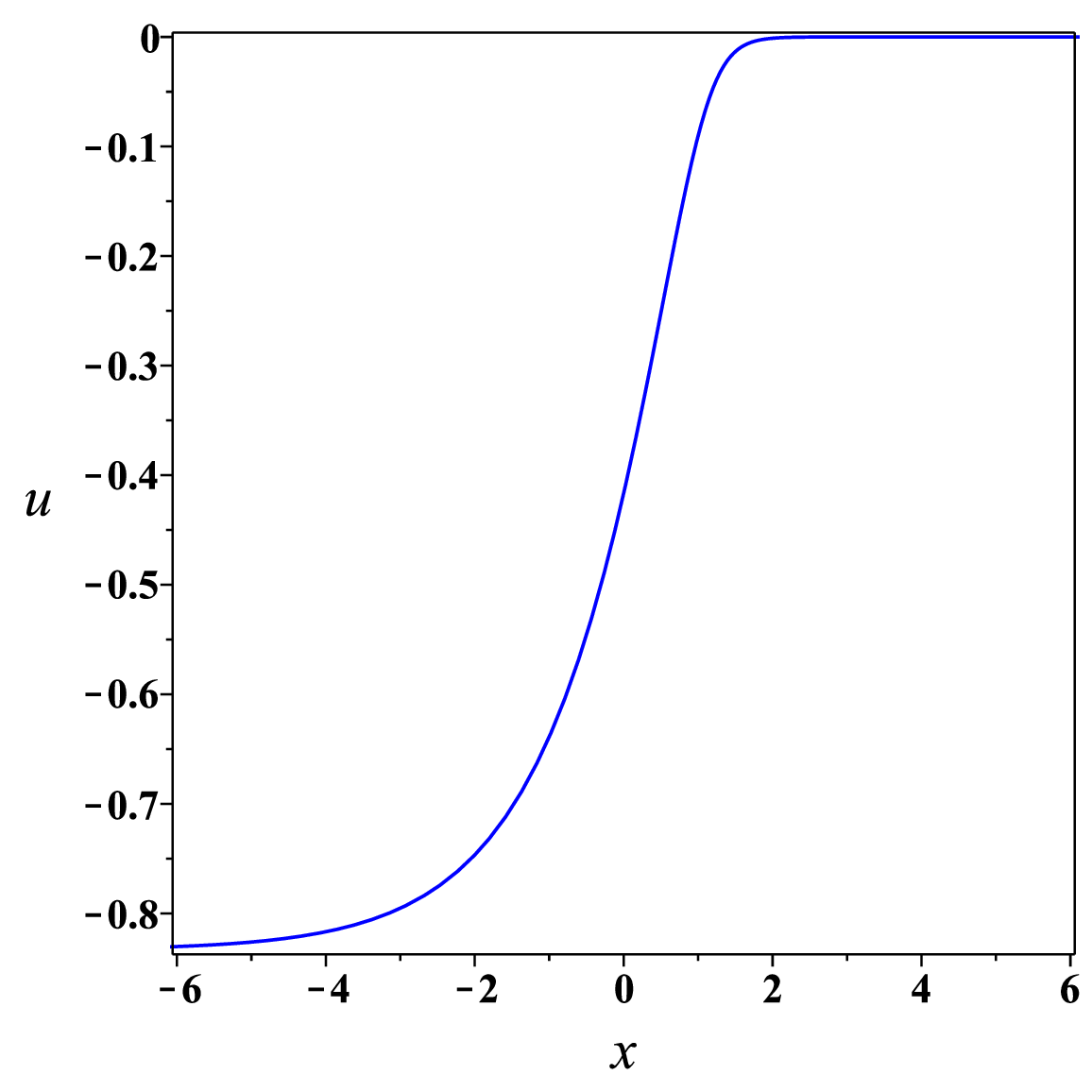}
	}
	\\
	\subfigure[Singular solution $\rho$]
	{\label{1loop-2ch-c-rho}
		\includegraphics[width=1.5in]{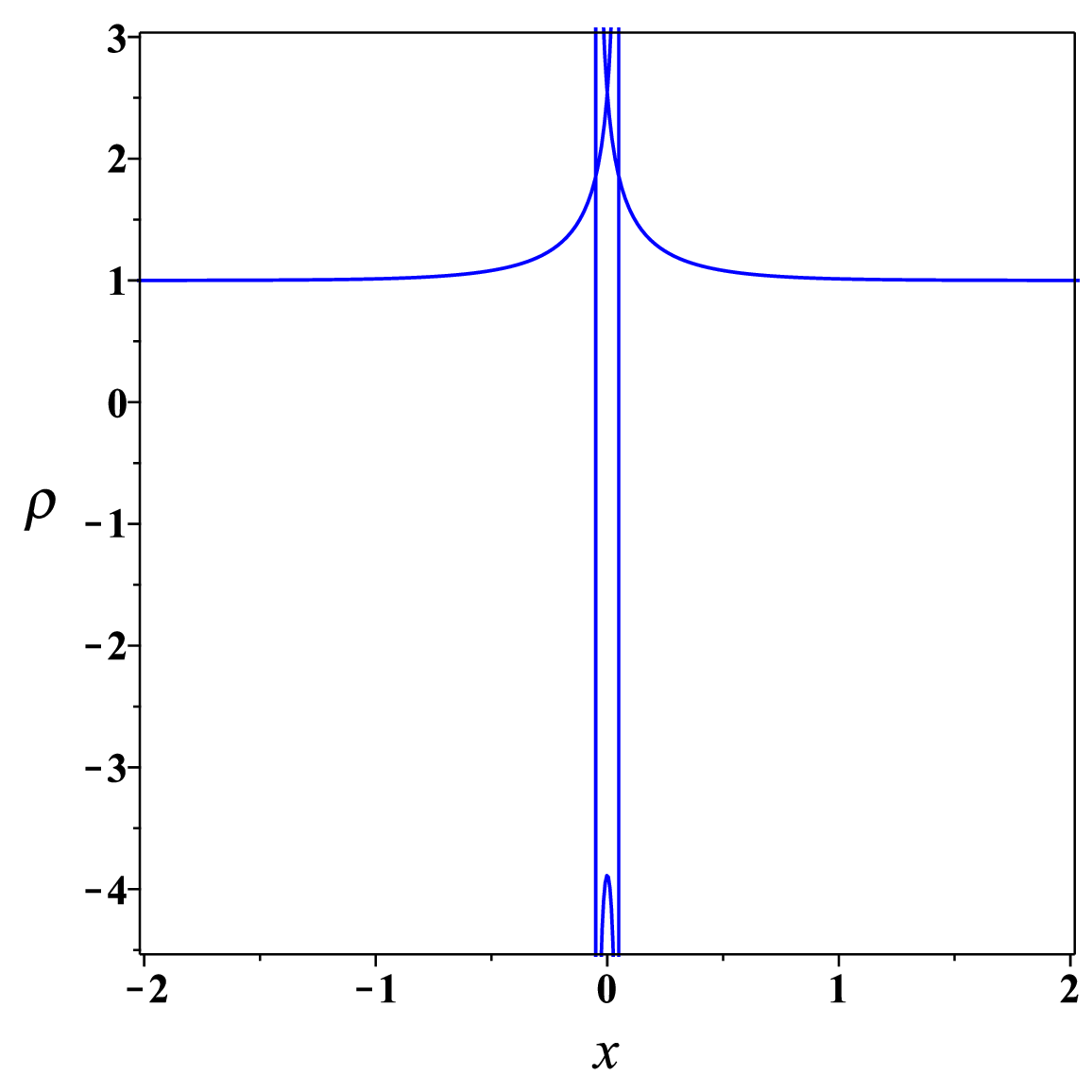}
	}
	\hspace*{3em}
    	\subfigure[Smooth soliton $\rho$]
	{\label{1sm-2ch-c-rho}
		\includegraphics[width=1.5in]{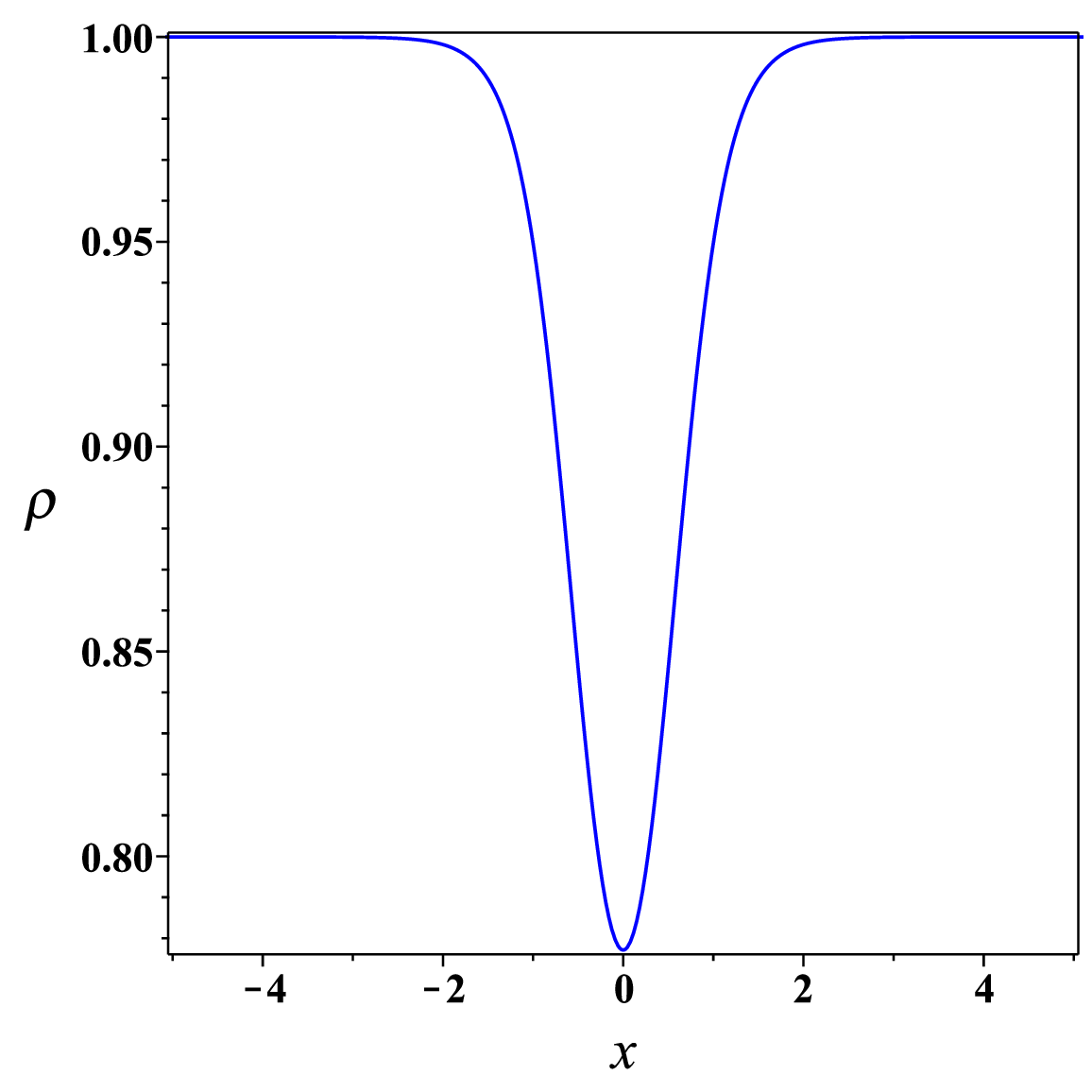}
	}
    \hspace*{3em}
    	\subfigure[Kink soliton $\rho$]
	{\label{1kink-2ch-c-rho}
		\includegraphics[width=1.5in]{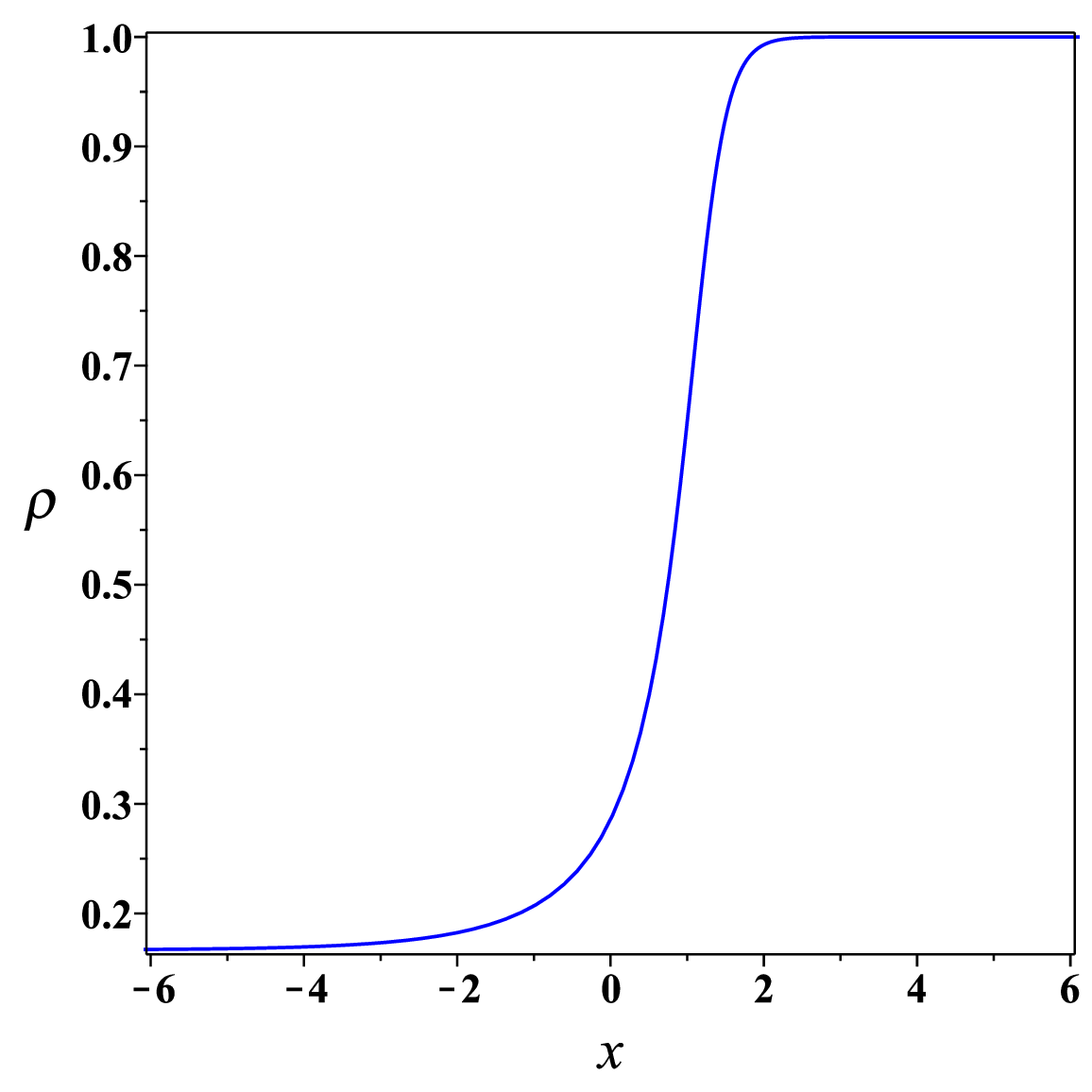}
	}
	\caption{One-soliton solutions of the 2CH equation for different parameter values. Top: $u$; bottom: $\rho$. (a), (d): $\mu=1,\nu=2,p=-2$; (b), (e): $\mu=1,\nu=2,p=6$; (c), (f):  $\mu=1,\nu=1,p=6$. $\vartheta_0$ is chosen so that the wave is centered at $0$. }\label{1sol-2ch-c}
    \end{figure}

For $N=1$, we suppress the subscripts on $p,q,\alpha,\beta,\gamma$. The $\tau$-functions for the one-soliton solutions of the 2CH equation are
\begin{equation}
 f=1+e^{\vartheta},\qquad
 g=1+\alpha e^{\vartheta},\qquad
 h=1+\beta e^{\vartheta},\qquad
 s=1+\alpha\beta e^{\vartheta}.
 \label{eq:one-soliton-tau}
\end{equation}
In the continuous case, the phase $\vartheta$ reads
\begin{equation}
 \vartheta^{\text{con}}=-\frac{2\nu(p+q)}{2\nu-\mu}
 X-\left(\frac1{p}+\frac1{q}\right)T+\vartheta_0.
 \label{eq:soliton-phase-continuous}
\end{equation}
Here $\exp\vartheta_0=\exp(\xi_0+\eta_0)/(p+q)$.
For the continuous 2CH equation, we
set
\[
\eta=\frac12\ln(\alpha\beta),\qquad
\Delta=\frac12\ln\frac{\alpha}{\beta},\qquad
\zeta=\frac12(\vartheta+\eta).
\]
Then the one-soliton solution can be rewritten as
\begin{align}
u(X,T)
&=-\left(\frac1p+\frac1q\right)
\frac{\sinh\Delta}
{\cosh(2\zeta)+\cosh\Delta}, \label{eq:one-u-continuous}\\
\rho(X,T)
&=\frac{\cosh(2\zeta)+\cosh\Delta}
{\cosh(2\zeta)+\cosh\eta}=1-\frac{(\alpha-1)(\beta-1)}{2\sqrt{\alpha\beta}}\frac{1}
{\cosh(2\zeta)+\cosh\eta},\label{eq:one-rho-continuous}\\
x(X,T)
&=\frac{2\mu\nu}{2\nu-\mu}X+\Delta
+\ln\frac{\cosh(\zeta+\Delta/2)}
{\cosh(\zeta-\Delta/2)},\qquad t=T.\label{eq:one-x-continuous}
\end{align}
From Eq. \eqref{xX}, we know that
\begin{align}
    x_X=\frac{2\mu\nu}{(2\nu-\mu)\rho}.
\end{align}
Therefore, if there are multivalued solutions, $\rho$ will be singular. Figs. \ref{1loop-2ch-c-u} and \ref{1loop-2ch-c-rho} illustrate the loop soliton $u$ and the corresponding singular solution $\rho$. When $\mu=\nu$, we obtain the kink soliton solution to the 2CH equation; see Figs. \ref{1kink-2ch-c-u} and \ref{1kink-2ch-c-rho}.

Sufficient conditions for single-valued, smooth soliton solutions are $0<\mu<\nu$ and
$p>\nu+\sqrt{\nu(\nu-\mu)}$. Under these conditions, we have
$0<\alpha,\beta<1$, $\rho>0$, and
$x_X>0$. The solution attains a negative
minimum at $e^{\vartheta}=(\alpha\beta)^{-1/2}$, namely
\begin{equation}
 u_{\min}
 =-\left(\frac1p+\frac1q\right)
 \frac{\alpha-\beta}{(\sqrt\alpha+\sqrt\beta)^2},
 \qquad
 \rho_{\min}=1-\frac{(1-\alpha)(1-\beta)}
 {(1+\sqrt{\alpha\beta})^2}.
 \label{eq:one-extrema}
\end{equation}

\begin{figure}[H]
	\centering
	\subfigure[Loop soliton for the semi-discrete 2CH equation]
    {\label{1loop-2ch-sd-u}
	    \includegraphics[width=1.5in]{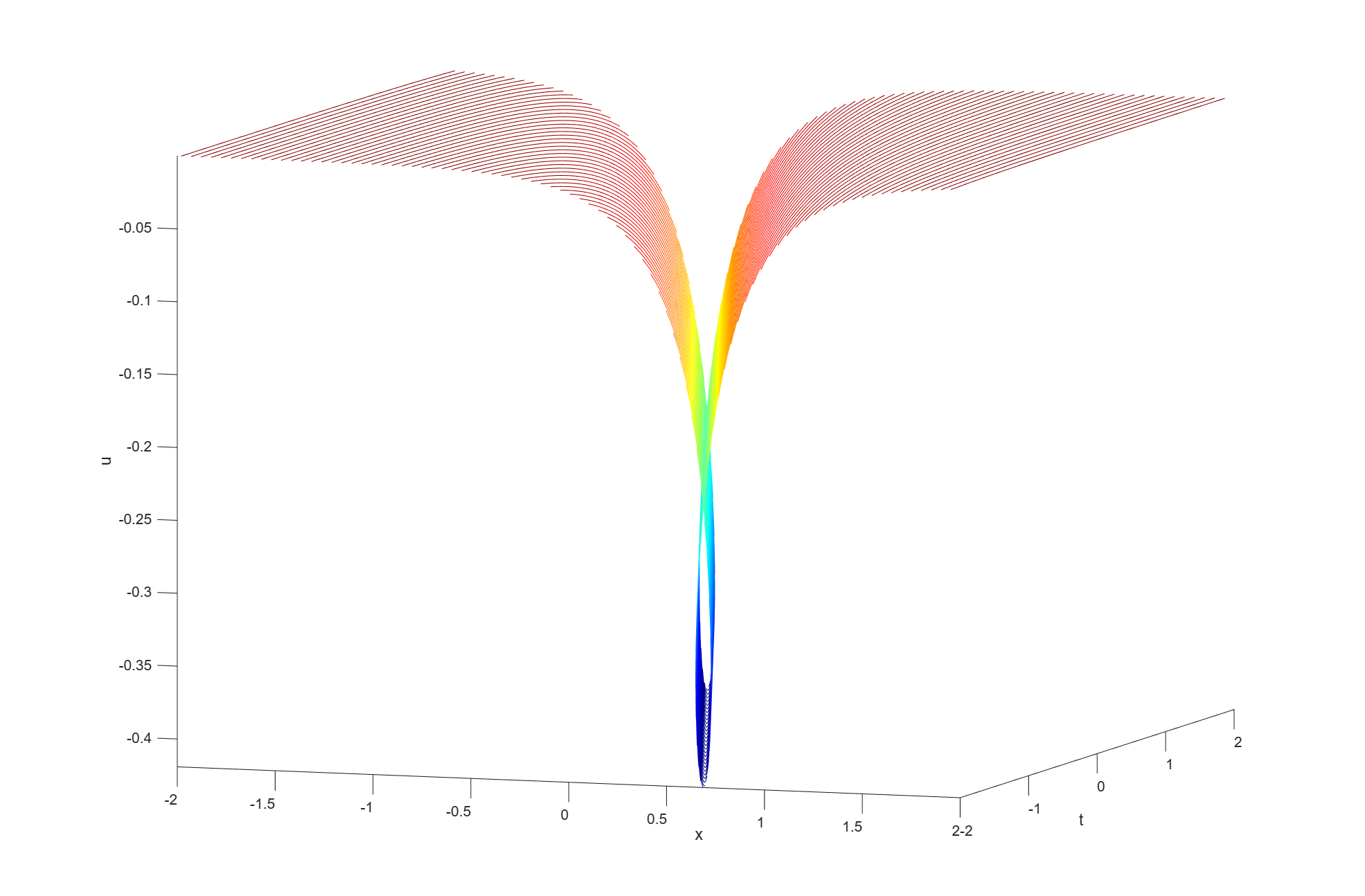}
    }
	\hspace*{3em}
    	\subfigure[Smooth soliton for the semi-discrete 2CH equation]
	{\label{1sm-2ch-sd-u}
		\includegraphics[width=1.5in]{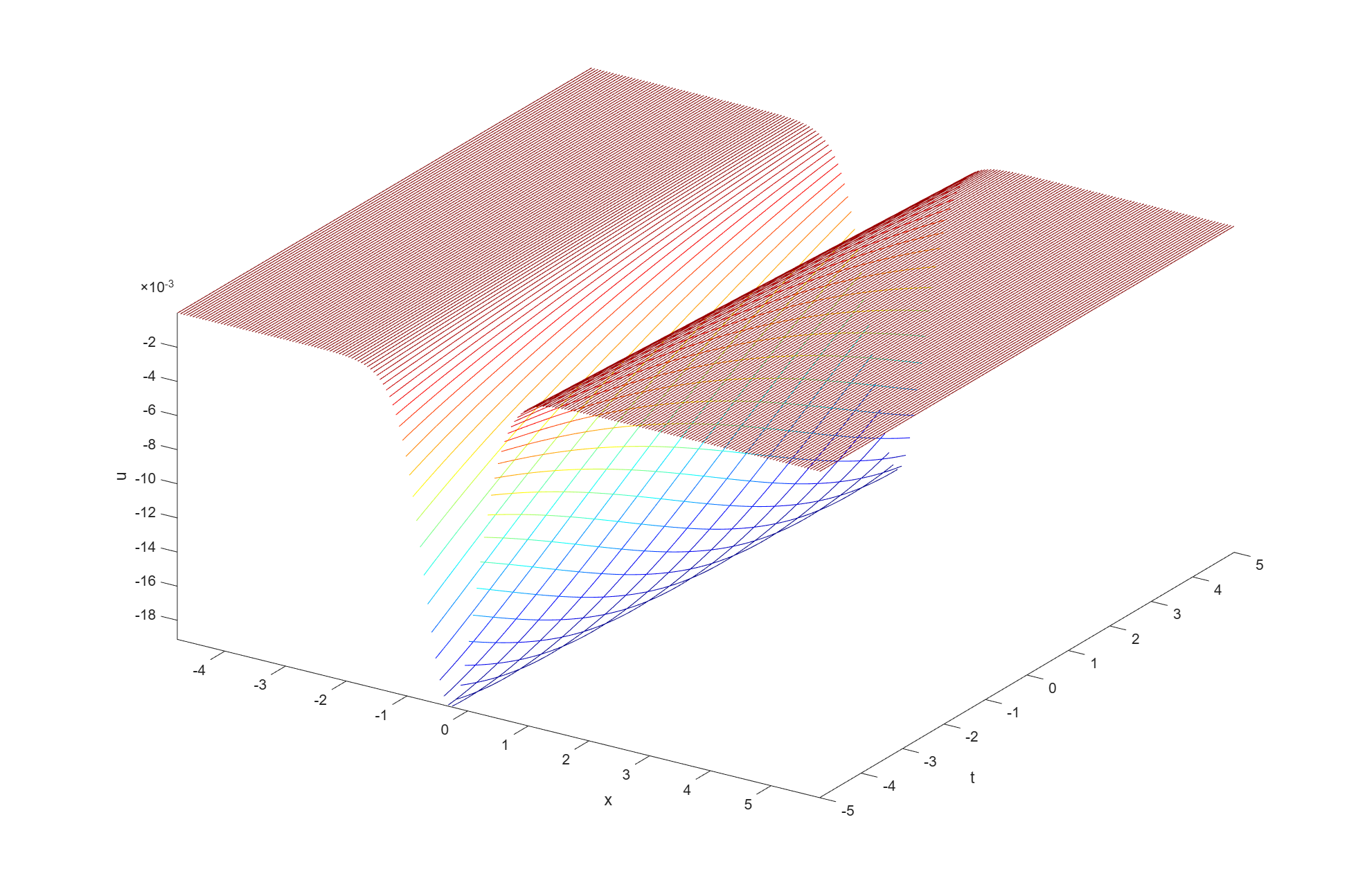}
	}
    \hspace*{3em}
    	\subfigure[Kink soliton for the semi-discrete 2CH equation]
	{\label{1kink-2ch-sd-u}
		\includegraphics[width=1.5in]{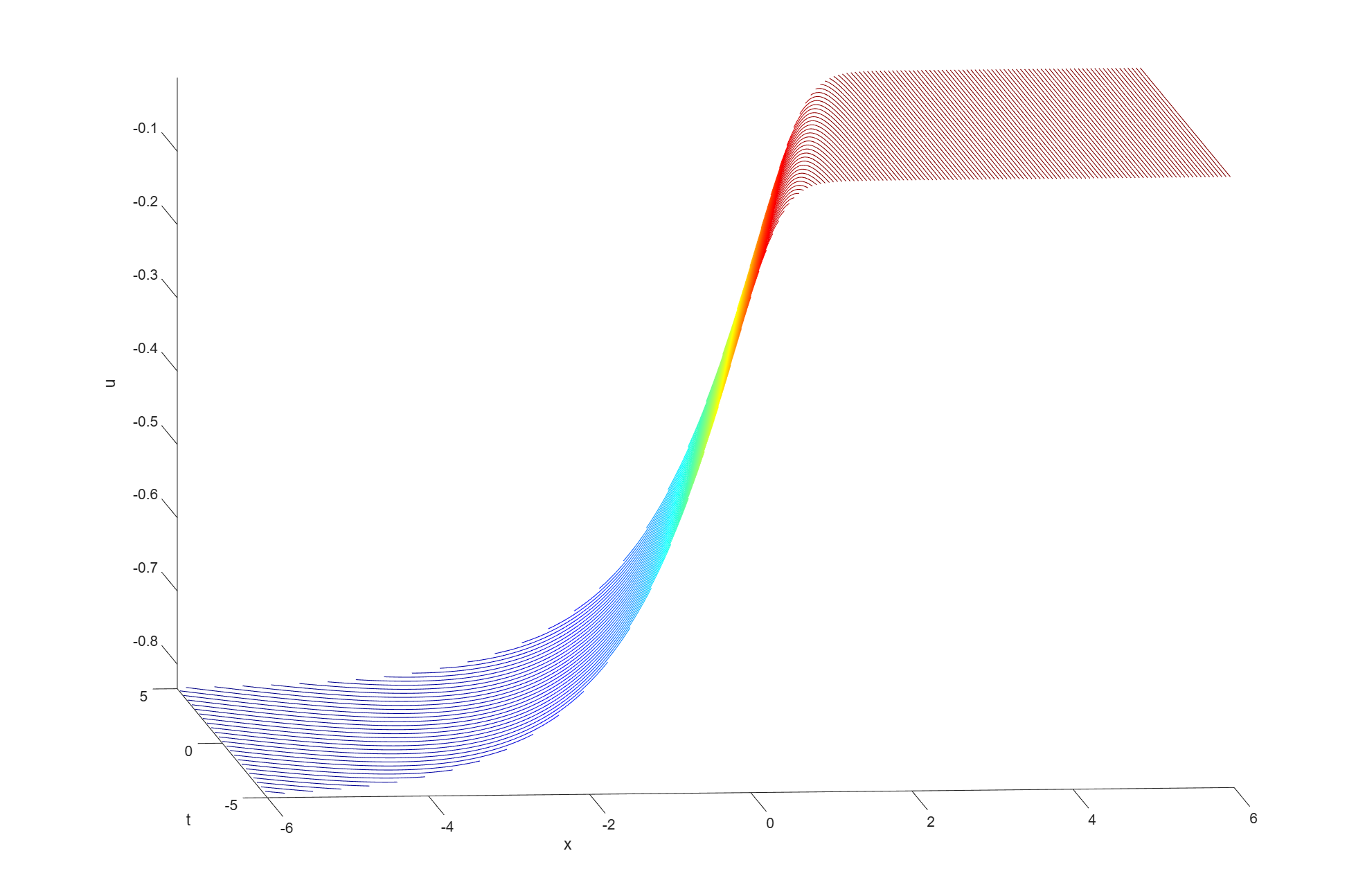}
	}
	\\
	\subfigure[Loop soliton for the fully discrete 2CH equation]
	{\label{1loop-2ch-fd}
		\includegraphics[width=1.5in]{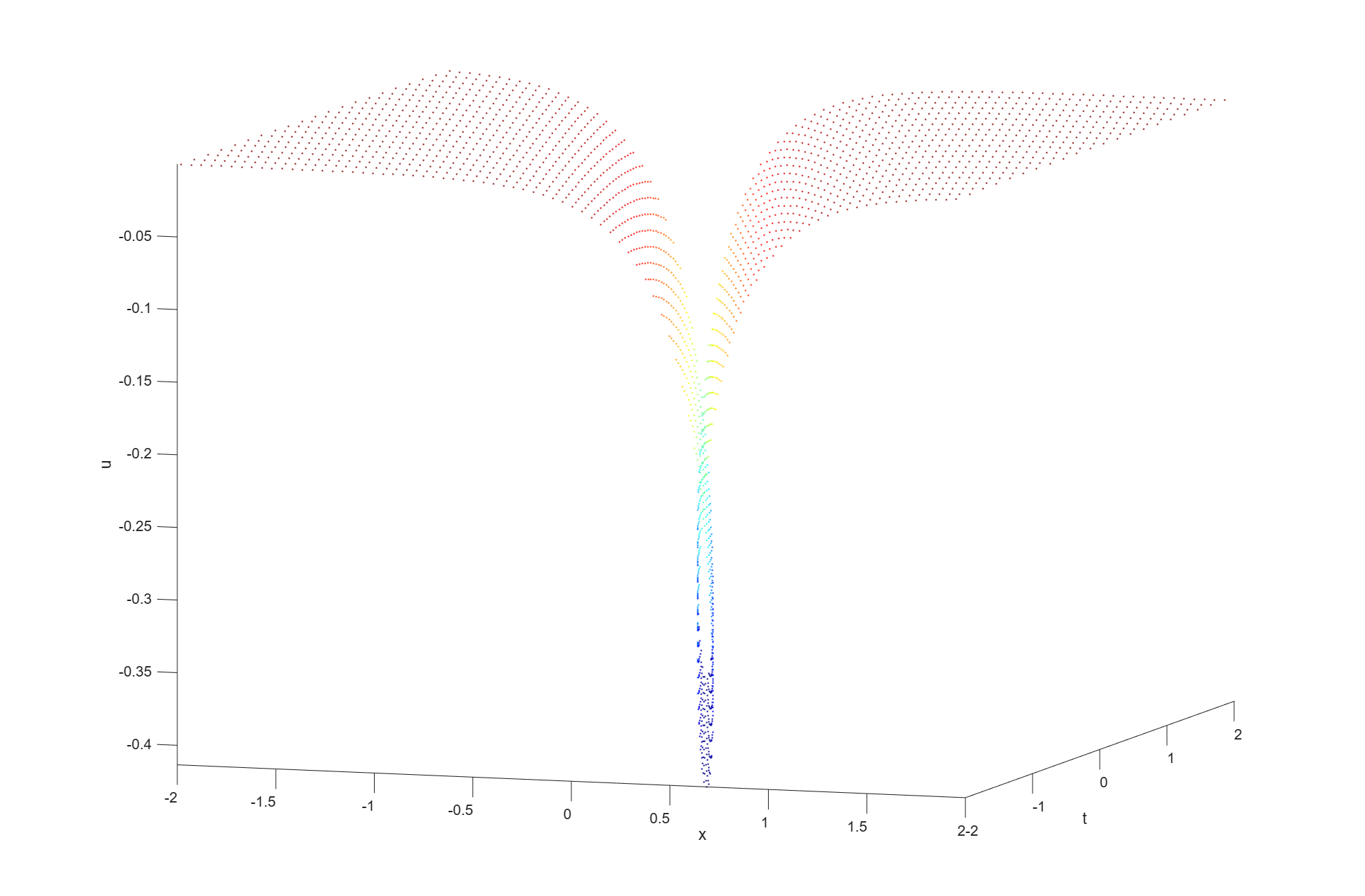}
	}
	\hspace*{3em}
    	\subfigure[Smooth soliton for the fully discrete 2CH equation]
	{\label{1sm-2ch-fd-u}
		\includegraphics[width=1.5in]{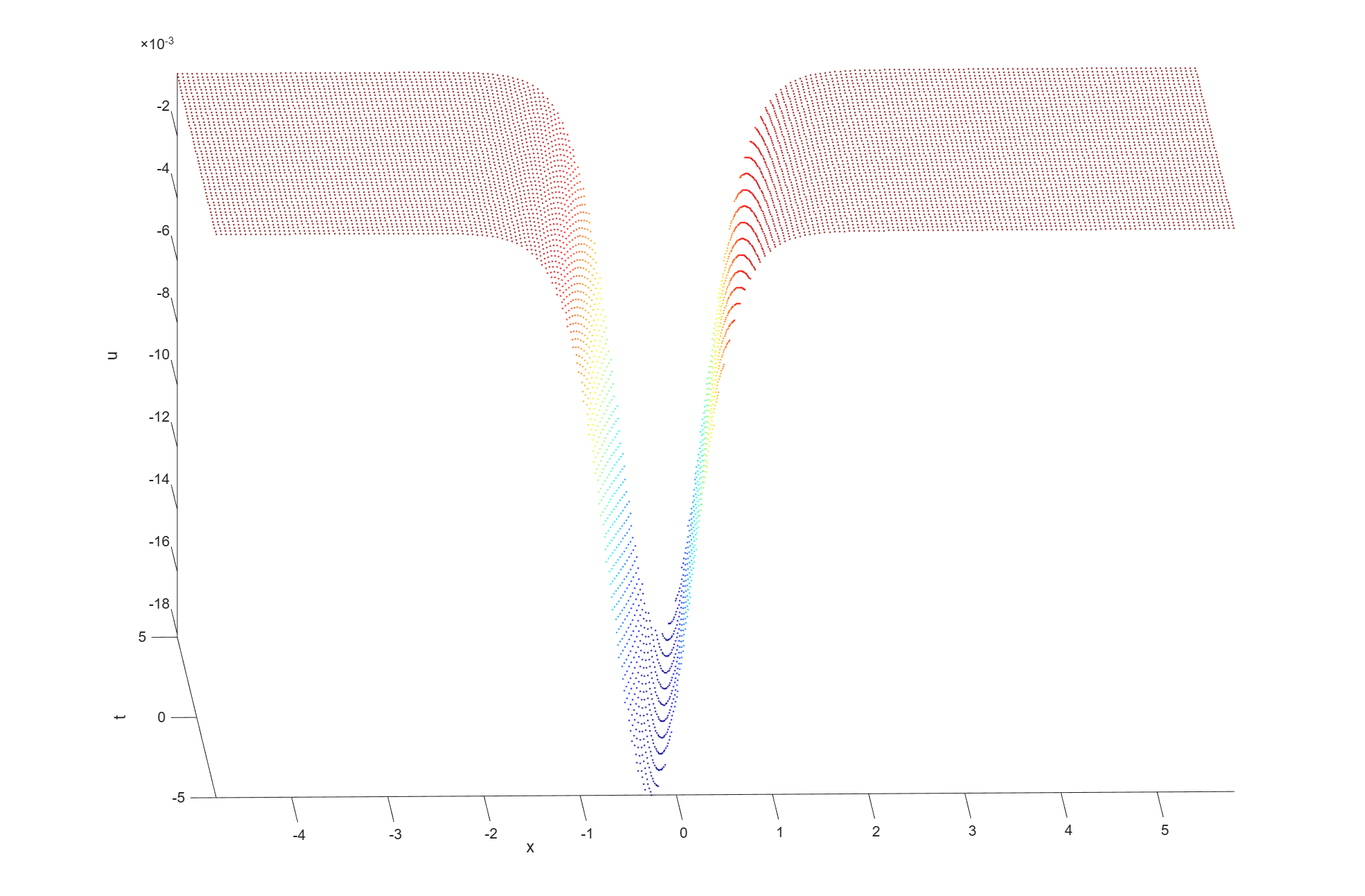}
	}
    \hspace*{3em}
    	\subfigure[Kink soliton for the fully discrete 2CH equation]
	{\label{1kink-2ch-fd-u}
		\includegraphics[width=1.5in]{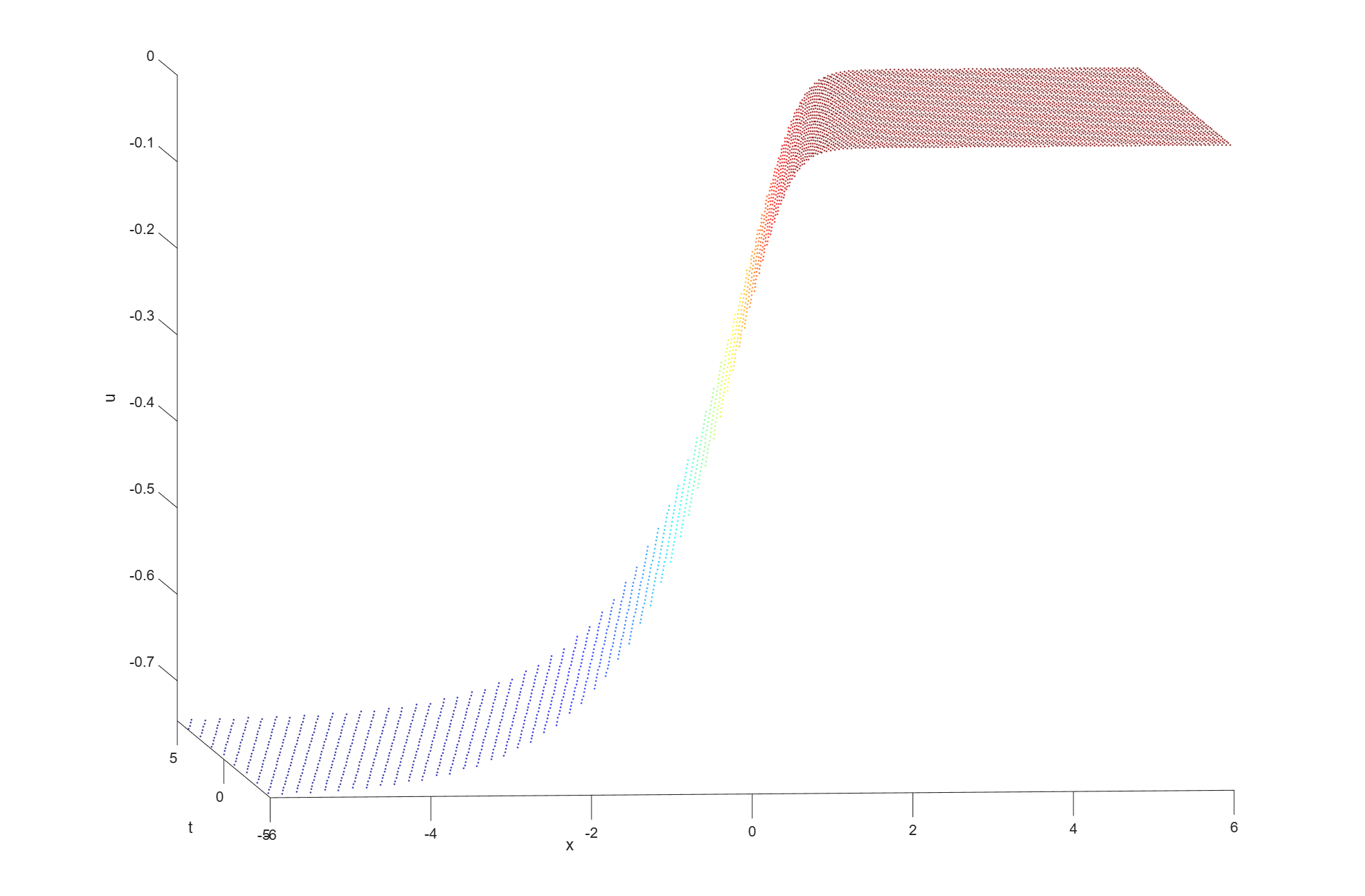}
	}
	\caption{One-soliton solutions of the semi-discrete and fully discrete 2CH equations with $\lambda=0.05$, $\sigma=0.2$, and different parameter values. Top: semi-discrete $u_d$; bottom: fully discrete $u_d^r$. (a), (d): $\mu=1,\nu=2,p=-2$; (b), (e):  $\mu=1,\nu=2,p=6$; (c), (f):  $\mu=1,\nu=1,p=6$. $\vartheta_0$ and $x_0$ are chosen so that the wave is centered at $0$.}\label{1sol-2ch-dis}
    \end{figure}

For the semi-discrete 2CH equation, the same $\tau$-functions
\eqref{eq:one-soliton-tau} hold with the phase
\begin{equation}
 \vartheta^{\text{sd}}=d
 \log\frac{1+\lambda q}{1-\lambda p}
 -\left(\frac1{p}+\frac1{q}\right)T+\vartheta_0.
 \label{eq:soliton-phase-semi}
\end{equation}
The expressions for $u_d$ and $\rho_d$ have the same form as those in \eqref{eq:one-u-continuous}--\eqref{eq:one-rho-continuous}, with $\vartheta^{sd}$ defined by \eqref{eq:soliton-phase-semi}. Furthermore,
\begin{align}
    x_d
&=x_0+\sum_{i=0}^{d-1}\delta_{i+1}=x_0+2\sum_{i=0}^{d-1}
\frac{(1-\mu\lambda)g_{i+1}h_i-g_i h_{i+1}}
     {(1-\mu\lambda)g_{i+1}h_i+g_i h_{i+1}}\notag\\
     &=x_0-\frac{2\mu\lambda}{2-\mu\lambda}d+\frac{4(1-\mu\lambda)}{2-\mu\lambda}
\sum_{i=0}^{d-1}
\frac{g_{i+1}h_i-g_i h_{i+1}}
     {(1-\mu\lambda)g_{i+1}h_i+g_i h_{i+1}}.
\end{align}
For the fully discrete 2CH equation, we use the $\tau$-functions \eqref{eq:one-soliton-tau} with
the fully discrete phase
\begin{equation}
 \vartheta^{\text{fd}}=d
 \log\frac{1+\lambda q}{1-\lambda p}
 +r\log\frac{1-\sigma/q}{1+\sigma/p}+\vartheta_0.
 \label{eq:soliton-phase-full}
\end{equation}
The expressions for $\rho_d^r$ and $x_d^r$ retain the same form as in the semi-discrete case, while $u$ is defined by
\begin{align}
    u_d^r=\frac2\sigma
 \frac{g_d^{r+1}h_d^r-g_d^rh_d^{r+1}}
 {g_d^{r+1}h_d^r+g_d^rh_d^{r+1}}.
\end{align}
Fig. \ref{1sol-2ch-dis} shows the one-soliton solutions of the semi-discrete and fully discrete 2CH equations. For the potential $u$, smooth solitons, loop solitons, and kinks also exist.
\subsection{Two-soliton solutions}

\begin{figure}[H]
	\centering
	\subfigure[Two-soliton solution for the 2CH equation]
    {\label{2loop-2ch-c-u}
	    \includegraphics[width=1.5in]{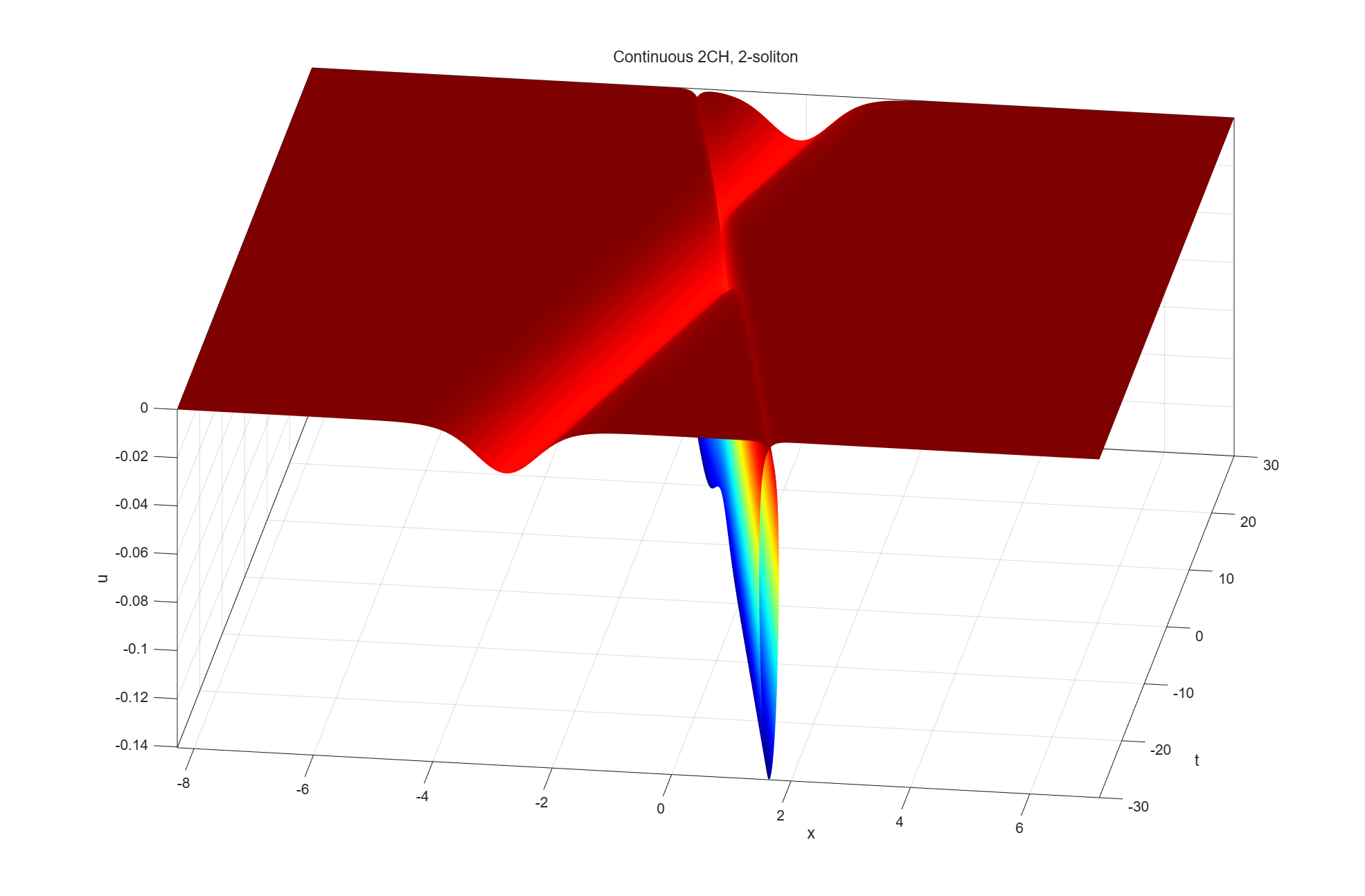}
    }
	\hspace*{3em}
    	\subfigure[Two-soliton solution for the semi-discrete 2CH equation]
	{\label{2loop-2ch-sd-u}
		\includegraphics[width=1.5in]{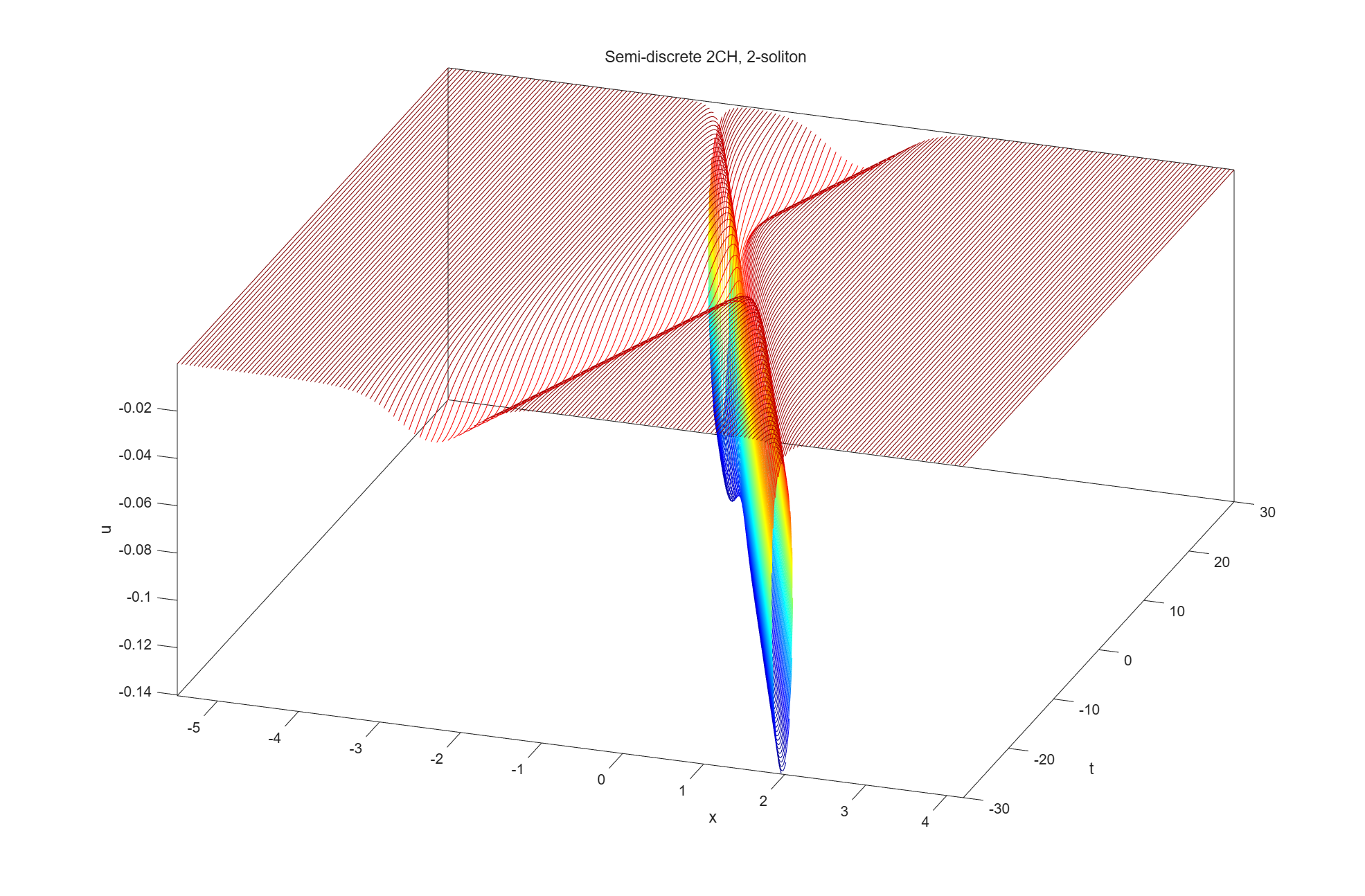}
	}
    \hspace*{3em}
    	\subfigure[Two-soliton solution for the fully discrete 2CH equation]
	{\label{2loop-2ch-fd-u}
		\includegraphics[width=1.5in]{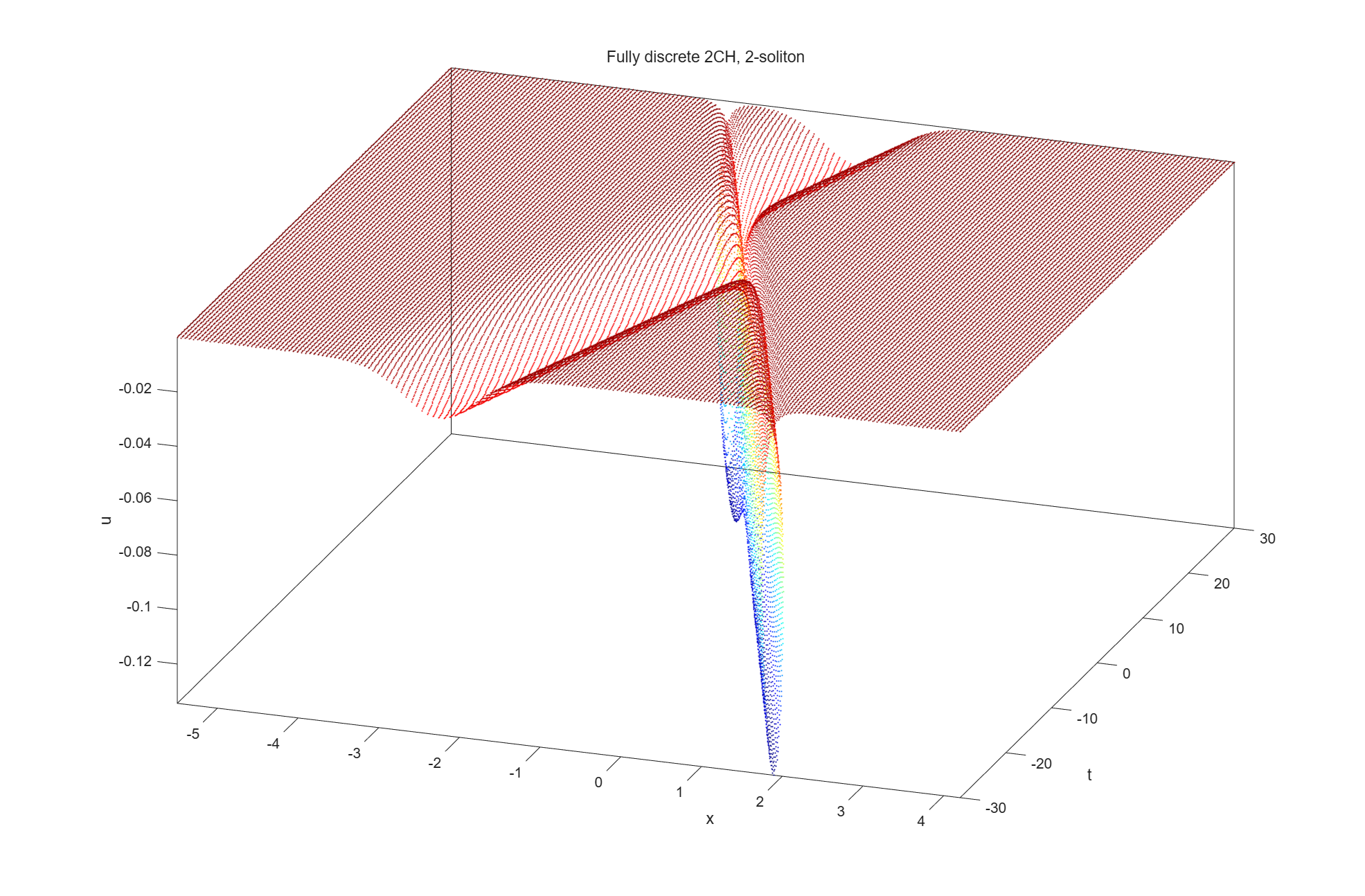}
	}
	\\
	\subfigure[Two-soliton solution for the 2CH equation]
	{\label{2sm-2ch-c-u}
		\includegraphics[width=1.5in]{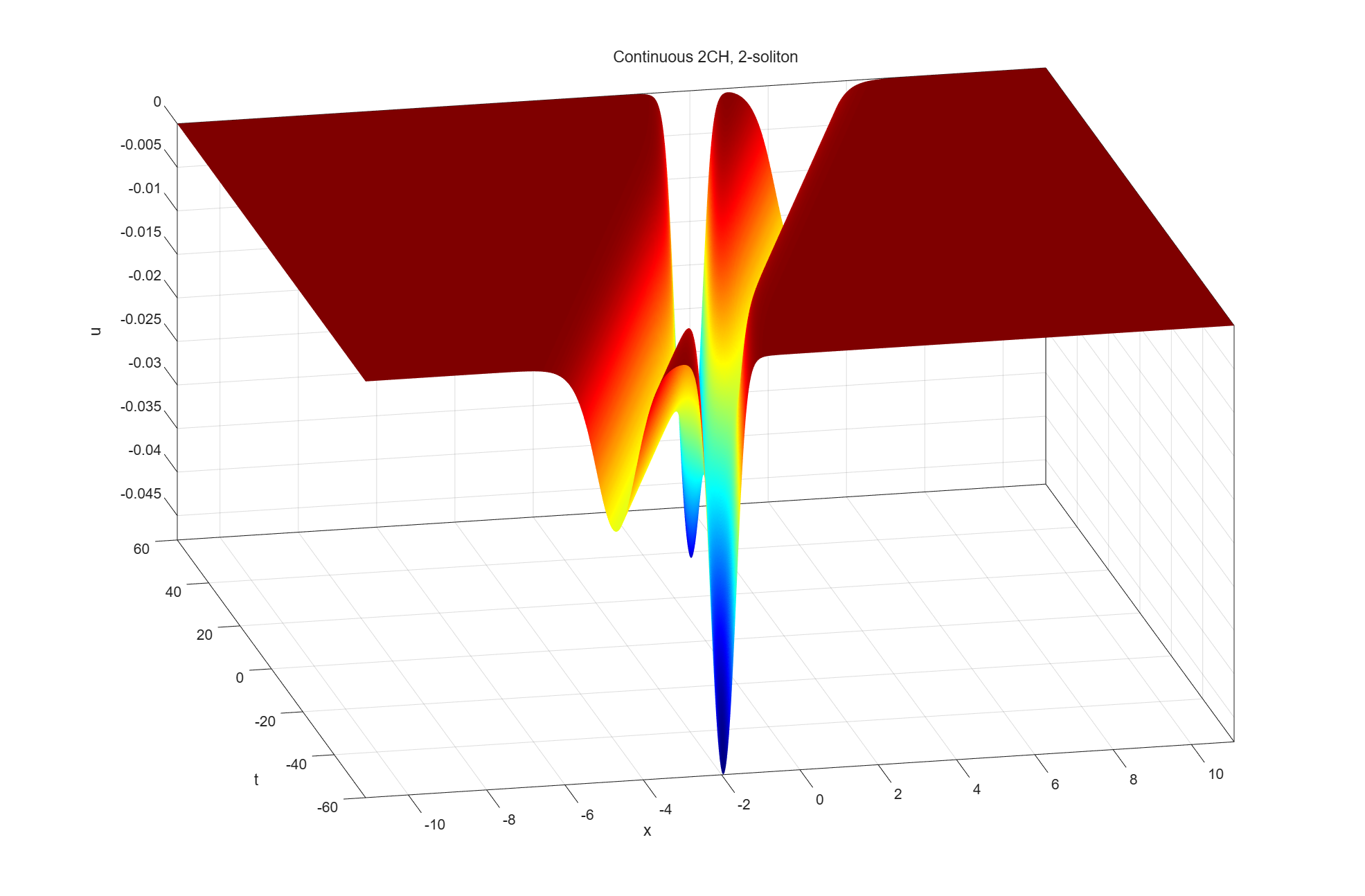}
	}
	\hspace*{3em}
    	\subfigure[Two-soliton solution for the semi-discrete 2CH equation]
	{\label{2sm-2ch-sd-u}
		\includegraphics[width=1.5in]{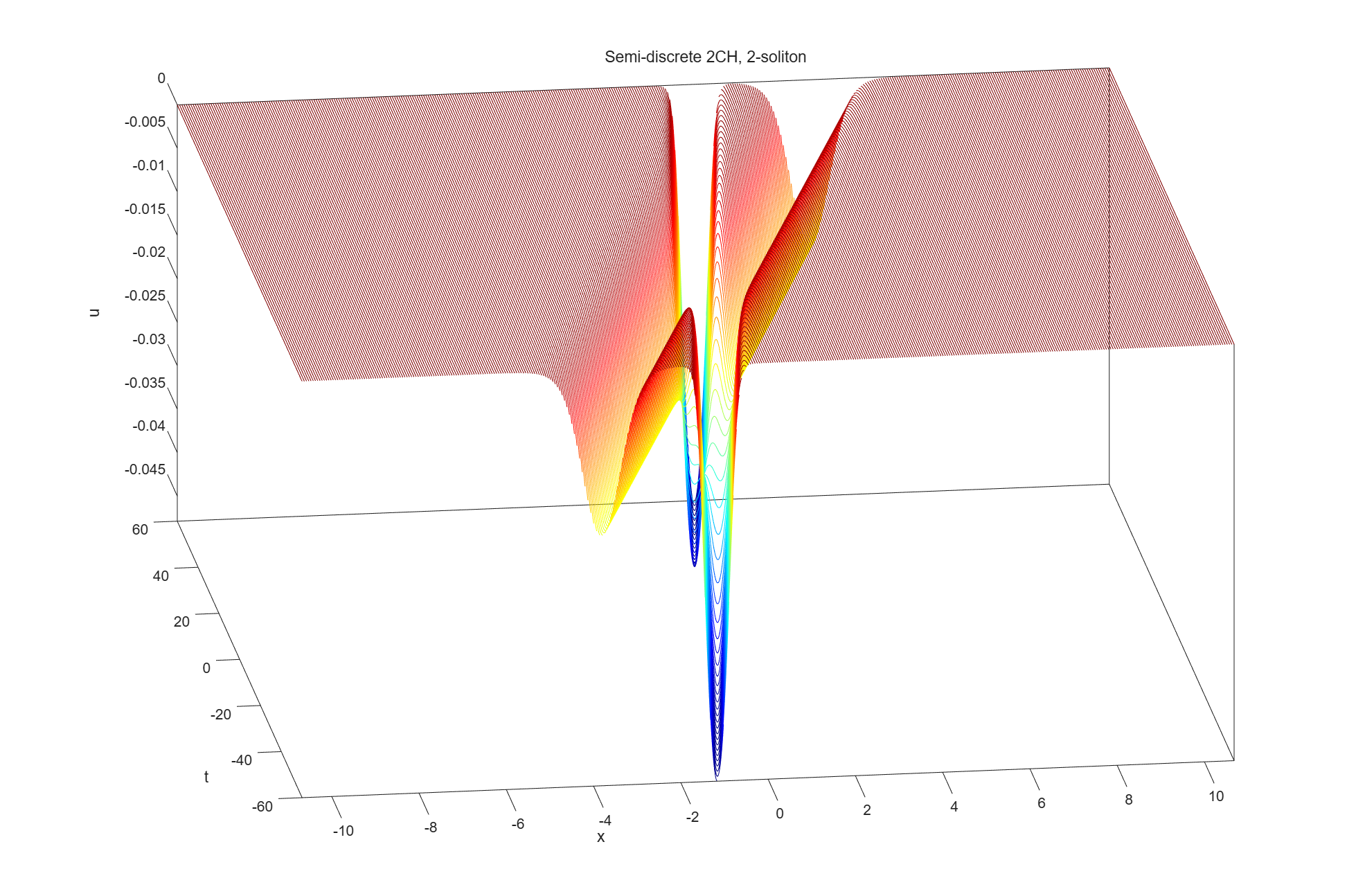}
	}
    \hspace*{3em}
    	\subfigure[Two-soliton solution for the fully discrete 2CH equation]
	{\label{2sm-2ch-fd-u}
		\includegraphics[width=1.5in]{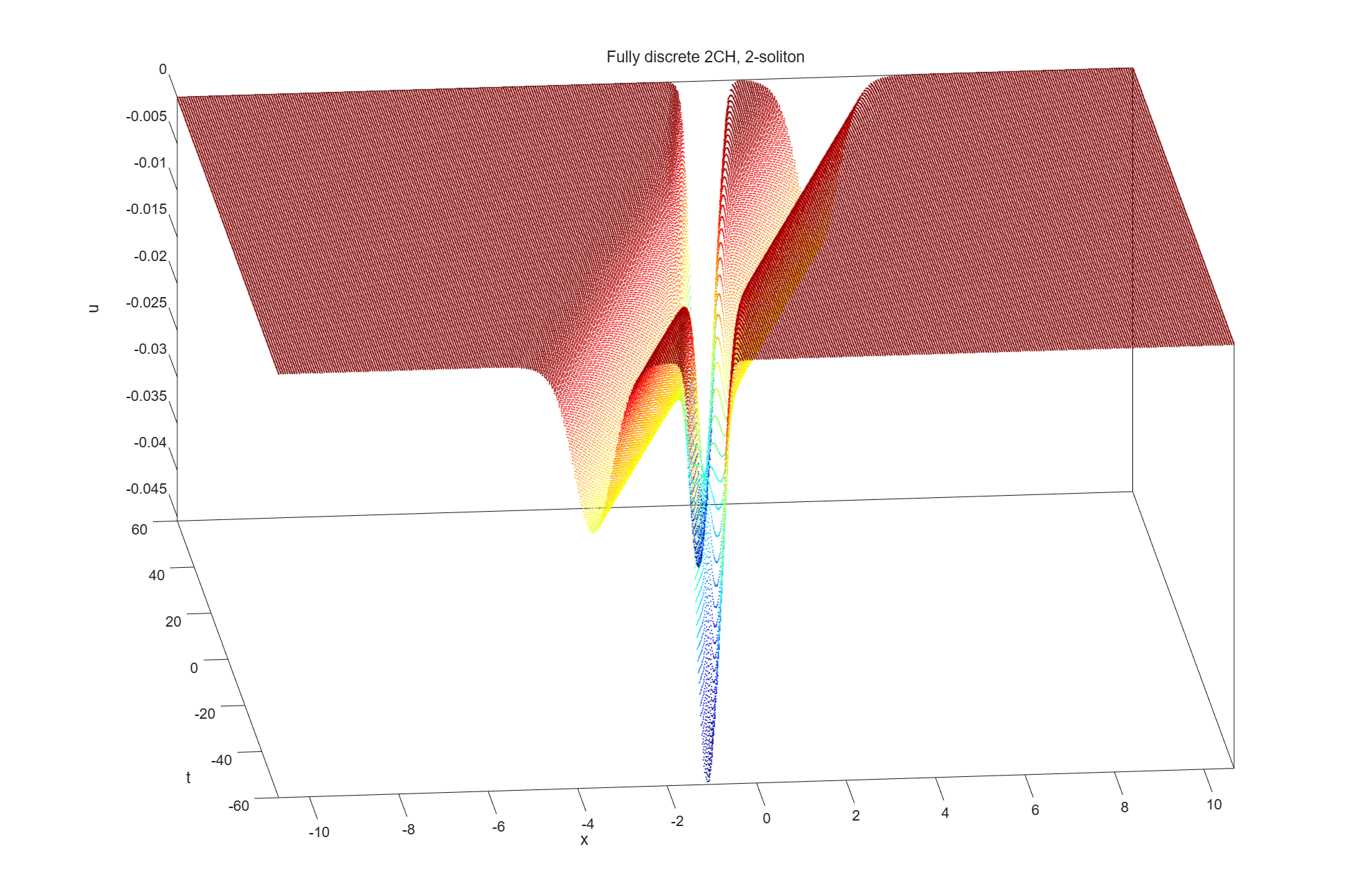}
	}
	\caption{Two-soliton solutions of the continuous, semi-discrete, and fully discrete 2CH equations with $\lambda=0.05$, $\sigma=0.2$, $\mu=1,\nu=2$, and different values of $p_i$. Top: loop-smooth soliton interaction; bottom: smooth-smooth soliton interaction. (a)--(c): $p_1=6,p_2=-10$; (d)--(f): $p_1=6,p_2=12$. $\vartheta_0$ and $x_0$ are chosen so that the wave is centered at $0$.} \label{2sol-2ch}
    \end{figure}

For $N=2$, we define the interaction coefficient
\begin{equation}
 A_{12}=\frac{(p_1-p_2)(q_1-q_2)}
 {(p_1+q_2)(p_2+q_1)}
 =\frac{\nu(\nu-\mu)(p_1-p_2)^2}
 {[p_1p_2-\nu(p_1+p_2)+\mu\nu]^2}.
 \label{eq:two-interaction-coefficient}
\end{equation}
The four $\tau$-functions have the explicit form
\begin{align}
 f&=1+e^{\vartheta_1}+e^{\vartheta_2}
      +A_{12}e^{\vartheta_1+\vartheta_2},\\
 g&=1+\alpha_1e^{\vartheta_1}+\alpha_2e^{\vartheta_2}
      +A_{12}\alpha_1\alpha_2e^{\vartheta_1+\vartheta_2},\\
 h&=1+\beta_1e^{\vartheta_1}+\beta_2e^{\vartheta_2}
      +A_{12}\beta_1\beta_2e^{\vartheta_1+\vartheta_2},\\
 s&=1+\gamma_1e^{\vartheta_1}+\gamma_2e^{\vartheta_2}
      +A_{12}\gamma_1\gamma_2e^{\vartheta_1+\vartheta_2},
 \label{eq:two-soliton-tau}
\end{align}
where the phases $\vartheta_i$ are defined by \eqref{eq:soliton-phase-continuous}, \eqref{eq:soliton-phase-semi}, and \eqref{eq:soliton-phase-full} for the continuous, semi-discrete, and fully discrete 2CH equations, respectively. We take $u$ as an example in Fig. \ref{2sol-2ch}. Figs. \ref{2loop-2ch-c-u}--\ref{2loop-2ch-fd-u} show the interaction between a loop soliton and a smooth soliton in the continuous, semi-discrete, and fully discrete 2CH equations, respectively, while Figs. \ref{2sm-2ch-c-u}--\ref{2sm-2ch-fd-u} display the collision between two smooth solitons.

    \section{Reduction from the KP hierarchy to the 2CH equation}\label{c-2ch}
	In this section, we consider the general determinant solution to the 2CH equation \eqref{2ch-1}-\eqref{2ch-3} using Hirota's bilinear method and the KP-Toda hierarchy reduction technique, thereby proving the result of Theorem \ref{2ch-soliton}. Firstly, we introduce the bilinear form of the 2CH equation in the following proposition.

\begin{proposition}
	    By means of the dependent variable transformation \eqref{dep-tran} and the reciprocal transformation \eqref{hodo},
        the 2CH equation \eqref{2ch-1}-\eqref{2ch-3} can be decoupled into
        \begin{align}
            &(D_XD_T+2\nu D_T+\frac{1}{\nu}D_X)s\cdot f=0,\label{bl1}\\
            &(\nu D_T+1)s\cdot f=gh,\label{bl2}\\
            &(D_XD_T+\frac{2\nu-\mu}{\mu\nu}D_X+\frac{2\mu\nu}{2\nu-\mu}D_T)g\cdot h=0,\label{bl3}\\
            &(\frac{2\nu-\mu}{2\mu\nu}D_X+1)g\cdot h=sf.\label{bl4}
        \end{align}
Here Hirota's bilinear operators are defined by
\begin{equation}\label{eq:hirota-def}
 D_x^mD_t^nf\cdot g=
 (\partial_x-\partial_{x'})^m(\partial_t-\partial_{t'})^n
 f(x,t)g(x',t')\big|_{x'=x,\,t'=t}.
\end{equation}
	\end{proposition}
    \begin{proof}
        We can rewrite \eqref{bl1}-\eqref{bl4} as
        \begin{align}
           & (\log sf)_{XT}+\left(\left(\log \frac{s}{f}\right)_T+\frac{1}{\nu}\right)\left(\left(\log \frac{s}{f}\right)_X+2\nu\right)-2=0,\label{deform-bl1}\\
          &\nu\left(\log \frac{s}{f}\right)_T+1=\frac{gh}{sf},\label{deform-bl2}\\
          &(\log gh)_{XT}+\left(\left(\log \frac{g}{h}\right)_X+\frac{2\mu\nu}{2\nu-\mu}\right)\left(\left(\log \frac{g}{h}\right)_T+\frac{2\nu-\mu}{\mu\nu}\right)-2=0,\label{deform-bl3}\\
          &\frac{2\nu-\mu}{2\mu\nu}\left(\log \frac{g}{h}\right)_X+1=\frac{sf}{gh}.\label{deform-bl4}
        \end{align}
        From the reciprocal transformation \eqref{hodo} and Eq. \eqref{deform-bl4}, we have
        \begin{align}
            &\partial_X=\frac{2\mu\nu}{2\nu-\mu}\partial_x+\left(\log \frac{g}{h}\right)_X\partial_x=\frac{2\mu\nu}{(2\nu-\mu)\rho}\partial_x\label{xX}\\
    &\partial_T=\partial_t+\left(\log \frac{g}{h}\right)_T\partial_x=\partial_t+u\partial_x.
        \end{align}
        Differentiating Eq. \eqref{deform-bl4} with respect to $T$ yields
        \begin{align}
            \left(\frac{1}{\rho}\right)_T=\frac{2\nu-\mu}{2\mu\nu}\left(\log \frac{g}{h}\right)_{XT}=\frac{2\nu-\mu}{2\mu\nu}u_X,
        \end{align}
        which is equivalent to $(\log \rho)_T=-u_x$. Furthermore, we have 
        \begin{align}
            \rho_t+(\rho u)_x=0.
        \end{align}
        By subtracting Eq. \eqref{deform-bl1} from Eq. \eqref{deform-bl3}, we have
        \begin{align}
            \frac{2\nu-\mu}{2\mu\nu}\rho(\log \rho)_{XT}+u+\frac{2\nu-\mu}{\mu\nu}=\frac{2\nu-\mu}{2\mu\nu^2}\rho^2\left(\log\frac{s}{f}\right)_X+\frac{2\nu-\mu}{\mu\nu}\rho^2.
        \end{align}
        Here we  have used Eqs. \eqref{deform-bl2} and \eqref{bl4} to eliminate several terms. Define
        \begin{align}
            m=\frac{2\nu-\mu}{2\mu\nu}\rho(\log \rho)_{XT}+u+\frac{2\nu-\mu}{\mu\nu}=-u_{xx}+u+\frac{2\nu-\mu}{\mu\nu},
        \end{align}
        which yields
        \begin{align}
            m_T&=\partial_T\left(\frac{2\nu-\mu}{2\mu\nu^2}\rho^2\left(\log\frac{s}{f}\right)_X+\frac{2\nu-\mu}{\mu\nu}\rho^2\right)\notag\\
            &=2m(\log \rho)_T+\frac{2\nu-\mu}{2\mu\nu^3}\rho^2\rho_X\notag\\
            &=-2mu_x+\frac{1}{\nu^2}\rho\rho_x.
        \end{align}
        Thus we have 
        \begin{align}
            m_t+um_x+2mu_x-\frac{1}{\nu^2}\rho\rho_x=0.
        \end{align}
    \end{proof}
    
    We now consider solutions to the bilinear equations \eqref{bl1}-\eqref{bl4}. To proceed, we begin with the following bilinear system
    \begin{align}
        &\left(D_{x_{1}}-\mu\right) \tau_{n, k+1, l} \cdot \tau_{n+1, k, l} = -\mu \tau_{n+1, k+1, l} \tau_{n, k, l},\label{kp1}\\
        &\left(D_{t_{\mu}}\left(D_{x_{1}}-\mu\right)-2\right) \tau_{n, k+1, l} \cdot \tau_{n+1, k, l} = -\left(\mu D_{t_{\mu}}+2\right) \tau_{n+1, k+1, l} \cdot \tau_{n, k, l},\label{kp2}\\
        &\left(\nu D_{x_{-1}}-1\right) \tau_{n, k, l+1} \cdot \tau_{n, k, l} = -\tau_{n-1, k, l+1} \tau_{n+1, k, l},\label{kp3}\\
        &\left(D_{t_{\nu}}\left(\nu D_{x_{-1}}-1\right)-2 \nu\right) \tau_{n, k, l+1} \cdot \tau_{n, k, l} = -\left(D_{t_{\nu}}+2 \nu\right) \tau_{n-1, k, l+1} \cdot \tau_{n+1, k, l}\label{kp4}.
    \end{align}
    \begin{lemma}\label{kp}
        The bilinear equations \eqref{kp1}--\eqref{kp4} can be derived from the discrete KP equation and admit a Gram-type determinant solution of the form
\begin{align}
\tau_{n,k, l} &= |m_{ij}|_{1\leqslant i,j\leqslant N}, \quad m_{ij} = c_{ij} + \frac{1}{p_{i}+q_{j}} \left(-\frac{p_{i}}{q_{j}}\right)^{-n} \left(-\frac{p_{i}-\mu}{q_{j}+\mu}\right)^{-k} \left(-\frac{p_{i}-\nu}{q_{j}+\nu}\right)^{-l} e^{\xi_{i}+\eta_{j}}, \label{tau}
\end{align}
\begin{align}
\xi_{i} &= p_{i} x_{1} + p_{i}^{-1} x_{-1} + \frac{1}{p_{i}-\mu} t_{\mu} + \frac{1}{p_{i}^{-1}-\nu^{-1}} t_{\nu} +\xi_{i0},\\
\eta_{j} &= q_{j} x_{1} + q_{j}^{-1} x_{-1} + \frac{1}{q_{j}+\mu} t_{\mu} + \frac{1}{q_{j}^{-1}+\nu^{-1}} t_{\nu} +\eta_{j0}.\label{tau2}
\end{align}
    \end{lemma}
\begin{remark}
    Eqs. \eqref{kp1}-\eqref{kp2} coincide with Eqs. (24) and (25) of Lemma 1 in \cite{SYF2022} upon setting  $\mu=-a$ and $t_\mu=x_{-1}$. 
\end{remark}

Eqs. \eqref{kp1}-\eqref{kp4} can be derived from the discrete KP equation through a Miwa transformation. The detailed proof is given in Sec. \ref{lemma-proof}. Now we proceed to the reduction from Eqs. \eqref{kp1}-\eqref{kp4}  to Eqs. \eqref{bl1}-\eqref{bl4}.
This procedure consists of several steps.
\begin{itemize}
    \item Dimension reduction 1:
    \begin{align}
        \left(\partial_{t_{\mu}} - \frac{\nu}{\nu-\mu} \partial_{x_{-1}}\right) \tau_{n, k, l} = 0.\label{red1}
    \end{align}
\item Dimension reduction 2:
\begin{align}
    \left(\partial_{t_{\nu}} - \frac{\nu}{\nu-\mu} \partial_{x_{1}}\right) \tau_{n, k, l} =0.\label{red2}
\end{align}

\item Index reduction:
\begin{align}
\tau_{n+1,k+1,l}=\tau_{n,k,l+1}.\label{red3}
\end{align}
\end{itemize}
As in the construction of dark solitons for the massive
Thirring model \cite{ChenFeng2023MT}, all three reductions are realized under the following parameter constraints.
\begin{proposition}
    If we impose the following constraints on the parameters appearing in \eqref{tau}-\eqref{tau2},
    \begin{align}
        \left(p_{i}-\nu\right)\left(q_{i}+\nu\right)=\nu(\mu-\nu),\ c_{ij}=\delta_{ij},\label{reduce}
    \end{align}
    then the reduction conditions \eqref{red1}-\eqref{red3} are satisfied.
\end{proposition}

After the reduction, by taking \((n, k, l) = (0, 0, 0)\) in \eqref{kp1}-\eqref{kp4}, and setting
\begin{align}
    f =\tau_{0,0,0},\ s = \tau_{0,0,1}=\tau_{1,1,0},\ g=\tau_{0,1,0},\ h = \tau_{1,0,0},\label{tau-sfgh}
\end{align}
we have
\begin{align}
    &\left(D_{x_{1}}-\mu\right) g \cdot h = -\mu s f,\label{kp5}\\
    &\left[D_{x_{1}} D_{x_{-1}} - \mu D_{x_{-1}} - \frac{2(\nu-\mu)}{\nu}\right] g \cdot h =- \left(\mu D_{x_{-1}} + \frac{2(\nu-\mu)}{\nu}\right) s \cdot f,\label{kp6}\\
    &\left(\nu D_{x_{-1}}-1\right) s \cdot f =- gh,\label{kp7}\\
    &\left[D_{x_{1}} D_{x_{-1}} - \frac{1}{\nu} D_{x_{1}} - \frac{2(\nu -\mu)}{\nu }\right] s \cdot f = -\left(\frac{1}{\nu} D_{x_{1}} +\frac{2(\nu -\mu)}{\nu }\right) g \cdot h.\label{kp8}
\end{align}
Moreover, we can eliminate $s,f$ in Eq. \eqref{kp6} and $g,h$ in Eq. \eqref{kp8} using Eqs. \eqref{kp5} and \eqref{kp7}, which leads to
\begin{align}
    &\left( D_{x_1}D_{x_{-1}} - \mu D_{x_{-1}} -\frac{2\nu - \mu}{\mu\nu} D_{x_1} \right) g\cdot h = 0,\label{kp9}\\
    &\left(D_{x_1}D_{x_{-1}} - \frac{1}{\nu} D_{x_1} - (2\nu - \mu) D_{x_{-1}}\right) s\cdot f = 0.\label{kp10}
\end{align}
Finally, Eqs. \eqref{bl1}-\eqref{bl4} can be derived from Eqs. \eqref{kp5}, \eqref{kp7} and \eqref{kp9}-\eqref{kp10} by taking 
\begin{align}
    X = -\frac{2\nu-\mu}{2 \nu} x_{1}, \ T =-x_{-1}.
\end{align}
Thus we obtain the Gram-type determinant solutions to the 2CH equation presented in Theorem \ref{2ch-soliton}.

\section{Integrable semi-discrete 2CH equation}\label{sd-ch}
In this section, we prove Theorem \ref{thm:sd-2ch}, which amounts to deriving the integrable spatial discretization of the 2CH equation. 

\subsection{Semi-discrete analogues of the bilinear equations \eqref{bl1}-\eqref{bl4}}
First, the semi-discrete analogue of the bilinear equations \eqref{kp1}-\eqref{kp4} is given in the following lemma.

\begin{lemma}\label{sd-kp}
    The discrete KP equation generates the following bilinear equations
    \begin{align}
&\big[\tau_{n,k+1,l}(d_1)\tau_{n+1,k,l}(d_1 + 1) - \tau_{n,k+1,l}(d_1+ 1)\tau_{n+1,k,l}(d_1)\big] \notag\\
&-\lambda_1\mu\big[\tau_{n,k,l}(d_1 + 1)\tau_{n+1,k+1,l}(d_1) - \tau_{n+1,k,l}(d_1)\tau_{n,k+1,l}(d_1 + 1)\big] = 0,\label{d-kp1}\\
&D_{t_\mu}\big[\tau_{n,k+1,l}(d_1)\cdot \tau_{n+1,k,l}(d_1 + 1) - \tau_{n,k+1,l}(d_1 + 1)\cdot \tau_{n+1,k,l}(d_1)\big] \notag\\
&=\lambda_1\big(\mu D_{t_\mu} + 2\big)\big[\tau_{n+1,k+1,l}(d_1)\cdot \tau_{n,k,l}(d_1 + 1) - \tau_{n,k+1,l}(d_1 + 1)\cdot \tau_{n+1,k,l}(d_1)\big],\label{d-kp2}\\
& \left(\nu D_{x_{-1}}-1\right) \tau_{n, k, l+1}(d_2) \cdot \tau_{n, k, l}(d_2) = -\tau_{n-1, k, l+1}(d_2) \tau_{n+1, k, l}(d_2),\label{d-kp3}\\
&\left( D_{x_{-1}}-\lambda_2-\nu^{-1}\right) \tau_{n, k, l+1}(d_2+1) \cdot \tau_{n, k, l}(d_2) = -(\lambda_2+\nu^{-1})\tau_{n-1, k, l+1}(d_2+1) \tau_{n+1, k, l}(d_2),\label{d-kp4}
\end{align}
which admit a Gram-type determinant solution
\begin{align}
    \tau_{n, k, l}(d_1,d_2)=\left|m_{ij}^{nkl}(d_1,d_2)\right|_{N\times N},
\end{align}
\begin{align}
    m_{ij}=c_{ij}+\frac{1}{p_i+q_j}\left(-\frac{p_{i}}{q_{j}}\right)^{-n} \left(-\frac{p_{i}-\mu}{q_{j}+\mu}\right)^{-k} \left(-\frac{p_{i}-\nu}{q_{j}+\nu}\right)^{-l} \left(\frac{1-\lambda_1 p_i}{1+\lambda_1q_j}\right)^{-d_1}\left(\frac{1-\lambda_2 \bar{p}_i^{-1}}{1+\lambda_2\bar{q}_j^{-1}}\right)^{-d_2}e^{\xi_{i}+\eta_{j}}
\end{align}
where 
\begin{align}
    &\bar{p}_i=p_i^{-1}-\nu^{-1},\ \bar{q}_j=q_j^{-1}+\nu^{-1},\\
    &\xi_{i}=p_i^{-1}x_{-1}+\frac{1}{p_i-\mu}t_\mu+\xi_{i0},\\
    &\eta_j=q_j^{-1}x_{-1}+\frac{1}{q_j+\mu}t_\mu+\eta_{j0}.
\end{align}
Here $d_2$ remains the same in Eqs. \eqref{d-kp1}-\eqref{d-kp2}, while $d_1$ is invariant in Eqs. \eqref{d-kp3}-\eqref{d-kp4}.
\end{lemma}

The detailed proof is given in Sec. \ref{lemma-proof}. If we impose the constraints in \eqref{reduce} and
\begin{align}
    \lambda_2=\frac{(\mu-\nu)\lambda_1}{\nu(1-\mu\lambda_1)},\label{sd-red}
\end{align}
then we have
\begin{align}
&\left(\partial_{t_{\mu}} - \frac{\nu}{\nu-\mu} \partial_{x_{-1}}\right) \tau_{n, k, l}(d_1,d_2) = 0\\
    &\tau_{n+1,k+1,l}(d_1,d_2)=\tau_{n,k,l+1}(d_1,d_2),\\
    &\tau_{n,k,l}(d_1+1,d_2+1)=\tau_{n,k,l}(d_1,d_2).
\end{align}
In this case, after we eliminate $d_2$ and set $\lambda_1=\lambda,\ d_1=d,\ x_{-1}=-T$, and
\begin{align}
       f_d =\tau_{0,0,0}(d),\ s_d = \tau_{0,0,1}(d),\ g_d=\tau_{0,1,0}(d),\ h_d = \tau_{1,0,0}(d),\label{sd-tau}
\end{align}
Eqs. \eqref{d-kp1}-\eqref{d-kp4} can be rewritten as
\begin{align}
    &g_dh_{d+1}-g_{d+1}h_d-\lambda\mu\big[f_{d+1}s_d-g_{d+1}h_d\big] = 0,\label{dd-kp1}\\
&D_{T}\big[g_d\cdot h_{d+1}-g_{d+1}\cdot h_d\big]=\lambda\big(\mu D_{T} - \frac{2(\nu-\mu)}{\nu}\big)\big[s_d\cdot f_{d+1}-g_{d+1}\cdot h_d\big],\label{dd-kp2}\\
& \left(\nu D_{T}+1\right) s_d \cdot f_d = g_dh_d,\label{dd-kp3}\\
&\left( \nu(1-\mu\lambda)D_{T}+(1-\nu\lambda)\right) s_d \cdot f_{d+1} = (1-\nu\lambda)g_d h_{d+1}.\label{dd-kp4}
\end{align}

Next, we derive the semi-discrete 2CH equation from Eqs. \eqref{dd-kp1}-\eqref{dd-kp4}, thereby proving Theorem \ref{thm:sd-2ch}.

\subsection{Proof of Theorem \ref{thm:sd-2ch}}
\begin{proof}
From the definition of $\delta_d$ in Eq. \eqref{dis-dependent}, we have
\begin{align}
    \frac{2+\delta_{d+1}}{2-\delta_{d+1}}=(1-\mu\lambda)\frac{g_{d+1}h_d}{g_dh_{d+1}}.\label{sd-delta-gh}
\end{align}
Its logarithmic time derivative is
\begin{align}
    \left(\log\frac{2+\delta_{d+1}}{2-\delta_{d+1}}\right)_T=\left(\log(1-\mu\lambda)+\log\frac{g_{d+1}h_d}{g_dh_{d+1}}\right)_T=u_{d+1}-u_d,
\end{align}
which gives Eq. \eqref{dis-delta}. Combining Eq. \eqref{dd-kp1} with $\delta_{d+1}$ gives
\begin{align*}
 g_{d}h_{d+1}-(1-\mu\lambda)g_{d+1}h_{d}
 &=\mu\lambda s_{d}f_{d+1},\\
 g_{d}h_{d+1}+(1-\mu\lambda)g_{d+1}h_{d}
 &=-\frac{2\mu\lambda}{\delta_{d+1}}s_{d}f_{d+1}.
\end{align*}
Adding and subtracting these identities yields
\begin{equation}
\begin{aligned}
 \frac{g_{d}h_{d+1}}{s_{d}f_{d+1}}
 &=\frac{\mu\lambda}{2}\left(1-\frac2{\delta_{d+1}}\right),\\
 \frac{g_{d+1}h_{d}}{s_{d}f_{d+1}}
 &=-\frac{\mu\lambda}{2(1-\mu\lambda)}\left(1+\frac2{\delta_{d+1}}\right).
\end{aligned}
\label{eq:edge-ratios}
\end{equation}
Using the difference of two squares, we obtain
\begin{align*}
 \frac4{\delta_{d+1}^2}-1
 &=\frac{
 [g_{d}h_{d+1}+(1-\mu\lambda)g_{d+1}h_{d}]^2
 -[g_{d}h_{d+1}-(1-\mu\lambda)g_{d+1}h_{d}]^2}
 {[g_{d}h_{d+1}-(1-\mu\lambda)g_{d+1}h_{d}]^2}\\
 &=\frac{4(1-\mu\lambda)g_{d}h_{d}g_{d+1}h_{d+1}}{\mu^2\lambda^2s_{d}^2f_{d+1}^2}.
\end{align*}
Therefore we have
\begin{equation}
 \frac{\rho_{d}\rho_{d+1}}{4/\delta_{d+1}^2-1}
 =\frac{\mu^2\lambda^2}{4(1-\mu\lambda)}
       \frac{s_{d}/f_{d}}{s_{d+1}/f_{d+1}}.
 \label{eq:product-identity}
\end{equation}
Dividing Eq. \eqref{dd-kp3} by $s_df_d$ gives
\begin{align}
 \left(\log\frac{s_d}{f_d}\right)_T&=\frac{\rho_d-1}{\nu},\label{log-ddkp3}
\end{align}
Taking a logarithmic derivative of Eq. \eqref{eq:product-identity} and using Eq. \eqref{log-ddkp3} gives
\begin{equation}
 \partial_T\log\left(\frac{\rho_{d}\rho_{d+1}}{4/\delta_{d+1}^2-1}\right)
 =-\frac{\rho_{d+1}-\rho_{d}}{\nu}.
 \label{eq:normalized-product}
\end{equation}
From Eq. \eqref{dis-delta}, we have
\begin{align}
\partial_T\log\left(\frac4{\delta_{d+1}^2}-1\right)
 =-\frac{8\delta_{{d+1},T}}{\delta_{d+1}(4-\delta_{d+1}^2)}
 =-\frac{2(u_{d+1}-u_{d})}{\delta_{d+1}}.\label{d-mesh}
\end{align}
Substitution into Eq. \eqref{eq:normalized-product} now yields Eq. \eqref{dis-rho-eqn}.

Dividing \eqref{dd-kp4} by $s_df_{d+1}$ gives
\begin{align}
 \left(\log\frac{s_d}{f_{d+1}}\right)_T&=\frac{1-\nu\lambda}{\nu(1-\mu\lambda)}\left(\frac{g_dh_{d+1}}{s_df_{d+1}}-1\right)\notag\\
 &=\frac{1-\nu\lambda}{2\nu(1-\mu\lambda)}\left[\mu\lambda\left(1-\frac2{\delta_{d+1}}\right)-2\right].\label{log-sf}
\end{align}
Therefore, employing Eq. \eqref{log-ddkp3}, we have
\begin{align}
    \left(\log\frac{s_{d+1}f_{d+1}}{s_df_{d}}\right)_T&=\left(\log\frac{s_{d+1}}{f_{d+1}}\right)_T+\left(\log\frac{s_d}{f_d}\right)_T-2\left(\log\frac{s_d}{f_{d+1}}\right)_T\notag\\
    &=\frac{1}{\nu}(\rho_d+\rho_{d+1}-2)-\frac{1-\nu\lambda}{\nu(1-\mu\lambda)}\left[\mu\lambda\left(1-\frac2{\delta_{d+1}}\right)-2\right]\notag\\
    &=\frac{\rho_d+\rho_{d+1}}{\nu}
   +\frac{2\mu\lambda(1-\nu\lambda)}
          {\nu(1-\mu\lambda)\delta_{d+1}}
 \quad+\frac{\mu\lambda}{1-\mu\lambda}
       \left(\lambda-\frac{2\nu-\mu}{\mu\nu}\right).\label{log-ddkp4}
\end{align}
To expand \eqref{dd-kp2}, we use
\begin{align*}
 \left(\log\frac{g_{d}}{h_{d+1}}\right)_T
 &=\frac12\left[u_{d+1}+u_{d}
 -\left(\log\frac{g_{d+1}h_{d+1}}{g_{d}h_{d}}\right)_T\right],\\
 \left(\log\frac{g_{d+1}}{h_{d}}\right)_T
 &=\frac12\left[u_{d+1}+u_{d}
 +\left(\log\frac{g_{d+1}h_{d+1}}{g_{d}h_{d}}\right)_T\right].
\end{align*}
After multiplying Eq. \eqref{dd-kp2} by $\lambda$ and combining its
derivative terms, we have
\begin{align*}
 &g_{d}h_{d+1}\left(\log\frac{g_{d}}{h_{d+1}}\right)_T
 -(1-\mu\lambda)g_{d+1}h_{d}
       \left(\log\frac{g_{d+1}}{h_{d}}\right)_T\\ &\qquad=\mu\lambda s_{d}f_{d+1}
       \left(\log\frac{s_{d}}{f_{d+1}}\right)_T
 -\frac{2\lambda(\nu-\mu)}{\nu}
       (s_{d}f_{d+1}-g_{d+1}h_{d}).
\end{align*}
Substituting the preceding logarithmic identities and dividing by
$\mu\lambda s_{d}f_{d+1}/2$ gives
\begin{align}
 u_{d+1}+u_{d}
 +\frac2{\delta_{d+1}}\left(\log\frac{g_{d+1}h_{d+1}}{g_{d}h_{d}}\right)_T=2\left(\log\frac{s_{d}}{f_{d+1}}\right)_T
 -\frac{4(\nu-\mu)}{\mu\nu}
       \left(1-\frac{g_{d+1}h_{d}}{s_{d}f_{d+1}}\right).\label{log-dkp2}
\end{align}
The last factor is, by Eq. \eqref{eq:edge-ratios},
\[
 1-\frac{g_{d+1}h_{d}}{s_{d}f_{d+1}}
 =\frac{2-\mu\lambda+2\mu\lambda/\delta_{d+1}}
        {2(1-\mu\lambda)}.
\]
Together with Eq. \eqref{log-sf}, this simplifies the right-hand side of Eq. \eqref{log-dkp2} to
\begin{align*}
 &-\frac{1-\nu\lambda}{\nu(1-\mu\lambda)}
       \left(2-\mu\lambda+\frac{2\mu\lambda}{\delta_{d+1}}\right)
 -\frac{2(\nu-\mu)}{\mu\nu(1-\mu\lambda)}
       \left(2-\mu\lambda+\frac{2\mu\lambda}{\delta_{d+1}}\right)\\
 &\qquad=\frac{\lambda-(2\nu-\mu)/(\mu\nu)}{1-\mu\lambda}
       \left(2-\mu\lambda+\frac{2\mu\lambda}{\delta_{d+1}}\right).
\end{align*}
Consequently,
\begin{align}
 \frac1{\delta_{d+1}}
       \left(\log\frac{g_{d+1}h_{d+1}}{g_{d}h_{d}}\right)_T
       +\frac{u_{d+1}+u_{d}}2
 &=\frac{2-\mu\lambda}{2(1-\mu\lambda)}
       \left(\lambda-\frac{2\nu-\mu}{\mu\nu}\right)\notag\\
 &\quad+\frac{\mu\lambda}{(1-\mu\lambda)\delta_{d+1}}
       \left(\lambda-\frac{2\nu-\mu}{\mu\nu}\right).
 \label{eq:gh-product}
\end{align}

Thus from Eq. \eqref{log-ddkp4} and Eq. \eqref{eq:gh-product}, we can obtain
\begin{align*}
    \frac {1}{\delta_{d+1}}\left(\log\frac{\rho_{d+1}}{\rho_d}\right)_T&=\frac {1}{\delta_{d+1}}\left(\log\frac{g_{d+1}h_{d+1}}{g_{d}h_{d}}\right)_T-\frac {1}{\delta_{d+1}}\left(\log\frac{s_{d+1}f_{d+1}}{s_df_{d}}\right)_T\\
    &=-\frac{u_{d+1}+u_{d}}2-\frac{\rho_{d+1}+\rho_{d}}{\nu\delta_{d+1}}+\frac{2-\mu\lambda}{2(1-\mu\lambda)}
       \left(\lambda-\frac{2\nu-\mu}{\mu\nu}\right)-\frac{2\mu\lambda(1-\nu\lambda)}
          {\nu(1-\mu\lambda)\delta_{d+1}^2}.
\end{align*}
The proof is complete.
\end{proof}

\section{Integrable fully discrete 2CH equation}\label{fd-2ch}
In this section, we present the derivation of the fully discrete 2CH equation \eqref{fd-delta-eqn}-\eqref{fd_constraint}. 

\subsection{Fully discrete analogues of the bilinear equations \eqref{dd-kp1}-\eqref{dd-kp4}}
Now we consider the following fully discrete bilinear equations.
\begin{lemma}\label{fd-kp}
    The discrete KP equation generates the following bilinear equations
\begin{align}
    &\big[\tau_{n,k+1}(d_1,r_1)\tau_{n+1,k}(d_1 + 1,r_1) - \tau_{n,k+1}(d_1+ 1,r_1)\tau_{n+1,k}(d_1,r_1)\big] \notag\\
&-\lambda_1\mu\big[\tau_{n,k}(d_1 + 1,r_1)\tau_{n+1,k+1}(d_1,r_1) - \tau_{n+1,k}(d_1,r_1)\tau_{n,k+1}(d_1 + 1,r_1)\big] = 0,\label{fd-kp1}\\
&\tau_{n+1,k}(d_1+1,r_1)\tau_{n,k+1}(d_1,r_1+1)-(1-\lambda_1(\mu+\sigma_1))\tau_{n,k+1}(d_1+1,r_1+1)\tau_{n+1,k}(d_1,r_1)\notag\\
&=\lambda_1(\mu+\sigma_1)\tau_{n+1,k+1}(d_1,r_1+1)\tau_{n,k}(d_1+1,r_1),\label{fd-kp2}\\
&\sigma_2\tau_{n-1,l+1}(d_2,r_2)\tau_{n+1,l}(d_2,r_2+1)-(\sigma_2-\nu)\tau_{n,l+1}(d_2,r_2+1)\tau_{n,l}(d_2,r_2)\notag\\
&=\nu\tau_{n,l}(d_2,r_2+1)\tau_{n,l+1}(d_2,r_2),\label{fd-kp3}\\
&\tau_{n,l+1}(d_2+1,r_2)\tau_{n,l}(d_2,r_2+1)-(1-\sigma_2(\nu^{-1}+\lambda_2))\tau_{n,l+1}(d_2+1,r_2+1)\tau_{n,l}(d_2,r_2)\notag\\
&=\sigma_2(\nu^{-1}+\lambda_2)\tau_{n-1,l+1}(d_2+1,r_2)\tau_{n+1,l}(d_2,r_2+1).\label{fd-kp4}
\end{align}
    These equations admit the Gram-type determinant solution
    \begin{align}
        \tau_{n,k,l}(d_1,d_2,r_1,r_2)=\left|m_{ij}\right|_{1\leqslant i,j\leqslant N},\quad m_{ij}=c_{ij}+\frac{1}{p_i+q_j}\varphi_i\psi_j,\label{fd-gram}
    \end{align}
    where
    \begin{align}
        &\varphi_i=p_i^{-n}(p_i-\mu)^{-k}(p_i-\nu)^{-l}(1-\lambda_1p_i)^{-d_1}(1-\lambda_2\bar{p}_i^{-1})^{-d_2}(1-\sigma_1(p_i-\mu)^{-1})^{-r_1}(1-\sigma_2p_i^{-1})^{-r_2},\\
        &\psi_j=(-q_j)^{n}(-q_j-\mu)^{k}(-q_j-\nu)^{l}(1+\lambda_1q_j)^{d_1}(1+\lambda_2\bar{q}_j^{-1})^{d_2}(1+\sigma_1(q_j+\mu)^{-1})^{r_1}(1+\sigma_2q_j^{-1})^{r_2}.\label{fd-psi}
    \end{align}
   In Eqs. \eqref{fd-kp1}-\eqref{fd-kp2}, the discrete variables $l$, $d_2$, and $r_2$ remain unchanged, while in Eqs. \eqref{fd-kp3}-\eqref{fd-kp4}, $k$, $d_1$, and $r_1$ are invariant. 
\end{lemma}
The detailed proof is given in Sec. \ref{lemma-proof}. By imposing the constraints in \eqref{reduce} and
\begin{equation}
 \lambda_2=\frac{(\mu-\nu)\lambda_1}{\nu(1-\mu\lambda_1)},\qquad
 \sigma_1=\frac{(\mu-\nu)\sigma_2}{\nu-\sigma_2},
 \label{eq:aux}
\end{equation}
 we have
\begin{align}
 \tau_{n+1,k+1,l}(d_1,d_2,r_1,r_2)
 &=\tau_{n,k,l+1}(d_1,d_2,r_1,r_2),\label{eq:index}\\
 \tau_{n,k,l}(d_1+1,d_2+1,r_1,r_2)
 &=\tau_{n,k,l}(d_1,d_2,r_1,r_2),\label{eq:spacered}\\
 \tau_{n,k,l}(d_1,d_2,r_1+1,r_2+1)
 &=\tau_{n,k,l}(d_1,d_2,r_1,r_2).\label{eq:timered}
\end{align}
In this case, we eliminate $d_2$ and $r_1$ and set
\begin{equation}
 \lambda_1=\lambda,\quad d_1=d,\quad \sigma_2=-\sigma,\quad r_2=r.
 \label{eq:steps}
\end{equation}
Let
\begin{equation}
 f_d^r=\tau_{0,0,0}(d,r),\quad s_d^r=\tau_{0,0,1}(d,r),\quad
 g_d^r=\tau_{0,1,0}(d,r),\quad h_d^r=\tau_{1,0,0}(d,r).
 \label{eq:corners}
\end{equation}
After the reductions, Eqs. \eqref{fd-kp1}-\eqref{fd-kp4} become
\begin{align}
 &g_d^rh_{d+1}^r-(1-\mu\lambda)g_{d+1}^rh_d^r
   =\mu\lambda s_d^rf_{d+1}^r,\label{eq:B1}\\
 &(\nu+\sigma)g_d^rh_{d+1}^{r+1}
 -[\nu(1-\mu\lambda)+\sigma(1-\nu\lambda)]g_{d+1}^rh_d^{r+1}
=\lambda\nu(\mu+\sigma)s_d^rf_{d+1}^{r+1},\label{eq:B2}\\
 &\nu s_d^rf_d^{r+1}-(\nu+\sigma)s_d^{r+1}f_d^r
   =-\sigma g_d^rh_d^{r+1},\label{eq:B3}\\
 &\nu(1-\mu\lambda)s_d^rf_{d+1}^{r+1}
 -[\nu(1-\mu\lambda)+\sigma(1-\nu\lambda)]s_d^{r+1}f_{d+1}^r
=-\sigma(1-\nu\lambda)g_d^rh_{d+1}^{r+1}.\label{eq:B4}
\end{align}
Eqs. \eqref{eq:B1}-\eqref{eq:B4} are the fully discrete analogues of Eqs. \eqref{dd-kp1}-\eqref{dd-kp4}.

\subsection{Proof of Theorem \ref{thm:fd-2ch}}

\begin{proof}
From Eqs. \eqref{fd-u_rho} and \eqref{fd-delta}, we have
\begin{equation}\label{eq:alpha-mesh-velocity-ratios}
\frac{2+\delta_{d+1}^r}{2-\delta_{d+1}^r}
 =(1-\mu\lambda)\frac{g_{d+1}^rh_d^r}{g_d^rh_{d+1}^r},
\qquad
\frac{2+\sigma u_d^r}{2-\sigma u_d^r}
 =\frac{g_d^{r+1}h_d^r}{g_d^rh_d^{r+1}}.
\end{equation}
Comparing the first identity at $r$ and $r+1$ and using the second,
we obtain
\[
\frac{(2+\delta_{d+1}^{r+1})(2-\delta_{d+1}^r)}
 {(2-\delta_{d+1}^{r+1})(2+\delta_{d+1}^r)}
 =\frac{(2+\sigma u_{d+1}^r)(2-\sigma u_d^r)}
 {(2-\sigma u_{d+1}^r)(2+\sigma u_d^r)},
\]
which gives Eq. \eqref{fd-delta-eqn}.

Next, dividing Eq. \eqref{eq:B3} by
$s_d^rf_d^rh_d^{r+1}/h_d^r$ gives
\[
\nu\Gamma_d^r
 -(\nu+\sigma)\frac{s_d^{r+1}h_d^r}{s_d^rh_d^{r+1}}
 =-\sigma\rho_d^r.
\]
Thus
\begin{equation}\label{eq:alpha-local-time-ratio}
\frac{s_d^{r+1}h_d^r}{s_d^rh_d^{r+1}}
 =\frac{\nu\Gamma_d^r+\sigma\rho_d^r}{\nu+\sigma}.
\end{equation}
By the definitions in Eq. \eqref{fd-u_rho}, we have
\[
\frac{\rho_d^{r+1}}{\rho_d^r}
 =\frac{g_d^{r+1}h_d^r}{g_d^rh_d^{r+1}}
 \left(
 \frac{s_d^{r+1}h_d^r}{s_d^rh_d^{r+1}}
 \frac{f_d^{r+1}h_d^r}{f_d^rh_d^{r+1}}
 \right)^{-1}.
\]
Substitution of Eqs. \eqref{eq:alpha-mesh-velocity-ratios}
and \eqref{eq:alpha-local-time-ratio} yields
Eq. \eqref{fd_constraint}.

From Eq. \eqref{eq:B1} and the definition of
$\delta_{d+1}^r$, we also have
\begin{equation}\label{eq:alpha-spatial-cross-ratios}
\frac{g_d^rh_{d+1}^r}{s_d^rf_{d+1}^r}
 =-\frac{\mu\lambda(2-\delta_{d+1}^r)}
 {2\delta_{d+1}^r},\
\frac{g_{d+1}^rh_d^r}{s_d^rf_{d+1}^r}
 =-\frac{\mu\lambda(2+\delta_{d+1}^r)}
 {2(1-\mu\lambda)\delta_{d+1}^r}.
\end{equation}
Dividing Eq. \eqref{eq:B1} at time level $r+1$ by $s_d^rf_{d+1}^r\frac{h_d^{r+1}h_{d+1}^{r+1}}{h_d^{r}h_{d+1}^{r}}$
and using Eqs. \eqref{eq:alpha-mesh-velocity-ratios}-\eqref{eq:alpha-local-time-ratio}, we obtain
\begin{align*}
\frac{g_d^rh_{d+1}^r}{s_d^rf_{d+1}^r}
\frac{2+\sigma u_d^r}{2-\sigma u_d^r}
-(1-\mu\lambda)
\frac{g_{d+1}^rh_d^r}{s_d^rf_{d+1}^r}
\frac{2+\sigma u_{d+1}^r}{2-\sigma u_{d+1}^r}=
\frac{\mu\lambda}{\nu+\sigma}
(\nu\Gamma_d^r+\sigma\rho_d^r)
\Gamma_{d+1}^r.
\end{align*}
Substituting Eq. \eqref{eq:alpha-spatial-cross-ratios} into the above
equation, we arrive at Eq. \eqref{fd-rho-eqn}.

Finally, using Eq.~\eqref{eq:alpha-spatial-cross-ratios},
Eq.~\eqref{eq:B2} is rewritten as
\begin{equation}\label{eq:alpha-mixed-first}
\begin{aligned}
&[\nu(1-\mu\lambda)+\sigma(1-\nu\lambda)]
 (2+\delta_{d+1}^r)\\
&\quad=(1-\mu\lambda)
 \left[(\nu+\sigma)(2-\delta_{d+1}^r)
 +\frac{2\nu(\mu+\sigma)}{\mu}
 \delta_{d+1}^r\Gamma_{d+1}^r\right]
 \frac{h_{d+1}^{r+1}h_d^r}{h_{d+1}^rh_d^{r+1}}.
\end{aligned}
\end{equation}
Similarly, Eqs.~\eqref{eq:B4} and
\eqref{eq:alpha-local-time-ratio} give
\begin{equation}\label{eq:alpha-mixed-second}
\begin{aligned}
&\left[\nu(1-\mu\lambda)\Gamma_{d+1}^r
 -\frac{\sigma\mu\lambda(1-\nu\lambda)(2-\delta_{d+1}^r)}
 {2\delta_{d+1}^r}\right]
 \frac{h_{d+1}^{r+1}h_d^r}{h_{d+1}^rh_d^{r+1}}=
 \frac{[\nu(1-\mu\lambda)+\sigma(1-\nu\lambda)]
 (\nu\Gamma_d^r+\sigma\rho_d^r)}{\nu+\sigma}.
\end{aligned}
\end{equation}
Eliminating $ \frac{h_{d+1}^{r+1}h_d^r}{h_{d+1}^rh_d^{r+1}}$ between
Eqs. \eqref{eq:alpha-mixed-first} and
\eqref{eq:alpha-mixed-second}, cancelling the common parameter
factor, and dividing by $\nu(1-\mu\lambda)$, we find
\[
\begin{aligned}
(2+\delta_{d+1}^r)\Gamma_{d+1}^r
 -\frac{\sigma\mu\lambda(1-\nu\lambda)}
 {2\nu(1-\mu\lambda)}
 \left(\frac4{\delta_{d+1}^r}-\delta_{d+1}^r\right)=
 \left[2-\delta_{d+1}^r
 +\frac{2\nu(\mu+\sigma)\delta_{d+1}^r}
 {\mu(\nu+\sigma)}\Gamma_{d+1}^r\right]
 \left(\Gamma_d^r+\frac{\sigma\rho_d^r}{\nu}\right).
\end{aligned}
\]
This is equivalent to Eq. \eqref{fd-u-eqn}.
\end{proof}

\section{Proofs of Lemmas \ref{kp}, \ref{sd-kp}, and \ref{fd-kp}}\label{lemma-proof}
In this section, we prove Lemmas \ref{kp}, \ref{sd-kp}, and \ref{fd-kp} from the dKP hierarchy. The dKP hierarchy, or the Hirota-Miwa (HM) system \cite{hirota1981,miwa1982}, admits an infinite set of bilinear equations, where the lattice variables $(k_i,k_j,k_m)$ are chosen from $\{ k_1,k_2,k_3,\cdots\}$:
\begin{align}
        &(a_i-a_j)\tau_{ij}\tau_{m}+(a_j-a_m)\tau_{jm}\tau_i+(a_m-a_i)\tau_{im}\tau_j=0,\label{dkp}
\end{align}
which follows from the compatibility condition of the linear system \cite{nimmo1997}
\begin{align}
    \phi_{i_1}-\phi_{i_2}=(a_{i_1}-a_{i_2})u^{{i_1}{i_2}}\phi,\quad i_1,i_2\in\{i,j,m\},\label{dkp-lax}
\end{align}
where $\phi=\phi(k_i,k_j,k_m)$, $\tau=\tau(k_i,k_j,k_m)$, and $u^{ij}=\tau_{ij}\tau/(\tau_i\tau_j)$. 

The dKP hierarchy possesses Gram-type determinant solutions \cite{ohta1993}:
\begin{align}
\tau(k_1,k_2,k_3,\cdots)=|m_{ij}|=\left|c_{ij}+\frac{1}{p_i+q_j}\prod_{s}\left(-\frac{p_i-a_s}{q_j+a_s}\right)^{-k_s}\right|_{1\leq i,j\leq N}.\label{gram}
\end{align}
Here $c_{ij},p_i,q_j$ are constants.

\subsection{Proof of Lemma \ref{fd-kp}}
\begin{proof}
We start from the dKP hierarchy \eqref{dkp} with $7$ different parameters. Choose
\begin{equation}
\begin{gathered}
a_1=0,\qquad a_2=\mu,\qquad a_3=\nu,\qquad
 a_4=\lambda_1^{-1},\\
a_5=\sigma_2,\qquad a_6=\mu+\sigma_1,\qquad
 a_7=\frac{\nu}{1+\nu\lambda_2},
\end{gathered}
\label{eq:unified-seven-parameters}
\end{equation}
and introduce the lattice coordinates
\begin{equation}
\begin{gathered}
n=k_1+k_5,\qquad k=k_2+k_6,\qquad l=k_3+k_7,\\
d_1=k_4,\qquad d_2=k_7,\qquad r_1=k_6,\qquad r_2=k_5.
\end{gathered}
\label{eq:unified-coordinate-change}
\end{equation}
Then we have
\begin{equation}
\tau_{n,k,l}(d_1,d_2,r_1,r_2)
=\tau(n-r_2,k-r_1,l-d_2,d_1,r_2,r_1,d_2).
\label{eq:unified-tau-identification}
\end{equation}
Substitution of \eqref{eq:unified-seven-parameters} and
\eqref{eq:unified-coordinate-change} into
\eqref{dkp} gives
\eqref{fd-gram}--\eqref{fd-psi}.
For the $d_2$ factor, the required identity is
\[
\frac{(a_7+q_j)/(a_7-p_i)}{(\nu+q_j)/(\nu-p_i)}
=\frac{1+\lambda_2(q_j^{-1}+\nu^{-1})^{-1}}
       {1-\lambda_2(p_i^{-1}-\nu^{-1})^{-1}}.
\]
The factors involving $r_1$ and $r_2$ arise by dividing the Miwa multipliers
for $a_6$ and $a_5$ by those for $a_2$ and $a_1$, respectively.

For Eq. \eqref{fd-kp1}, we select the three directions
$(1,2,4)$, whose parameters are $(0,\mu,\lambda_1^{-1})$.
Equation \eqref{dkp} gives
\begin{equation}
-\mu\tau_{12}\tau_4
+(\mu-\lambda_1^{-1})\tau_{24}\tau_1
+\lambda_1^{-1}\tau_{14}\tau_2=0.
\label{eq:unified-hm124}
\end{equation}
Using \eqref{eq:unified-coordinate-change}, multiplying by $\lambda_1$,
and rearranging the terms, we obtain Eq. \eqref{fd-kp1}.

For Eq. \eqref{fd-kp2}, we select the three directions
$(1,6,4)$, associated with the parameters 
$(0,\mu+\sigma_1,\lambda_1^{-1})$. We obtain
\begin{equation}
-(\mu+\sigma_1)\tau_{16}\tau_4
+(\mu+\sigma_1-\lambda_1^{-1})\tau_{64}\tau_1
+\lambda_1^{-1}\tau_{14}\tau_6=0.
\label{eq:unified-hm164}
\end{equation}
Since $k_6+1$ increases both $k$ and $r_1$ by one, multiplication by
$\lambda_1$  together with the same relabelling yields Eq. \eqref{fd-kp2}.

For Eq. \eqref{fd-kp3}, we choose the three directions
$(1,3,5)$, whose parameters are $(0,\nu,\sigma_2)$. We have
\begin{equation}
-\nu\tau_{13}\tau_5
+(\nu-\sigma_2)\tau_{35}\tau_1
+\sigma_2\tau_{15}\tau_3=0.
\label{eq:unified-hm135}
\end{equation}
Evaluate this identity at the lattice point with relabelled coordinates
$(n-1,k,l;d_1,d_2,r_1,r_2)$. Since $k_5+1$ increases both $n$ and $r_2$
by one, we have, for example,
\[
\tau_{15}=\tau_{n+1,k,l}(d_2,r_2+1),\qquad
\tau_3=\tau_{n-1,k,l+1}(d_2,r_2).
\]
Relabelling  the remaining factors in the same way and rearranging
\eqref{eq:unified-hm135} gives Eq. \eqref{fd-kp3}.

Finally, for Eq. \eqref{fd-kp4}, we choose the three directions
$(1,7,5)$, whose parameters are
$(0,\nu/(1+\nu\lambda_2),\sigma_2)$. Then
\begin{equation}
-a_7\tau_{17}\tau_5
+(a_7-\sigma_2)\tau_{75}\tau_1
+\sigma_2\tau_{15}\tau_7=0.
\label{eq:unified-hm175}
\end{equation}
Evaluate this identity at the same relabelled base point
$(n-1,k,l;d_1,d_2,r_1,r_2)$. Here $k_7+1$ increases both $l$ and $d_2$
by one, whereas $k_5+1$ increases both $n$ and $r_2$ by one.
Dividing \eqref{eq:unified-hm175} by $-a_7$ and using
$a_7^{-1}=\nu^{-1}+\lambda_2$ gives Eq. \eqref{fd-kp4}.
\end{proof}

\subsection{Proof of Lemma \ref{sd-kp}}
\begin{proof}
For the semi-discrete case, we  retain finite $\lambda_1$ and
$\lambda_2$  and apply the Miwa transformation
by taking $\sigma_1\to0$ and $\sigma_2\to0$,
\begin{align*}
    &t_{-1}=r_1\sigma_1,\quad
t_{-2}=\frac12r_1\sigma_1^2,\quad\ldots,\quad
t_{-r}=\frac1rr_1\sigma_1^r,\\
&x_{-1}=r_2\sigma_2,\quad
x_{-2}=\frac12r_2\sigma_2^2,\quad\ldots,\quad
x_{-r}=\frac1rr_2\sigma_2^r,\ r=1,2,\cdots.
\end{align*}
The first fully discrete bilinear equation is independent
of $\sigma_1$ and $\sigma_2$, and hence remains unchanged
in the semi-discrete limit, giving Eq. \eqref{d-kp1}. The second fully discrete bilinear equation can be
expanded as
\begin{align}
&-\sum_{L=0}^{\infty}
\lambda_1^{-1}\sigma_1^L
S_L\left(-\frac12\widetilde D_-\right)
\tau_{n+1,k,l}(d_1+1)\cdot
\tau_{n,k+1,l}(d_1)
\notag\\
&+\sum_{L=0}^{\infty}
(\lambda_1^{-1}-\mu-\sigma_1)\sigma_1^L
S_L\left(\frac12\widetilde D_-\right)
\tau_{n,k+1,l}(d_1+1)\cdot
\tau_{n+1,k,l}(d_1)
\notag\\
&+\sum_{L=0}^{\infty}
(\mu+\sigma_1)\sigma_1^L
S_L\left(\frac12\widetilde D_-\right)
\tau_{n+1,k+1,l}(d_1)\cdot
\tau_{n,k,l}(d_1+1)=0,
\end{align}
where
\[
\widetilde D_-=
\left(D_{t_{-1}},\frac12D_{t_{-2}},
\ldots,\frac1rD_{t_{-r}},\ldots\right).
\]
Here $S_n(\mathbf{x})$ are the elementary Schur polynomials, which are defined by the generating function
$$
\sum_{n=0}^{\infty} S_n(\mathbf{x}) \lambda^n = \exp\left( \sum_{k=1}^{\infty} x_k \lambda^k \right), \qquad \mathbf{x} = (x_1, x_2, \dots).
$$
For example, we have $S_0(\mathbf{x}) = 1$, $S_1(\mathbf{x}) = x_1$, $S_2(\mathbf{x}) = \frac{1}{2}x_1^2 + x_2$, $\cdots$.
At order $\sigma_1^0$, we obtain
\begin{align}
&\tau_{n,k+1,l}(d_1)
\tau_{n+1,k,l}(d_1+1)
-(1-\mu\lambda_1)
\tau_{n,k+1,l}(d_1+1)
\tau_{n+1,k,l}(d_1)
\notag\\
&\qquad=
\mu\lambda_1
\tau_{n+1,k+1,l}(d_1)
\tau_{n,k,l}(d_1+1),
\end{align}
which also gives Eq. \eqref{d-kp1}.
At order $\sigma_1^1$, by taking
$t_\mu=t_{-1}$, we arrive at
\begin{align}
&D_{t_\mu}\bigl[
\tau_{n,k+1,l}(d_1)\cdot
\tau_{n+1,k,l}(d_1+1)
-\tau_{n,k+1,l}(d_1+1)\cdot
\tau_{n+1,k,l}(d_1)
\bigr]
\notag\\
&=\lambda_1(\mu D_{t_\mu}+2)
\bigl[
\tau_{n+1,k+1,l}(d_1)\cdot
\tau_{n,k,l}(d_1+1)
-\tau_{n,k+1,l}(d_1+1)\cdot
\tau_{n+1,k,l}(d_1)
\bigr].
\end{align}

Similarly, for the third and fourth fully discrete
bilinear equations, we apply the Miwa transformation
in the $r_2$ direction. Using
\[
\tau_{n,k,l}(d_2,r_2+1)
=\tau_{n,k,l}(d_2,r_2)
+\sigma_2\partial_{x_{-1}}
\tau_{n,k,l}(d_2,r_2)
+O(\sigma_2^2),
\]
the coefficients of $\sigma_2^0$ vanish
identically.

At order $\sigma_2^1$, the third
fully discrete bilinear equation gives
\begin{align}
&\nu D_{x_{-1}}
\tau_{n,k,l+1}(d_2)\cdot
\tau_{n,k,l}(d_2)
\notag\\
&\quad-\tau_{n,k,l+1}(d_2)
\tau_{n,k,l}(d_2)
+\tau_{n-1,k,l+1}(d_2)
\tau_{n+1,k,l}(d_2)=0,
\end{align}
which is equivalent to
\begin{equation}
(\nu D_{x_{-1}}-1)
\tau_{n,k,l+1}(d_2)\cdot
\tau_{n,k,l}(d_2)
=
-\tau_{n-1,k,l+1}(d_2)
\tau_{n+1,k,l}(d_2).
\end{equation}

Likewise, the coefficient of $\sigma_2^1$
in the fourth fully discrete bilinear equation
yields
\begin{align}
(D_{x_{-1}}-\lambda_2-\nu^{-1})
\tau_{n,k,l+1}(d_2+1)\cdot
\tau_{n,k,l}(d_2)
\notag=
-(\lambda_2+\nu^{-1})
\tau_{n-1,k,l+1}(d_2+1)
\tau_{n+1,k,l}(d_2).
\end{align}
\end{proof}
\subsection{Proof of Lemma \ref{kp}}
\begin{proof}
    Applying the Miwa transformation by taking
$\lambda_1\to0$ and $\lambda_2\to0$, with
\[
x_1=d_1\lambda_1,\quad
x_2=\frac12d_1\lambda_1^2,\quad
\ldots,\quad
x_r=\frac1r d_1\lambda_1^r,
\qquad
t_\nu=d_2\lambda_2,
\]
to the semi-discrete bilinear equations \eqref{d-kp1}-\eqref{d-kp4}, we obtain the continuous bilinear equations below.

For the first semi-discrete bilinear equation \eqref{d-kp1},
the coefficient of $\lambda_1^1$ gives
\begin{align*}
&-D_{x_1}\tau_{n,k+1,l}\cdot\tau_{n+1,k,l}
+\mu\tau_{n,k+1,l}\tau_{n+1,k,l}\\
&\qquad=\mu\tau_{n+1,k+1,l}\tau_{n,k,l},
\end{align*}
which yields
\begin{equation}
(D_{x_1}-\mu)
\tau_{n,k+1,l}\cdot\tau_{n+1,k,l}
=-\mu\tau_{n+1,k+1,l}\tau_{n,k,l}.
\end{equation}

For the second semi-discrete bilinear equation \eqref{d-kp2},
the coefficient of $\lambda_1^1$ gives
\begin{align*}
&-D_{t_\mu}D_{x_1}
\tau_{n,k+1,l}\cdot\tau_{n+1,k,l}\\
&=(\mu D_{t_\mu}+2)
\bigl(
\tau_{n+1,k+1,l}\cdot\tau_{n,k,l}
-\tau_{n,k+1,l}\cdot\tau_{n+1,k,l}
\bigr).
\end{align*}
Rearranging the above equation, we obtain
\begin{align}
\bigl[D_{t_\mu}(D_{x_1}-\mu)-2\bigr]
\tau_{n,k+1,l}\cdot\tau_{n+1,k,l}=
-(\mu D_{t_\mu}+2)
\tau_{n+1,k+1,l}\cdot\tau_{n,k,l}.
\end{align}

The third semi-discrete bilinear equation \eqref{d-kp3} is independent
of $\lambda_1$ and $\lambda_2$, and hence remains unchanged
\begin{equation}
(\nu D_{x_{-1}}-1)
\tau_{n,k,l+1}\cdot\tau_{n,k,l}
=-\tau_{n-1,k,l+1}\tau_{n+1,k,l}.
\end{equation}

For the fourth semi-discrete bilinear equation \eqref{d-kp4},
the coefficient of $\lambda_2^0$ reproduces Eq. \eqref{kp3}.
At order $\lambda_2^1$, we obtain
\begin{align*}
&\frac12(D_{x_{-1}}-\nu^{-1})D_{t_\nu}
\tau_{n,k,l+1}\cdot\tau_{n,k,l}
-\tau_{n,k,l+1}\tau_{n,k,l}\\
&\qquad=
-\frac1{2\nu}D_{t_\nu}
\tau_{n-1,k,l+1}\cdot\tau_{n+1,k,l}
-\tau_{n-1,k,l+1}\tau_{n+1,k,l}.
\end{align*}
Multiplying by $2\nu$ and rearranging yields Eq. \eqref{kp4}.
\end{proof}

\section{Lax representations of the semi-discrete and fully discrete
2CH equations}\label{Lax}
In this section, starting from the linear spectral problem \eqref{dkp-lax} of the dKP hierarchy \eqref{dkp}, we obtain the Lax pairs for the semi-discrete and fully discrete
2CH equations through reductions and transformations. 

\subsection{A common scalar linear problem from the dKP hierarchy}
Recall the dKP hierarchy \eqref{dkp} and the associated linear system \eqref{dkp-lax}. We define the operator $\mathcal{T}_{i}$ by
\begin{align}
    \mathcal{T}_{i}\tau=\tau_i,
\end{align}
and choose the parameters as in \eqref{eq:unified-seven-parameters}.
The linear system \eqref{dkp-lax} for $(a_1,a_2)$ becomes
\begin{align}
    \phi_1-\phi_2=-\mu\frac{\tau_{12}\tau}{\tau_1\tau_2}\phi.\label{lax-d-dkp}
\end{align}
In order to reduce to the 2CH equation, we take $k_1=n,k_2=k,k_3=l$, and consider the index reduction \eqref{red3}. If we define the operator $A$ by
\begin{align}
    A=\mathcal{T}_1\mathcal{T}_2 \mathcal{T}_3^{-1},
\end{align}
then from \eqref{red3} we have $A\tau=\tau$.  It follows that
\begin{align}
    A\phi_1-A\phi_2=A(\phi_1-\phi_2)=-\mu A\left(\frac{\tau_{12}\tau}{\tau_1\tau_2}\phi\right)=-\mu\frac{\tau_{12}\tau}{\tau_1\tau_2}A\phi,
\end{align}
which implies that if $\phi$ satisfies Eq. \eqref{lax-d-dkp}, then $A\phi$ also satisfies Eq. \eqref{lax-d-dkp}. Now we can define
\begin{align}
    A\phi=\frac{1}{z}\phi,
\end{align}
or alternatively,
\begin{align}
    \phi_3=z\phi_{12},\label{lax-parameter}
\end{align}
and $\Phi=(\phi,\phi_1)^T$.
Then for another lattice parameter $a_i$, we have
\begin{align}
&\phi_i=\phi_1+a_i\frac{\tau_{1i}\tau}{\tau_1\tau_i}\phi,\\
    &\phi_2=\phi_i+(\mu-a_i)\frac{\tau_{2i}\tau}{\tau_2\tau_i}\phi,\\
    &\phi_3=\phi_i+(\nu-a_i)\frac{\tau_{3i}\tau}{\tau_3\tau_i}\phi.
\end{align}
By applying the forward shift operator $\mathcal{T}_1$ to the second equation above and using Eqs. \eqref{red3} and \eqref{lax-parameter}, we have
\begin{align}
    \phi_{1i}&=\phi_{12}-(\mu-a_i)\frac{\tau_{12i}\tau_1}{\tau_{12}\tau_{1i}}\phi_1\notag\\
    &=\frac1z\phi_3-(\mu-a_i)\frac{\tau_{3i}\tau_1}{\tau_{3}\tau_{1i}}\phi_1\notag\\
    &=\frac1z\left(\phi_i+(\nu-a_i)\frac{\tau_{3i}\tau}{\tau_3\tau_i}\phi\right)-(\mu-a_i)\frac{\tau_{3i}\tau_1}{\tau_{3}\tau_{1i}}\phi_1\notag\\
    &=\frac1z\left(a_i\frac{\tau_{1i}\tau}{\tau_1\tau_i}+(\nu-a_i)\frac{\tau_{3i}\tau}{\tau_3\tau_i}\right)\phi-\left((\mu-a_i)\frac{\tau_{3i}\tau_1}{\tau_{3}\tau_{1i}}-\frac1z\right)\phi_1.
\end{align}
Consequently, we have
\begin{align}
    \Phi_i=\mathsf D(a_i;z)\Phi,
\end{align}
with
\begin{align}
    \mathsf D(a_i;z)=\left(
\begin{matrix}
a_i\frac{\tau_{1i}\tau}{\tau_1\tau_i} & 1 \\
\frac1z\left(a_i\frac{\tau_{1i}\tau}{\tau_1\tau_i}+(\nu-a_i)\frac{\tau_{3i}\tau}{\tau_3\tau_i}\right)
&
\frac1z-(\mu-a_i)\frac{\tau_{3i}\tau_1}{\tau_{3}\tau_{1i}}
\end{matrix}
\right).\label{common-lax}
\end{align}

\subsection{Proof of Proposition \ref{fd-2ch-lax}}
\begin{proof}
\textbf{Step 1: the discrete spatial Lax matrix.} Note $a_4=\lambda_1^{-1}=\lambda^{-1}$. By taking $(n,k,l)=(0,0,0)$, we have
\begin{align}
    \mathsf D(\lambda^{-1};z)=\left(
\begin{matrix}
\lambda^{-1}\frac{h_{d+1}f_d}{h_df_{d+1}} & 1 \\
\frac1z\left(\lambda^{-1}\frac{h_{d+1}f_d}{h_df_{d+1}}+(\nu-\lambda^{-1})\frac{s_{d+1}f_d}{s_df_{d+1}}\right)
&
\frac1z-(\mu-\lambda^{-1})\frac{s_{d+1}h_d}{s_dh_{d+1}}
\end{matrix}
\right).
\end{align}
The time index is fixed and suppressed in this step. The next step is to express the $\tau$-function ratios in $\mathsf D(\lambda^{-1};z)$ in terms of the potentials $u,\rho,\delta$ of the discrete 2CH equation. Take the diagonal gauge
\begin{equation}
 \mathsf H_d=\operatorname{diag}
     \left(\frac{f_d}{h_d},\frac{g_d}{s_d}\right),
 \qquad \Psi_d=(\lambda z)^d\mathsf H_d\Phi_d.
 \label{eq:fwd-gauge}
\end{equation}
Then $\Psi_{d+1}=L_{d+1} (z)\Psi_d$, with
\begin{equation}
 L_{d+1}(z)=\lambda z\,
 \mathsf H_{d+1}\mathsf D(\lambda^{-1};z)\big|_d
 \mathsf H_d^{-1}.
 \label{eq:fwd-spacegauge}
\end{equation}
Direct matrix multiplication gives
\begin{equation}
 \begin{aligned}
 L_{d+1} (z)=\begin{pmatrix}
 z&\displaystyle \lambda z\frac{s_df_{d+1}}{g_dh_{d+1}}\\[3mm]
 \displaystyle\rho_{d+1}-(1-\nu\lambda)
 \frac{g_{d+1}h_d}{s_df_{d+1}}
 &\displaystyle z(1-\mu\lambda)
 \frac{g_{d+1}h_d}{g_dh_{d+1}}
 +\lambda\frac{g_{d+1}s_d}{s_{d+1}g_d}
 \end{pmatrix},
 \end{aligned}
 \label{eq:fwd-Ltau}
\end{equation}
where $\rho_d=g_dh_d/(s_df_d)$. Moreover, by recalling Eqs. \eqref{eq:B1} and \eqref{eq:alpha-mesh-velocity-ratios}, we have
\begin{align}
 \frac{2+\delta_{d+1}}{2-\delta_{d+1}}
 =(1-\mu\lambda)\frac{g_{d+1}h_d}{g_dh_{d+1}},\ 
 \frac{s_df_{d+1}}{g_dh_{d+1}}
 =-\frac{2\delta_{d+1}}
 {\mu\lambda(2-\delta_{d+1})},\
 \frac{g_{d+1}h_d}{s_df_{d+1}}
 =-\frac{\mu\lambda(2+\delta_{d+1})}
 {2(1-\mu\lambda)\delta_{d+1}}.
 \label{eq:fwd-spacecross2}
\end{align}
Also,
\begin{equation}
 \lambda\frac{g_{d+1}s_d}{s_{d+1}g_d}
 =\lambda\rho_{d+1}\frac{s_df_{d+1}}{g_dh_{d+1}}
 =-\frac{2\rho_{d+1}\delta_{d+1}}
 {\mu(2-\delta_{d+1})}.
\end{equation}
Substitution in \eqref{eq:fwd-Ltau} gives the discrete spatial
Lax matrix \eqref{sr:L}.

\textbf{Step 2: the discrete time Lax matrix.} For the discrete time Lax matrix, note that
\begin{equation}
 \frac{1-\sigma/q_j}{1+\sigma/p_i}=\left(-\frac{p_i}{q_j}\right)\left(-\frac{p_i+\sigma}{q_j-\sigma}\right)^{-1},
\end{equation}
and $a_1=0,\ a_5=\sigma_2=\sigma$. Thus $r\to r+1$ acts as $\mathcal{T}_{5}\mathcal{T}_1^{-1}$, and
the transformation is
\begin{equation}
 \Phi^{r+1}=
 \mathsf D (0;z)^{-1}\big|_{r+1}
 \mathsf D (-\sigma;z)\big|_r\Phi^r.
 \label{eq:fwd-rawtime}
\end{equation}

The spatial index is fixed and suppressed in this step. Denote the two intermediate $\tau$-functions by
\begin{equation}
 \Omega^{r+1}=\tau_{2,0,0}(r+1),\qquad
 B^{r+1}=\tau_{1,0,1}(r+1).
 \label{eq:fwd-twoextratau}
\end{equation}
Since $\mathcal{T}_{5}f^r=h^{r+1}$,
$\mathcal{T}_1\mathcal{T}_{5}f^r=\Omega^{r+1}$, and
$\mathcal{T}_3 \mathcal{T}_{5}f^r=B^{r+1}$, the matrices in
\eqref{eq:fwd-rawtime} are given explicitly by
\begin{equation}
 \mathsf D (0;z)\big|_{r+1}=
 \begin{pmatrix}
 0&1\\[2mm]
 \displaystyle\frac{\nu f^{r+1}B^{r+1}}
 {z s^{r+1}h^{r+1}}
 &\displaystyle\frac1z-\mu
 \frac{h^{r+1}B^{r+1}}
 {\Omega^{r+1}s^{r+1}}
 \end{pmatrix},
 \label{eq:fwd-D0}
\end{equation}
\begin{equation}
 \mathsf D (-\sigma;z)\big|_r=
 \begin{pmatrix}
 \displaystyle-\frac{\sigma f^r\Omega^{r+1}}
 {h^rh^{r+1}}&1\\[2mm]
 \displaystyle\frac1z\left[
 -\frac{\sigma f^r\Omega^{r+1}}
 {h^rh^{r+1}}
 +(\nu+\sigma)\frac{f^rB^{r+1}}
 {s^rh^{r+1}}\right]
 &\displaystyle\frac1z-(\mu+\sigma)
 \frac{h^rB^{r+1}}
 {\Omega^{r+1}s^r}
 \end{pmatrix}.
 \label{eq:fwd-Dminus}
\end{equation}
The dKP equation \eqref{dkp} with parameters $(0,\mu,-\sigma)$
expresses $\Omega^{r+1}$ in terms of  ordinary
 $\tau$-functions,
\begin{equation}
 -\mu s^rh^{r+1}
 +(\mu+\sigma)s^{r+1}h^r
 -\sigma g^r\Omega^{r+1}=0,
 \label{eq:fwd-omegaHM}
\end{equation}
so that
\begin{equation}
 \Omega^{r+1}=
 \frac{(\mu+\sigma)s^{r+1}h^r
       -\mu s^rh^{r+1}}{\sigma g^r}.
 \label{eq:fwd-omega}
\end{equation}

We adopt the same diagonal gauge
$\mathsf H^r=\operatorname{diag}(f^r/h^r,g^r/s^r)$.
Substituting \eqref{eq:fwd-D0}-\eqref{eq:fwd-omega} into
\eqref{eq:fwd-rawtime} and multiplying gives
\begin{equation}
\begin{aligned}
 &\mathsf H^{r+1}\mathsf D(0;z)^{-1}\big|_{r+1}
 \mathsf D(-\sigma;z)\big|_r(\mathsf H^r)^{-1}\\
 &\quad=\begin{pmatrix}
 \displaystyle\frac{\nu+\sigma}{\nu}
 \frac{h^rs^{r+1}}{h^{r+1}s^r}
 -\frac{\sigma\mu z}{\nu}
 &\displaystyle-\frac{\sigma z}{\nu}\\[3mm]
 \displaystyle\mu\frac{g^{r+1}s^r}{g^rs^{r+1}}
 -(\mu+\sigma)\frac{g^{r+1}h^r}{g^rh^{r+1}}
 &\displaystyle\frac{g^{r+1}s^r}{g^rs^{r+1}}
 \end{pmatrix}.
\end{aligned}
 \label{eq:fwd-Mtau}
\end{equation}
The intermediate $\tau$-functions $\Omega^{r+1}$ and $B^{r+1}$
have been eliminated.

Using the dependent variable transformations \eqref{fd-u_rho}
and the bilinear equation \eqref{eq:B3}, we have
\begin{align}
 \frac{g^{r+1}h^r}{g^rh^{r+1}}
 =\frac{2+\sigma u^r}{2-\sigma u^r},\qquad
 \frac{f^{r+1}h^r}{f^rh^{r+1}}=\Gamma^r,\qquad
 \frac{s^{r+1}h^r}{s^rh^{r+1}}
 =\frac{\nu\Gamma^r+\sigma\rho^r}{\nu+\sigma}.
 \label{eq:fwd-timecross}
\end{align}
In particular,
\begin{equation}
 \frac{\nu+\sigma}{\nu}
 \frac{h^rs^{r+1}}{h^{r+1}s^r}
 =\Gamma^r+\frac{\sigma\rho^r}{\nu}.
 \label{eq:fwd-M11id}
\end{equation}
The remaining time ratio is expressed entirely in the variables
at the time level $r$ as
\[
 \frac{g^{r+1}s^r}{g^rs^{r+1}}
 =\frac{g^{r+1}h^r/(g^rh^{r+1})}
        {s^{r+1}h^r/(s^rh^{r+1})}
 =\frac{\nu+\sigma}{\nu\Gamma^r+\sigma\rho^r}
  \frac{2+\sigma u^r}{2-\sigma u^r}.
\]
Substitution into \eqref{eq:fwd-Mtau} gives the discrete time
Lax matrix \eqref{sr:M}. 
\end{proof}

\subsection{Proof of Proposition \ref{sd-2ch-lax}: continuous-time limit}
\begin{proof}
Set $T=r\sigma$ and let $\sigma\to0$ with
$\lambda,\mu,\nu,z$ fixed.
Recall Eq. \eqref{eq:alpha-time-continuum}. We have
\begin{align}
 \Gamma_d^r
 &=1+\frac{\sigma}{2}\left[
 u_d-(\log\rho_d)_T-\frac{\rho_d-1}{\nu}
 \right]+O(\sigma^2),\\
 \frac{2+\sigma u_d^r}{2-\sigma u_d^r}
 &=1+\sigma u_d+O(\sigma^2),\\
 \frac{\nu+\sigma}{\nu\Gamma_d^r+\sigma\rho_d^r}
 \frac{2+\sigma u_d^r}{2-\sigma u_d^r}
 &=1+\frac{\sigma}{2}\left[
 u_d+(\log\rho_d)_T-\frac{\rho_d-1}{\nu}
 \right]+O(\sigma^2).
\end{align}
Substituting these expansions into \eqref{sr:M},
we obtain the limit
\begin{equation}
 M_d^{r}(z)=I+\sigma V_d(z)+O(\sigma^2),
 \label{eq:fwd-Mlimit}
\end{equation}
where
\begin{equation}
 V_d(z)=
 \begin{pmatrix}
 \displaystyle\frac{u_d-(\log\rho_d)_T}{2}
 +\frac{\rho_d+1}{2\nu}-\frac{\mu z}{\nu}
 &\displaystyle-\frac z\nu\\[3mm]
 \displaystyle-1+\frac\mu2
 \left[(\log\rho_d)_T-u_d-\frac{\rho_d-1}{\nu}\right]
 &\displaystyle\frac{u_d+(\log\rho_d)_T}{2}
 +\frac{1-\rho_d}{2\nu}
 \end{pmatrix}.
 \label{eq:fwd-V}
\end{equation}
Expanding \eqref{sr:fd-zero} to first order in $\sigma$
gives
\begin{equation}
 L_{d+1,T}=V_{d+1}L_{d+1}-L_{d+1}V_d.
 \label{eq:fwd-SDzero}
\end{equation}
We thus obtain the Lax pair for the semi-discrete 2CH equation,
$\Psi_{d+1}=L_{d+1}(z)\Psi_d$,
$\Psi_{d,T}=V_d(z)\Psi_d$,
by taking the continuous-time limit of the fully discrete 2CH equation.
\end{proof}

\subsection{Lax representation of the continuous 2CH equation: spatial continuum limit}\label{lax:sd2ch-2ch}
We now take the spatial continuum limit of the semi-discrete Lax pair derived above to obtain the matrix Lax pair for the 2CH equation. Suppose that $\lambda\to0$. The discrete reciprocal transformation and its continuous counterpart yield
\begin{equation}
 \delta_{d+1}=x_{d+1}-x_d
 =-\frac{\mu\lambda}{\rho}+O(\lambda^2),
 \qquad
 \frac{\mu\lambda(1-\nu\lambda)}
 {(1-\mu\lambda)\delta_{d+1}}\longrightarrow-\rho.
 \label{eq:cont-2ch-mesh-asymptotic}
\end{equation}
Since $L_{d+1}(z)\to zI$, we set $Y_d=z^{-d}\Psi_d$.
Then $Y_{d+1}=z^{-1}L_{d+1}Y_d$. For the $(2,1)$ entry, Eq. \eqref{dis-m} yields the identity
\begin{equation}
\begin{aligned}
 2(L_{d+1}(z))_{21}
 =-\nu\delta_{d+1}m_{d+1}
 +\rho_{d+1}-\rho_d+\frac{\mu\lambda(1-\nu\lambda)}{1-\mu\lambda}
 \left(1+\frac{\delta_{d+1}}2\right).
\end{aligned}
\label{eq:cont-2ch-L21-identity}
\end{equation}
Using $m_{d+1}\to m$ and
$(\rho_{d+1}-\rho_d)/\delta_{d+1}\to\rho_x$,
we obtain, by expanding the other three entries of \eqref{sr:L},
\begin{equation}
 \frac1z L_{d+1}(z)
 =I+\delta_{d+1}
 \begin{pmatrix}
 0&\displaystyle-\frac1\mu\\[2mm]
 \displaystyle\frac{-\nu m+\rho_x-\rho}{2z}
 &\displaystyle1-\frac{\rho}{\mu z}
 \end{pmatrix}
 +o(\delta_{d+1}).
 \label{eq:cont-2ch-L-expansion}
\end{equation}
Consequently, the spatial linear problem tends to
\begin{equation}
 Y_x= U(z)Y,\qquad
  U(z)=
 \begin{pmatrix}
 0&\displaystyle-\frac1\mu\\[2mm]
 \displaystyle\frac{-\nu m+\rho_x-\rho}{2z}
 &\displaystyle1-\frac{\rho}{\mu z}
 \end{pmatrix}.
 \label{eq:cont-2ch-intermediate-U}
\end{equation}

On the other hand, Eq. \eqref{dis-rho-eqn} gives
$(\log\rho)_T=-u_x$ in the continuum limit.
Taking $\lambda\to0$ in \eqref{eq:fwd-V}, we obtain
\begin{equation}
 Y_T=V(z)Y,\qquad
 V(z)=
 \begin{pmatrix}
 \displaystyle\frac{u+u_x}{2}+\frac{\rho+1}{2\nu}
 -\frac{\mu z}{\nu}
 &\displaystyle-\frac z\nu\\[2mm]
 \displaystyle-1-\frac\mu2(u+u_x)
 -\frac{\mu(\rho-1)}{2\nu}
 &\displaystyle\frac{u-u_x}{2}+\frac{1-\rho}{2\nu}
 \end{pmatrix}.
 \label{eq:cont-2ch-intermediate-V}
\end{equation}
Recall that $\partial_T=\partial_t+u\partial_x$. Thus we have
\begin{equation}
 Y_x=U(z)Y,\qquad Y_t=(V(z)-uU(z))Y.
 \label{2ch-Lax}
\end{equation}
The compatibility condition 
\begin{align}
    U_t-(V-uU)_x+[U,V]=0,
\end{align}
gives the 2CH equation \eqref{2ch-1}-\eqref{2ch-3}. 
\begin{remark}
The Lax pair \eqref{2ch-Lax} is gauge
equivalent to the matrix representation of the
2CH spectral problem in \cite{ChenLiuZhang2006}.
Set $\kappa=\nu/(2\mu z)$ and choose a function $F$ satisfying
\[
F_x=\frac12-\frac{\rho}{2\mu z},
\qquad
F_t=\frac{1-\mu z}{2\nu}+\frac{u\rho}{2\mu z}.
\]
Note that $F_{xt}=F_{tx}$, and these derivatives are compatible due to  $\rho_t+(u\rho)_x=0$.
Under the gauge transformation
\[
\widetilde Y=e^{-F}
\begin{pmatrix}
1&0\\[1mm]
-\dfrac12+\dfrac{\rho}{2\mu z}&-\dfrac1\mu
\end{pmatrix}Y,
\]
the linear system becomes
\[
\widetilde Y_x=
\begin{pmatrix}
0&1\\[1mm]
\dfrac14+\kappa m+\dfrac{\kappa^2\rho^2}{\nu^2}&0
\end{pmatrix}\widetilde Y,
\]
\[
\widetilde Y_t=
\begin{pmatrix}
\dfrac{u_x}{2}&\dfrac1{2\kappa}-u\\[2mm]
\displaystyle
\left(\frac1{2\kappa}-u\right)
\left(\frac14+\kappa m+\frac{\kappa^2\rho^2}{\nu^2}\right)
+\frac{u_{xx}}2
&-\dfrac{u_x}{2}
\end{pmatrix}\widetilde Y,
\]
where $m=u-u_{xx}+2/\mu-1/\nu$.
\end{remark}

\section{Conclusion}\label{conclusion}
In this paper, we have constructed integrable semi-discrete and fully discrete analogues of the 2CH equation via reductions of the dKP hierarchy and appropriate discrete reciprocal transformations. Both the continuous and discrete systems admit $N$-soliton solutions expressed in terms of Gram determinants. Their one- and two-soliton solutions have been examined, illustrating smooth, loop, and kink soliton profiles as well as soliton interactions. The associated discrete Lax pairs have been derived from the linear spectral problem of the dKP hierarchy, and temporal and spatial continuum limits have been shown to recover the semi-discrete and continuous Lax representations. Furthermore, reductions to the CH and 2HS equations have been established across the continuous, semi-discrete, and fully discrete levels. These results provide a unified framework for the integrable discretizations of the three equations and clarify the connections among their nonlinear systems, soliton solutions, and linear problems.

Several intriguing problems deserve further investigation. First, other CH-type equations also possess multi-component extensions, such as the two-component modified CH equation \cite{SongQuQiao2011} and the two-component Degasperis-Procesi equation \cite{LiFeng2025}. Investigating their $\tau$-function structures and connections with underlying integrable hierarchies remains an important task. In particular, it would be of great interest to identify the corresponding reduction conditions and obtain determinant or Pfaffian representations of their general multi-soliton solutions, which would in turn lay the groundwork for developing integrable semi-discrete and fully discrete analogues that preserve reductions to their scalar counterparts.

Second, the present work establishes a systematic procedure for deriving discrete Lax representations by imposing compatible reductions on both the bilinear equations and the linear problem of the dKP hierarchy. This methodology offers a general approach to addressing the open problem of Lax pair construction noted in earlier studies of integrable discretizations. In forthcoming work, we plan to apply this framework to previously constructed discrete short pulse, modified CH, and generalized sine-Gordon equations \cite{FengMarunoOhta2010SP,SYF2022,FengHuShengYinYu2024,ShengFengYu2024} to derive their corresponding Lax pairs. Establishing these linear problems will also facilitate further investigations into conservation laws, symmetries, and inverse scattering transforms for the associated discrete systems.

\section*{Acknowledgement}
G.F. Yu is supported by the National Natural Science Foundation of China (Grant Nos. 12371251 and 12175155), the National Key R$\&$D Program of China (Grant No. 2024YFA1014101),  and the Fundamental Research Funds for the Central Universities. B.-F. ~Feng acknowledges the support from the School of Mathematical and Statistical Sciences (SMSS) Research Collaboration Enhancement Program.

During the preparation of this manuscript, the authors used ChatGPT (OpenAI) for exploratory assistance in developing the Lax pair formulation and for language editing. All mathematical results, proofs, and references were independently checked and verified by the authors, who take full responsibility for the content of this paper.

\end{document}